\documentclass[11pt]{article}
\usepackage[margin=1in]{geometry}
\usepackage[T1]{fontenc}
\usepackage{lmodern,amsmath,amssymb,amsthm,mathtools,microtype,booktabs,longtable,enumitem,tikz,needspace}
\usetikzlibrary{arrows.meta,positioning}
\usepackage[colorlinks=true,linkcolor=blue!55!black,citecolor=blue!55!black,urlcolor=blue!55!black]{hyperref}
\setlist{topsep=4pt,itemsep=2pt,parsep=0pt}\allowdisplaybreaks[2]
\renewenvironment{abstract}{\smallskip\begin{center}\bfseries Abstract\end{center}\begin{list}{}{\leftmargin=.05\textwidth\rightmargin=.05\textwidth}\item\relax\normalsize}{\end{list}\medskip}
\newtheorem{thm}{Theorem}[section]\newtheorem{lem}[thm]{Lemma}\newtheorem{cor}[thm]{Corollary}\newtheorem{prop}[thm]{Proposition}
\theoremstyle{definition}\theoremstyle{remark}
\newcommand{\E}{\mathbb{E}}\newcommand{\R}{\mathbb{R}}\newcommand{\Prob}{\mathbb{P}}\newcommand{\one}{\mathbf 1}\newcommand{\norm}[1]{\left\lVert #1\right\rVert}
\newcommand{\op}{\mathrm{op}}\newcommand{\tr}{\operatorname{Tr}}\newcommand{\diag}{\operatorname{diag}}\newcommand{\F}{\mathrm{F}}\newcommand{\dd}{\mathrm{d}}
\newcommand{\smalltitle}[1]{\par\medskip\noindent\textbf{#1}\enspace}
\newcommand{\headname}{}\newcommand{\footname}{}
\title{Optimal Rank and Stability of Random Semidefinite Programs}
\author{Hossein Esfandiari\\Google Research\\\texttt{esfandiari@google.com}
	\and
	Mohammad Hajiaghayi\\University of Maryland, College Park\\\texttt{hajiagha@umd.edu}}\date{}
\newcommand{\G}{\mathcal G}\newcommand{\He}{\operatorname{He}}\newcommand{\opnorm}[1]{\norm{#1}_{\op}}
\begin{document}
\maketitle
\begin{abstract}
A semidefinite relaxation may have an optimal value close to its spectral upper bound while requiring a growing-dimensional Gram representation. For orthogonally invariant random matrices with a regular spectral edge, we determine the asymptotic rank of every optimal correlation matrix, the nullity of the optimal dual slack, and the first correction to the optimal value. Writing $n$ for the matrix dimension and $\alpha$ for the positive exponent of the edge density, the rank scale is $n^{1/(\alpha+2)}$. For the Gaussian orthogonal ensemble this gives the scale $n^{2/5}$ with explicit constants. A convex variational problem determines the complete limiting value curve for ranks proportional to the critical scale. For proportional rank caps we bound the nuclear distance of every near-optimal solution from an explicit spectral allocation by a constant times the fourth root of its rescaled value gap plus a finite-size error inside the root. This also determines the limiting distribution of its eigenvalues. We give a feasible construction and a uniform finite-size remainder, which yields the cubic loss in a polynomially shrinking window below the critical rank and matching rank--accuracy bounds. After fixed Gaussian smoothing of an input whose centered advantage through squared-logarithmic degree is at most one, we recover the unrestricted rank and stability laws and the saturated part of the value curve.
\end{abstract}
\section{Introduction}
Semidefinite programming replaces discrete choices by vectors whose inner products satisfy a positive semidefinite constraint. This viewpoint underlies the Goemans--Williamson relaxation for Max-Cut~\cite{gw}. Write $n$ for the matrix dimension. The dimension of these vectors is a second resource: it controls the size of a factorized representation and determines which objective values a low-rank implementation can attain. General semidefinite geometry guarantees the existence of an optimum with rank at most of order $\sqrt n$~\cite{barvinok,pataki}. Explicit graph instances attain this scale~\cite{bn}. A random objective raises a more specific structural question: how many dimensions does a typical optimal solution require?

We study optimization over correlation matrices, the positive semidefinite matrices with unit diagonal. Their rank is the least dimension of a Gram representation by unit vectors. The upper spectral edge immediately bounds the objective. Attaining that bound would require placing mass in the leading eigenspace, but a positive combination of leading eigenvectors need not have unit diagonal. The cost of repairing the diagonal constraints determines the optimal dimension.

Our main result gives this cost for orthogonally invariant ensembles with a regular spectral edge. It concerns every optimizer and identifies the leading nullity of the unique optimal dual slack. For the Gaussian orthogonal ensemble, the required dimension is asymptotic to an explicit constant times $n^{2/5}$. A Gaussian covariance example has the same exponent with a different edge normalization. The theorem also applies to regular edges with other positive density exponents. These conclusions require different arguments. An accurate rank-constrained value curve forces enough dimensions in a primal solution. Ruling out additional dual null directions requires uniform control of exceptional coordinates that are invisible to a mean-square error estimate.

The asymptotic optimization reduces to an explicit convex variational problem. Its linear term measures how far the selected eigenvalues lie below the spectral edge. Its quadratic term gives the leading cost of enforcing the diagonal equations. Their balance determines the active spectral support. We obtain the value for every fixed positive ratio of the imposed rank to the critical scale, uniformly on compact intervals. For each cap we give an explicit matrix that approximates every near optimizer in nuclear norm, and we determine the limiting distribution of its rescaled eigenvalues. To handle the nonconvex rank constraint, we first determine how much weight to assign to each eigenvalue and then prove alignment with the corresponding spectral directions.

Montanari and Sen~\cite{ms} determine the leading Gaussian SDP value. Its convergence alone does not reveal the rank: a low-rank approximation can lose a vanishing amount while remaining below the optimum. Our curve measures this loss on the smaller scale where the diagonal constraints affect the leading constant.

For Gaussian objectives, the exponent agrees with the large-component spin-glass predictions of Hastings and Aspelmeier--Moore~\cite{hastings,am}. We establish a finite-dimensional statement with explicit constants and simultaneous control of all optimizers. The construction also yields a feasible matrix directly from spectral data: a complementary resolvent corrects the leading Gram factor, after which each row is normalized. The resulting dimension is asymptotically necessary.

A growing-dimensional optimum does not by itself establish the behavior of a nonconvex solver. Results on Burer--Monteiro factorizations address stationary points under their own hypotheses~\cite{bvb,ww,mmmo}. Our theorem instead determines the geometry of global optima, while the spectral construction provides a feasible matrix at the critical dimension.

The non-invariant extension requires more than eigenvalue rigidity. We include a proof of the spectral and eigenprojector comparison and establish the additional uniform estimates needed for optimization. The construction transfers at every proportional rank cap. At and above the critical ratio, unrestricted optimality supplies the matching bound. Below that ratio a sharp converse for adaptively chosen matrices remains open. We do not infer an unsmoothed Wigner result or a dense random-graph Max-Cut result from this comparison.

\paragraph{Organization.}
We state the model and main theorem before explaining the approach. The full invariant proof separates certificate construction, stability, deletion of coordinates, and the final eigenvalue count. We then specify the comparison theorem proved in Appendices~\ref{auxa:sec:smooth} and~\ref{auxa:sec:angular} and prove the non-invariant extension. The final sections derive variational consequences, describe the certificate algorithm, and delineate the remaining extensions.
\section{The correlation-matrix semidefinite program}\label{sec:model}
Let $n$ be a positive integer and let $A$ be a real symmetric matrix of order $n$. For a square matrix, $\tr$ denotes its trace. The unadorned matrix norm is the operator norm; subscripts $\F$ and $*$ indicate the Frobenius and nuclear norms. We use $\E$ for expectation and $\Prob$ for probability. The phrase ``with high probability'' means that the probability tends to one with $n$. Logs are natural. The notation $o_{\mathbb{P}}(1)$ denotes convergence to zero in probability. The vector $e_i$ is the $i$th standard coordinate vector, with its dimension determined by the ambient matrix. The symbol $I$ denotes the identity of the required order. For a real vector $d$, let $\diag(d)$ denote the diagonal matrix formed from its entries. For symmetric matrices, $\succeq$ is the positive semidefinite order. Let $X$ be the symmetric optimization variable. Let $\mathcal{C}_n$ denote the elliptope, and let $V(A)$ denote its normalized optimum:
\[
 \mathcal{C}_n=\{X\in\R^{n\times n}:X=X^\top,\ X\succeq0,\ X_{ii}=1\text{ for every }i\},
 \qquad V(A)=\max_{X\in\mathcal{C}_n}\frac{\tr(AX)}n.
\]
The feasible matrices are precisely the Gram matrices of unit vectors. Division by the trace $n$ puts the objective on the scale of an eigenvalue. For a positive integer $r$, $V^{[r]}(A)$ denotes the same optimum restricted to matrices of rank at most $r$. Equivalently, these matrices are Gram matrices of unit vectors in $r$ dimensions. The notation $V_1(A)$, when used in the transfer section, is an alias for $V(A)$; both refer to this program.

The dual variable is a vector $d$ in $\R^n$. Its dual slack is the symmetric matrix $K(d)$, defined together with the dual program by
\[
 K(d)=\diag(d)-A,\qquad
 V(A)=\min\left\{\frac1n\sum_{i=1}^n d_i:K(d)\succeq0\right\}.
\]
The slack is the dual feasibility constraint in matrix form. Strong duality holds because the identity is strictly primal feasible, the primal feasible set is compact, and a sufficiently large constant diagonal is strictly dual feasible. We write $d^*$ for a dual optimizer and $K_*$ for its slack.

Sections~\ref{u:main}--\ref{u:count} establish the Haar rank theorem. Section~\ref{a:main} gives its Gaussian-smoothed extension using the comparison in Section~\ref{sec:comparison-input}.

\section{An optimal rank law for regular spectral edges}\label{u:main}
Fix a positive real edge exponent $\alpha$. Define the parameters $\gamma,\beta,N,\tau$ by
\[
 \gamma=\frac1{1+\alpha},\qquad
 \beta=\frac\gamma{1+\gamma}=\frac1{2+\alpha},\qquad
 N=n^\beta,\qquad \tau=N^{-1}.
\]
In order, the five equalities define the reciprocal edge exponent, define the dimension exponent, substitute the formula for $\gamma$ into that exponent, define the dimension scale, and define its reciprocal depth scale. In particular, $\gamma$ lies strictly between zero and one, and $\beta$ lies strictly between zero and one half.

The upper edge is centered at zero. Let $g_1,\ldots,g_n$ be the ordered spectral depths and let $U$ be an orthogonal eigenbasis, so that
\[
 A=-U\diag(g_1,\ldots,g_n)U^\top,\qquad g_1\le\cdots\le g_n.
\]
The equality is the chosen spectral decomposition and the inequalities prescribe the ordering. Conditional on the depths, assume that $U$ is Haar distributed. Fix a positive constant $b$. For a nonnegative real argument $x$, define $h(x)=bx^\gamma$; this equality specifies the limiting rescaled depth profile. Throughout, letters $c,C$ and their numbered variants denote positive constants independent of $n$, allowed to depend on fixed spectral assumptions and on the fixed auxiliary parameters under consideration. Their values may change when a bound is weakened. Let $M$ denote a positive fixed window multiplier. Assume positive fixed constants $c,C,\delta$ such that, for every fixed choice of $M$, the following hold deterministically or on events whose probabilities tend to one:
\begin{align}
 g_j&=\tau h(j/N)+O_M(\tau n^{-\delta})
 &&(1\le j\le MN,\ M\text{ fixed}),\label{u:edge}\\
 c(j/n)^\gamma&\le g_j\le C(j/n)^\gamma
 &&(N\le j\le n),\label{u:gaps}\\
 n^{-1}\sum_{j>N}g_j^{-1}&=1+O(n^{-\delta}).\label{u:mean}
\end{align}
In the first row, the equality is the local edge assumption; its two index inequalities begin at the first eigenvalue and end at a fixed multiple of the dimension scale. In the second row, the first two inequalities impose the global lower and upper depth bounds, and the next two restrict their use from the critical index through the final eigenvalue. In the third row, the index inequality restricts the sum to the complementary depths, and the equality normalizes their reciprocal mass. Only finitely many fixed choices of $M$ are used in the proof; $g_1$ is allowed to be slightly negative.

For an original objective $A_0$ with edge $E$ and positive limiting reciprocal-depth mean $m_0$, apply these conditions to $A=m_0(A_0-EI)$, which defines the normalized matrix. Then
\[
 V(A_0)=E+V(A)/m_0.
\]
This follows by linearity of the trace and the fact that every feasible matrix has trace $n$. The same affine transformation preserves the set of optimizers.
Define the critical depth $t_*$ and rank coefficient $c_*$ by
\[
 t_*=\big((\alpha+2)b^{\alpha+1}\big)^{1/(\alpha+2)},\qquad
 c_*=\frac{\alpha+2}{t_*}.
\]
These equalities define the constants; Section~\ref{u:cert} derives them by integrating the unit-mass spectral allocation. For any real number $z$, write $z_+$ for its maximum with zero. For a set $S$, let $\one_S$ be its indicator function. For positive $c$, let $a_c$ be the unique real level for which
\[
 \int_0^c(a_c-h(x))_+\,\dd x=1.
\]
This is the defining mass constraint. Existence and uniqueness follow from continuity and strict increase of its left side once it is positive. Define the allocation $u_c$ and its cost $\Psi(c)$ by
\[
 u_c(x)=(a_c-h(x))_+\one_{[0,c]}(x),\qquad
 \Psi(c)=\int_0^\infty\bigl(h(x)u_c(x)+u_c(x)^2/2\bigr)\,\dd x.
\]
The first equality defines the nonnegative allocation supported on the stated interval; the second defines its spectral cost plus its quadratic normalization cost.

We use quadratic Wasserstein distance on probability measures on the real line: it is the infimum, over joint distributions with the prescribed marginals, of the square root of the mean squared difference.

\begin{thm}[Optimal rank, value, and cost of dimension]\label{u:thm}
Under \eqref{u:edge}--\eqref{u:mean}, with probability tending to one, simultaneously for every primal optimizer $X$,
\[
 \frac{\operatorname{rank}X}{N}=c_*+o(1),\qquad
 \frac{\dim\ker K_*}{N}=c_*+o(1),\qquad
 V(A)=-\left(\frac{\alpha+2}{\alpha+3}t_*+o(1)\right)\tau.
\]
The first equality combines the rank lower bound from Section~\ref{u:curve} with the dual-nullity upper bound from Section~\ref{u:count}; the second is that matching nullity bound. The third is established by the matching certificates in Section~\ref{u:cert}.

If the ratio $r/N$ tends to a positive real $c$, then
\[
 V^{[r]}(A)=-(\Psi(c)+o_{\mathbb{P}}(1))\tau.
\]
This is the rank-constrained value conclusion proved in Section~\ref{u:curve}. Convergence of the rescaled loss is uniform on compact subintervals of positive ratios. The limiting curve is
\[
 \Psi(c)=\begin{cases}
 \dfrac1{2c}+\dfrac{h(c)}{1+\gamma}
 -\dfrac{\gamma^2ch(c)^2}{2(1+2\gamma)(1+\gamma)^2},&0<c<c_*,\\[4pt]
 \dfrac{\alpha+2}{\alpha+3}t_*,&c\ge c_*.
 \end{cases}
\]
The equality gives the value computed in Section~\ref{u:curve} by integrating the allocation. The first case requires a positive rank ratio and a ratio below the critical one, as specified by its two inequalities. The second case applies at and above the critical ratio, as specified by its inequality; the allocation has then reached its full support.

The empirical distribution of the coordinates $d_i^*/\sqrt\tau$ converges in probability in quadratic Wasserstein distance to the centered normal distribution of variance $t_*/(\alpha+3)$.
\end{thm}
For a positive variance parameter $v$, here and below $N(0,v)$ denotes the centered normal distribution of that variance. To verify uniqueness of the dual diagonal, fix any primal optimum $X$. For every dual optimum, complementary slackness gives $K_*X=0$, since positive semidefinite matrices with zero trace pairing have zero product. Taking its $i$th diagonal entry gives $d_i^*=(AX)_{ii}$, because the diagonal of $X$ is one. The right side is fixed, so all dual optima have the same diagonal.

\smalltitle{Examples and normalization.}
Suppose the original objective has a compactly supported limiting spectral law with upper edge $E$. Let $y$ denote the depth below that edge. Fix a positive density coefficient $a$ and positive correction exponent $\xi$. Assume its density is $a y^\alpha(1+O(y^\xi))$, and take the empirical eigenvalues to be the exact midpoint quantiles of this law. The limiting reciprocal-depth mean $m_0$ is the integral of reciprocal depth. The normalized edge coefficient is
\[
 b=m_0((1+\alpha)/a)^\gamma.
\]
This equality follows by integrating the density, inverting the resulting cumulative edge mass, and multiplying depths by $m_0$. Replacing a quantile index $j$ by its midpoint index $j-1/2$ changes the rescaled edge approximation by $O(N^{-\gamma})$. Bounded support and separation from the upper edge extend the two-sided depth bound to the remaining quantiles. The omitted reciprocal-depth mass is $O((N/n)^{1-\gamma})$, and the monotone Riemann-sum error on the remaining interval is $O(1/(n\tau))$. These estimates prove \eqref{u:edge}--\eqref{u:mean}.

For the normalized Gaussian orthogonal ensemble, abbreviated GOE, the upper-triangular entries are independent centered Gaussian variables, with off-diagonal variance $1/n$ and diagonal variance $2/n$. The semicircle density gives
\[
 E=2,\qquad a=1/\pi,\qquad \alpha=1/2,\qquad
 \gamma=2/3,\qquad m_0=1.
\]
In order, the equalities give the semicircle upper edge, its square-root density coefficient, that density exponent, the corresponding reciprocal exponent, and its reciprocal-depth integral. Eigenvalue rigidity~\cite[Theorem~2.2]{eyy} supplies the depth assumptions with probability tending to one. To apply that theorem throughout this paper, multiply the GOE by $\sqrt{n/(n+1)}$. Its entry variances then sum to one in each row and are uniformly comparable to $1/n$, with Gaussian tails. Undoing the scaling costs $O(1/n)$ on the rigidity event, since all eigenvalues are bounded there. Switching from endpoint to midpoint quantiles costs at most a constant times $n^{-2/3}\min(j,n+1-j)^{-1/3}$ at index $j$, by integrating the reciprocal semicircle density in quantile coordinates. Both errors fit the rigidity bound with an arbitrarily small positive power loss. Fix a sufficiently small positive $\varepsilon$. A uniform quantile error $n^{-2/3+\varepsilon}$ suffices: beyond the critical index, its relative size is at most a constant times $n^{-2/3+\varepsilon}/\tau$, which tends to zero by a fixed power. Substituting the semicircle parameters yields
\[
 t_*=(15\pi/4)^{2/5},\qquad c_*=5/(2t_*).
\]
The first equality substitutes the semicircle coefficient and exponent in the definition of $t_*$; the second substitutes the same exponent in the definition of $c_*$. For the original GOE objective, center the dual diagonal at two before multiplying by $n^{1/5}$.

For a covariance example, let $G$ be an $n$ by $2n$ matrix of independent standard Gaussian entries and set $A_0=GG^\top/n$, which defines the sample covariance objective. The limiting support has endpoints $(\sqrt2-1)^2$ and $(\sqrt2+1)^2$. At an argument $x$ between these endpoints, its density is $\sqrt{(E-x)(x-(\sqrt2-1)^2)}/(2\pi x)$. The corresponding parameters are
\[
 E=(\sqrt2+1)^2,\qquad a=2^{1/4}/(\pi E),\qquad
 \alpha=1/2,\qquad m_0=1/(1+\sqrt2).
\]
The first equality identifies the upper endpoint; the second expands the density there; the third identifies its square-root exponent; the fourth evaluates the reciprocal-depth integral. Apply covariance eigenvalue rigidity~\cite[Theorem~3.3]{py} to $G^\top/\sqrt{2n}$, whose entries have variance $1/(2n)$ and whose column-to-row ratio is one half. Doubling its squared singular values gives the eigenvalues of $A_0$ and preserves the quantile error up to a constant. The density has square-root behavior at both edges, so the midpoint correction has the same order as in the GOE example. Orthogonal invariance supplies the conditional Haar frame in both Gaussian examples.

\smalltitle{Rate convention.}
All subsequent Haar estimates are conditional on a depth list obeying the stated bounds. For a real sequence $a_n$ and a positive sequence $b_n$, we use $a_n\ll_{\rm p} b_n$ to denote a power improvement over $b_n$, as specified next. There must be positive constants $C$ and $\zeta$, independent of $n$, for which
\[
 |a_n|\le C b_n n^{-\zeta}.
\]
This inequality is the defining bound for the rate convention. For random quantities it is asserted on the stated event of probability tending to one. The exponent may decrease in successive uses.

\section{Related work}\label{sec:related}
\paragraph{Rank as a property of the optimum.}
The vector relaxation of Max-Cut introduced by Goemans and Williamson~\cite{gw} makes rank the dimension of a unit-vector representation. General semidefinite geometry gives an optimum at an extreme point of the feasible set. The rank bound of Barvinok and Pataki~\cite{barvinok,pataki}, specialized to the $n$ diagonal constraints, guarantees an optimum of rank $r$ satisfying
\[
 \frac{r(r+1)}2\le n.
\]
This is the extreme-point rank bound~\cite[Theorem 2.1]{pataki}; the left side is the dimension of the symmetric matrices on the range of an optimum. It gives an upper bound of order the square root of the matrix dimension, but does not identify the typical rank or the ranks of all optimal solutions. Theorem~\ref{u:thm} supplies an asymptotic equality for every optimum in its random-matrix model. It also identifies the dual nullity, a stronger conclusion than the existence of one low-rank optimum.

Graph-specific questions have a distinct scope. Hong, Lee, and Wei~\cite{hlw} study optimal primal and dual ranks under graph operations and numerically compare distributions of edge weights; their primal-rank convention takes the maximum over optima. Mirka and Williamson~\cite{mw} study when a cut gives the unique rank-one SDP optimum, using a dual slack of corank one. These exactness questions concern a different regime from the growing optimal ranks considered here. Bhardwaj and Narayanan~\cite{bn} construct connected unweighted graphs attaining every rank allowed by the general bound, with a unique optimum. For a random graph $G$ with $n$ vertices and independent edges of probability one half, let $\rho(G)$ denote the minimum rank of an optimal Max-Cut relaxation. Their Theorem~6.1 proves, for an absolute positive constant $c$, that with probability tending to one,
\[
 \rho(G)\ge c\left(\frac{n}{(\log n)^3}\right)^{1/7}.
\]
This is the polynomial lower bound proved in~\cite[Theorem 6.1]{bn}; its rank concerns graph optima. Their Conjecture~6.2 predicts the exponent two fifths. The Gaussian special case here gives that exponent, its constant, and a statement about all optimizers for a different objective distribution. Centering a graph adjacency matrix leaves a rank-one mean penalty in the Max-Cut objective. That penalty and the non-Haar eigenvectors prevent identifying the graph conjecture with Theorem~\ref{u:thm}.

\paragraph{Random SDP values and the cost of a rank constraint.}
Montanari and Sen~\cite{ms} establish sharp leading SDP values for sparse random graph models and analyze deformed Gaussian objectives. Their Gaussian theorem identifies the leading spectral value in the regime without a detectable spike~\cite[Theorem 5(a)]{ms}. Their proof normalizes the diagonal of a projector onto a positive fraction of the leading eigenspace. Here the active dimension is sublinear, and the leading correction to the spectral bound is itself vanishing. Computing that correction requires retaining the energy used to repair the diagonal. Our complementary resolvent correction identifies its constant, and the uniform converse identifies the same cost for solutions chosen after observing the matrix.

Rank-constrained Grothendieck inequalities give a complementary comparison uniform over objectives. Bri\"et, de Oliveira Filho, and Vallentin~\cite{bov} study such inequalities on general graphs. Montanari and Sen~\cite[Theorem 4]{ms} give an additive rank approximation controlled by the unrestricted values for an objective and its negative. These estimates describe approximation as the allowed rank increases; they do not identify the exact rank of a random optimum. Our curve resolves the loss at ranks proportional to the edge-dependent critical scale. Strict convexity of the underlying quadratic allocation energy also controls near-optimal matrices. Proposition~\ref{prop:cubic} derives the limiting cubic loss with an explicit order of limits.

\paragraph{Spin-glass predictions and finite-size rank.}
The same unit-vector optimization occurs in vector spin glasses. Hastings~\cite{hastings} heuristically predicts a ground-state dimension of order $n^{2/5}$ in the infinite-component model. Aspelmeier and Moore~\cite{am} subsequently provide numerical evidence for this prediction and explain the scaling through a balance between the finite-component energy correction and the spectral-edge correction. Those physics arguments motivate the exponent. Theorem~\ref{u:thm} gives a probabilistic statement for finite matrices with explicit leading constants, simultaneous rank control for all optima, and a limiting empirical law for the dual diagonal. The general edge exponent also exposes which part of the answer comes from the eigenvalue density. Fixed component number, component number growing below the critical scale, and component number proportional to that scale are separate asymptotic regimes; the theorem addresses the last of these.

\paragraph{Low-rank factorization and optimization.}
Burer and Monteiro~\cite{bm} replace a positive semidefinite variable by a rectangular factor times its transpose. This reduces the representation size while making the feasible set nonconvex. Boumal, Voroninski, and Bandeira~\cite[Theorem 1.4]{bvb} prove generic global optimality of second-order critical points under a regularity condition and a factor dimension governed by the number of constraints. Waldspurger and Waters~\cite{ww} show that this dimension requirement is essentially necessary in general, even when an SDP admits a rank-one optimum. Mei, Misiakiewicz, Montanari, and Oliveira~\cite[Theorem 2]{mmmo} instead bound the objective gap at approximate second-order points in the vector formulation. More recent guarantees retain structural assumptions absent from our random linear problem. Zhang~\cite[Theorem 1.1]{zhang} uses smoothness and strong convexity of an objective over the positive semidefinite cone. Ling~\cite[Theorem 2.1]{ling} uses a tight rank-one relaxation and a certificate with a positive spectral gap. Neither condition is supplied by a growing-rank random elliptope optimum. These results concern the behavior of nonconvex optimization. Our rank law specifies how many columns an exact global factor needs in a random model; it does not assert that every stationary point at that dimension is globally optimal. Section~\ref{sec:algorithm} gives a direct feasible construction from spectral data, with its computational interface stated explicitly.

\paragraph{Random-matrix and probabilistic inputs.}
Eigenvalue rigidity supplies the regular edge profile for Gaussian Wigner and Gaussian covariance examples~\cite{eyy,py}. Orthogonal invariance supplies Haar eigenvectors conditional on the spectrum; this is stronger than fixed-dimensional eigenvector universality. The proof uses matrix concentration~\cite{tropp}, Gaussian quadratic-form estimates~\cite{blm}, and symmetrization and contraction for empirical processes~\cite{lt} to obtain estimates uniform over growing-dimensional matrix families selected from the observed data. The deleted-block argument further needs control of the coupling to an optimized principal submatrix. These requirements explain why leading-value universality alone does not transfer the exact rank law. Our Gaussian-smoothed extension builds on the spectral and angular comparison framework of the companion manuscript~\cite{companion}, proved in the appendices, together with the uniform measurement and sparse-projection estimates established in the main text.

\section{Our Approach and Techniques}\label{sec:approach}
We use the notation of Theorem~\ref{u:thm}: $N$ is the critical number of directions, $\tau$ its reciprocal, $g_i$ the increasing spectral depths, and $U$ an orthonormal eigenbasis. The proof constructs a nearly optimal feasible matrix, identifies the leading spectral mass of every nearly optimal matrix, and then bounds the dimension of the dual kernel.

\paragraph{The spectral allocation.}
A positive semidefinite matrix of trace $n$ distributes unit normalized mass among the eigenvectors. Let $B$ be its compression onto the leading directions, divided by $n$. Those directions contribute the sum of the diagonal entries of $B$ weighted by their depths. For configurations with loss of order $\tau$, the unit-diagonal equations force a further cost of at least half the squared Frobenius norm of $B$, up to a lower-order error. Section~\ref{u:curve} proves this statement uniformly over matrices chosen after the eigenbasis is observed. A concentration estimate for one fixed matrix would not suffice for an optimizer.

\begin{figure}[t]
\centering
\begin{tikzpicture}[x=1.35cm,y=1.05cm]
\draw[-{Latex}] (0,0)--(4.8,0) node[right]{rescaled index};
\draw[-{Latex}] (0,0)--(0,3.2) node[above]{depth};
\fill[blue!12] (0,2.15)--plot[domain=0:2.93,samples=70] (\x,{1.05*pow(\x,.6667)})--(2.93,2.15)--cycle;
\draw[thick,domain=0:4.4,samples=80] plot (\x,{1.05*pow(\x,.6667)});
\draw[dashed] (0,2.15)--(4.35,2.15) node[right]{level};
\node[align=center,font=\small] at (.85,1.64){allocated\\mass};
\node[anchor=north] at (2.93,-.08){active support};
\draw[dotted] (2.93,0)--(2.93,2.15);
\node[anchor=south west] at (3.05,2.95){edge profile};
\end{tikzpicture}
\caption{The limiting weight is the positive difference between a common level and the increasing edge profile. The level satisfies the unit-mass constraint. The picture is schematic; Theorem~\ref{u:thm} specifies the exact profile and support.}\label{fig:allocation}
\end{figure}
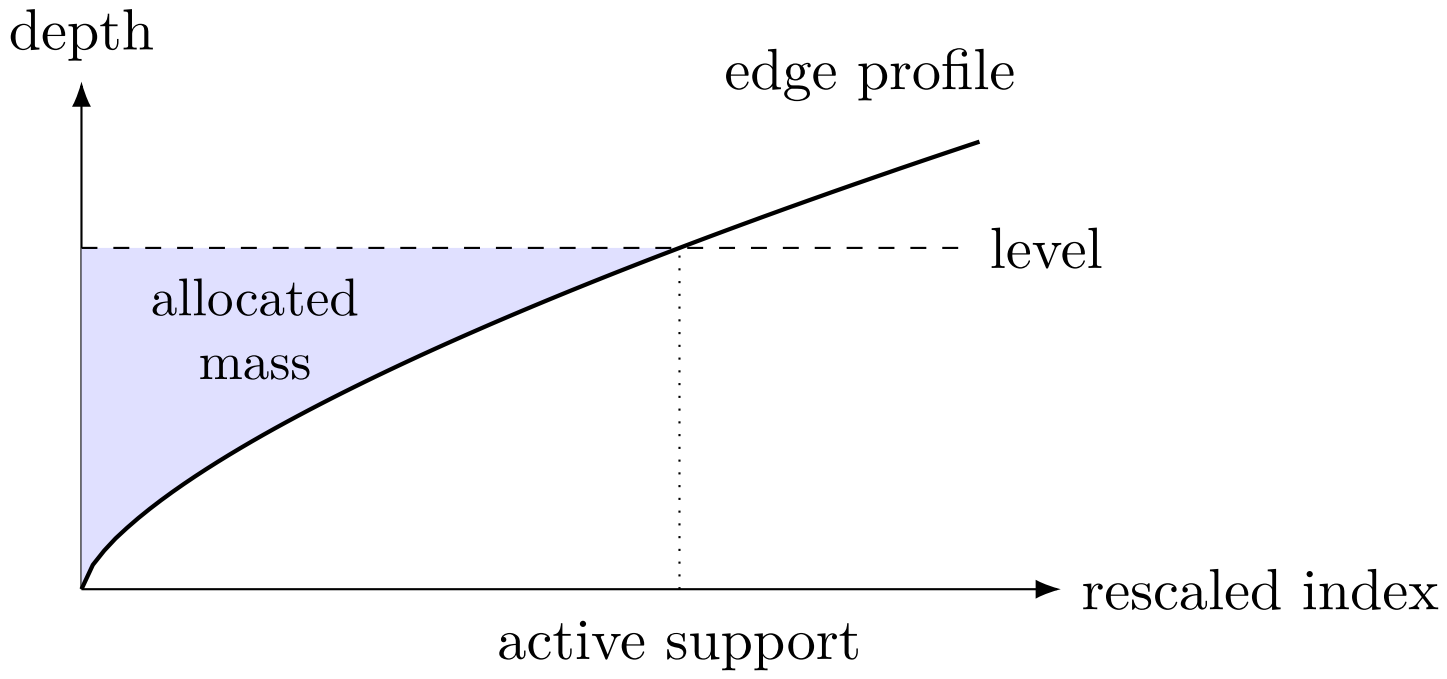

The resulting convex minimization assigns to each direction the positive difference between a common level and its depth. The level makes the total mass one. Equivalently, the weight vector is the Euclidean projection of the negative depth vector onto the simplex. The edge profile determines where this allocation vanishes, hence both the active dimension and the value. Figure~\ref{fig:allocation} illustrates this calculation.

\paragraph{A correction in the complementary eigenspace.}
The weighted leading eigenvectors have squared row lengths near one. Their fluctuations nevertheless exceed the desired correction to the objective. Normalizing them directly hides the leading constant. We instead measure the diagonal fluctuation in a diagonal matrix and correct the Gram factor through the complementary resolvent. One half of the same fluctuation appears in the dual certificate. A Schur-complement calculation shows that the leading primal and dual errors cancel.

The auxiliary Gaussian draw has a specific purpose. Multiplying the Haar frame by an independent Wishart square root produces independent Gaussian rows. Their quadratic-form moments determine the diagonal correction exactly. This independent draw constructs a witness and does not change the input matrix. A probability statement for the joint draw implies the corresponding existence statement about the input. Row normalization is applied only after the resolvent correction has made its energy cost negligible at the required scale.

\paragraph{Uniformity over solutions chosen from the data.}
For the converse, split the Gram factor into leading, intermediate, and remaining spectral directions. A bounded loss confines almost all normalized trace near the edge. A uniform lower bound for diagonal quadratic measurements first controls the Frobenius norm of the leading compression. Testing the diagonal equations against clipped quadratic measurements then determines the minimum energy forced into the remaining directions.

The relevant matrices form a weighted nuclear-norm ball. Its weights encode the spectral energy penalty, keeping empirical-process complexity below the target error despite adaptive selection. In Gaussian coordinates, symmetrization reduces the required deviations to matrix series and Frobenius estimates. A triangular QR decomposition transfers the bounds to a Haar frame and preserves the weighted norm up to a constant. This produces a uniform energy inequality. The strictly convex quadratic part then gives stability of every near-optimal solution.

\paragraph{Exact rank requires a separate argument.}
Nuclear-norm proximity to a low-rank matrix does not bound rank: many small positive eigenvalues may remain. Stability supplies a rank lower bound. For the upper bound, complementary slackness places the range of every primal optimum in the dual kernel. We show that this kernel has no substantial excess dimension.

The dual diagonal is close in mean square to the explicit certificate. A small set of negative coordinates could still create extra null directions. Delete a hypothetical set of such coordinates and optimize on the complementary principal submatrix. Extending that optimum to the whole matrix has small objective loss, so stability forces overlap with the leading eigenspace. The coupling to the deleted coordinates must consequently have large nuclear norm. Positive semidefiniteness of the dual slack gives a contradictory upper bound. Conditional sign changes commuting with the minor provide the needed randomness; the argument never conditions on the set being bad.

\paragraph{From residual estimates to an eigenvalue count.}
After deleting the exceptional coordinates, compress away slightly more than the predicted active dimension and precondition by reciprocal depths. The reference slack has a positive margin. The residual splits into a small operator-norm term, a small squared-Frobenius-norm term, and a positive correction with small trace. Only the latter two can remove the margin on more than zero directions, and their norm bounds control how many. Lemma~\ref{lem:inertia-explicit} records this elementary implication explicitly.

\paragraph{The non-invariant extension.}
Gaussian smoothing permits comparison of polynomial tests of the eigenbasis with arbitrary spectral coefficients. It does not justify a union bound over exponentially many coordinate sets. A rectangular-block density argument supplies uniform diagonal measurement estimates, while a resolvent evolution supplies sparse projection estimates. Keeping these arguments separate identifies exactly what is needed beyond the invariant proof.

\section{Matching certificates for the leading value}\label{u:cert}
Choose a positive auxiliary exponent $\kappa$ satisfying $10\kappa<\min(\beta,1-2\beta)$; this restriction leaves a fixed power margin in the Gaussian and spectral estimates below. Define $p=\lceil n^{\beta+\kappa}\rceil$, the number of leading eigenvectors retained in the construction. Let $V$ contain the first $p$ columns of $U$, and let $P=VV^\top$ be the orthogonal projector onto their span; the equality defines this projector because the columns are orthonormal. Define a real allocation level $a$, nonnegative weights $w_i$, their diagonal matrix $W$, and their squared sum $s_2$ by
\[
       \sum_i(a-g_i)_+=1,\qquad
       w_i=(a-g_i)_+,\quad W=\diag(w_1,\ldots,w_p),\quad s_2=\sum_i w_i^2 .
\]
The first equation imposes total weight one and determines $a$; the next three equalities define the weights, their diagonal matrix, and their squared sum. The support is contained in the first $p$ slots. Indeed the edge Riemann sums in \eqref{u:edge} give
\begin{equation}\label{u:w}
 a=(t_*+o(1))\tau,\quad s_2=\left(\frac{2t_*}{\alpha+3}+o(1)\right)\tau,
 \quad \#\{w_i>0\}=(c_*+o(1))N,\quad \max w_i=O(\tau).
\end{equation}
The first equality follows by bracketing the mass-one level with the edge Riemann sums. The second integrates the squared allocation. Inside the support count, the inequality selects positive weights; the following equality counts depths below the limiting level. The last equality bounds the largest weight by that level and the negligible lowest depth. For a positive real level $t$,
\[
 \int_0^\infty(t-h(x))_+\dd x=\frac{t^{\alpha+2}}{(\alpha+2)b^{\alpha+1}}.
\]
This equality integrates the power-law profile up to the point at which it reaches $t$. Setting the integral to one gives $t_*$ and support length $c_*$. Integrating the square at that level gives $2t_*/(\alpha+3)$. Monotonicity of the discrete mass function transfers these identities to the Riemann sums.

On the complementary eigenspace, let $R$ have reciprocal eigenvalues $1/g_j$ for indices beyond $p$, and extend it by zero on the range of $P$. Choose a positive cutoff exponent $\lambda$ satisfying $\lambda<\min(\beta,\gamma\kappa)/20$; this restriction keeps the truncated operator smaller than the inverse depth and leading-frame error scales. Let $T$ agree with $R$ on reciprocal eigenvalues at most $n^\lambda$ and vanish on larger ones. For either operator $J$ in the pair $R,T$, define $m_J=\tr J/(n-p)$; this equality defines its average eigenvalue on the complementary space. Then
\begin{equation}\label{u:rec}
 \|R\|=O(n^{\beta-\gamma\kappa}),\qquad
 \tr R^2=O(n\|R\|),\qquad |m_J-1|\ll_{\rm p}1.
\end{equation}
In \eqref{u:rec}, the first estimate uses the lower depth bound at index $p$. The second compares each squared reciprocal eigenvalue with its maximum times that eigenvalue. The last estimate follows from reciprocal normalization after removing the omitted and truncated portions. The loss in the normalized trace from the first $p$ slots after index $N$ is $O((p/n)^{1-\gamma})$ and the loss from truncation is $O(n^{-\lambda\alpha})$ by \eqref{u:gaps}.

Independently of the eigenbasis, draw $S$ with the law of the positive square root of the Gram matrix of a standard Gaussian $n$ by $p$ matrix. Define $H=VS$; this equality forms a standard Gaussian matrix by its polar decomposition into an independent Haar frame and positive Gram square root. Denote its independent rows by $h_i^\top$. Define the diagonal fluctuation matrix $D$ by
\[
                    D_{ii}=h_i^\top W h_i-1
\]
which defines the diagonal fluctuation matrix. The extra independent draw is a device for proving existence, and does not change the SDP. We record the estimates on which the certificates rely:
\begin{align}
 &\|D\|\le C\sqrt\tau\log n,\quad |\tr D|/n\ll_{\rm p}\tau,\quad
 \|S/\sqrt n-I\|=O(\sqrt{p/n}),\quad \max_i\|V^\top e_i\|\le 2\sqrt{p/n},
                                                        \label{u:d1}\\
 &\|V^\top D V-2W\|\ll_{\rm p}\tau,\qquad
   \|V^\top D^2 V-2s_2 I\|\ll_{\rm p}\tau,                \label{u:d2}\\
 &\|V^\top D J D V-2s_2 I\|\ll_{\rm p}\tau\quad (J=R,T),\qquad
                \|R^{1/2}D R^{1/2}\|\ll_{\rm p}1,         \label{u:d3}\\
 &\max_i\|e_i^\top T D V\|\le C n^\lambda\log n\sqrt{\tau p/n},\quad
   \max_i n\left|e_i^\top(T-m_T(I-P))D V W V^\top e_i\right|
                                      \ll_{\rm p}\sqrt\tau . \label{u:d4}
\end{align}
In \eqref{u:d1}, the first inequality follows from Gaussian quadratic-form concentration and a union bound over rows; the second follows from concentration of their independent average. The equality for the Wishart square root follows from Gaussian singular-value concentration. The final inequality follows from Gaussian row concentration and normalization of the frame. The two approximations in \eqref{u:d2} use the centered quadratic-form covariance and its second-moment counterpart. In \eqref{u:d3}, the first estimate uses complementary isotropy; its equality condition permits either reciprocal operator; the final estimate follows by dividing the reciprocal spectrum into doubling blocks and applying rotation concentration to each block. In \eqref{u:d4}, the first inequality follows from the same rotation estimate for a single row and the cutoff on $T$; the second follows from its centered bilinear form and the weighted leading-row bound. All these bounds are proved immediately below. They hold with high probability for any fixed choice of weights depending only on the depths, of trace one and maximum $O(\tau)$, supported on the first $p$ slots. In this assertion use the corresponding $D$ and $s_2$.

\subsection{Gaussian and rotation estimates}
Let $g$ be a standard Gaussian vector in $\R^p$. Define the centered quadratic form $d=g^\top W g-1$; the equality subtracts its mean, since the weights sum to one. Gaussian differentiation gives
\[
    \E[dgg^\top]=2W,\qquad \E[d^2gg^\top]=2s_2 I+8W^2 .
\]
The first identity follows by Gaussian pairing of the four factors and subtraction of the mean. For the second, pairing the six factors gives the scalar variance term and the additional matrix term displayed. For each real moment order $q$ at least one, let $\|d\|_{L^q}$ denote the usual probability-space norm. The bound $\|d\|_{L^q}\le C(\sqrt{q s_2}+q\|W\|)$ follows from the moment generating function of centered squares. For the mean of $n$ copies replace $s_2$ by $s_2/n$ and $\|W\|$ by $\|W\|/n$. This gives \eqref{u:d1}, using the usual Gaussian singular value and row length bounds for $H$ and $V=HS^{-1}$, which rearranges the definition of $H$ using the almost surely invertible Gram square root. For each of the two integer exponents $j$ in the set $\{1,2\}$, the operator deviations of $n^{-1}H^\top D^j H$ from their means are with high probability at most $(\log n)^C\tau^{j/2}\sqrt{p/n}$. Indeed symmetrize the independent summands by signs and use the matrix series estimate \cite{tropp}. The sum of squares before division by $n^2$ has norm at most $\max_i |D_{ii}|^{2j}\max_i\|h_i\|^2\|H\|^2$. Taking moments of order $\log n$ and using the Gaussian bounds just given proves the assertion. Congruence by $(S/\sqrt n)^{-1}$ gives \eqref{u:d2} since $p/n\ll_{\rm p}\tau$, as follows by substituting the dimension scales and the restriction on $\kappa$.

We use the following consequence of spherical concentration. Let $l$ be a positive integer, let $O$ be a Haar orthogonal matrix of order $l$, let $M$ be a fixed symmetric matrix of that order, and let $x,y$ be fixed unit vectors. For a real tail parameter $u$ at least one, outside probability $C e^{-u}$,
\begin{equation}\label{u:rotate}
   |x^\top(OMO^\top-(\tr M/l)I)y|
       \le C(\|M\|_{\F}\sqrt u+\|M\|u)/l .
\end{equation}
For every fixed unit vector $v$, the vector $O^\top v$ is uniform on the unit sphere by Haar invariance~\cite[Chapter~1]{meckes}. Polarization therefore reduces the inequality to a quadratic-form estimate for a uniform point on the sphere. To check it, first restrict the tail parameter by $u\le c l$, which selects the range where Gaussian normalization has the required exponential tail. Let $g$ be a standard Gaussian vector. Represent a sphere point by $g/\|g\|$. The event $\|g\|^2\ge l/2$ holds outside an exponentially small probability by the chi-square lower tail. On that event use the centered Gaussian quadratic-form bound, and polarize. For larger $u$, increasing the constant makes the right side dominate the deterministic bound by twice the operator norm. Spherical concentration also gives the weaker bound $C\|M\|\sqrt{u/l}$; in the first range it follows by bounding the Frobenius norm by the square root of the dimension times the operator norm, and in the second range it follows from the same deterministic bound. For complex diagonal $M$ apply this to real and imaginary parts. For a positive integer $d$, fix a compression space of dimension $d$. A $1/4$-net in that space of size at most $9^d$ and the bilinear net bound allow $u=C(d+\log^2 n)$ for compressions; this choice pays the net cardinality and leaves a superpolynomial tail. We always apply a net to the deviation from the scalar mean.

Conditional on $V,S$, use the Haar rotation on the complement on the range of $(I-P)DV$. For either $J$ in the pair $R,T$, the resulting compression error is
$O(\sqrt{\|R\|p/n}+\|R\|p/n)\ll_{\rm p}1$ by \eqref{u:rec}; the displayed power improvement follows because $2\beta+\kappa<1$, as guaranteed by the initial restriction on $\kappa$. The squared norm of the multiplying factor is $O(\tau)$ by \eqref{u:d2}. This gives the first part of \eqref{u:d3}. For the second, split indices beyond $p$ into doubling blocks starting at $p$. For any two nominal widths $j$ and $l$, ordered so that $j\le l$, which labels the smaller and larger blocks, the block of $D$ in this basis, minus its complementary mean times identity, has norm at most $C\|D\|\sqrt{l/n}$ by \eqref{u:rotate}. The mean is $o(\tau)$ with power saving by \eqref{u:d1}--\eqref{u:d2}. Weighting gives at most
\[
   C\sqrt\tau\log n\,(n/j)^{\gamma/2}(l/n)^{(1-\gamma)/2}
                    \le C(\log n)n^{-\gamma\kappa/2}
\]
for the centered contribution. The inequality substitutes the smallest permitted first-block index and the largest permitted second-block index, using that the reciprocal edge exponent lies between zero and one. Sum over $O(\log^2 n)$ pairs.

For the first part of \eqref{u:d4} include a projected coordinate vector in the range net, use the weaker rotation bound for $T$, and bound the mean term directly with \eqref{u:d1}--\eqref{u:d2}. For the second use just the two indicated vectors with $u=\log^2 n$, a tail choice large enough for the union over coordinates. We have uniformly
\begin{equation}\label{u:row}
      n e_i^\top V W V^\top e_i=1+D_{ii}+O(p\tau\sqrt{p/n}).
\end{equation}
Indeed insert $S/\sqrt n$ on both sides of $W$ and use \eqref{u:d1}. The error is $\ll_{\rm p}\sqrt\tau$ by the choice of $\kappa$. Thus $\|WV^\top e_i\|\le C\sqrt{\tau/n}$, by the maximum weight bound and the weighted row estimate, and the centered rotation error in the last estimate of \eqref{u:d4} is $O(n^\lambda\tau\log n)\ll_{\rm p}\sqrt\tau$, by the restriction of the cutoff exponent below half the dimension exponent.

\subsection{The matching pair}
Define the scalar shift $b'=-a+s_2/2$; the equality combines the allocation level with half its squared mass. Define the symmetric candidate dual slack $K$ and rectangular candidate Gram factor $Z$ by
\[
               K=b'I+D/2-A,\qquad
               Z=\sqrt n\,(V-\tfrac12 T D V) W^{1/2}.
\]
The first equality defines the dual candidate from the diagonal fluctuation. The second defines the corrected Gram factor, with the complementary reciprocal operator removing half that fluctuation. On the complementary space introduce an error matrix $E$ by writing the block of $K$ as $R^{-1/2}(I+E)R^{-1/2}$. It satisfies $\|E\|\ll_{\rm p}1$ by \eqref{u:rec} and \eqref{u:d3}. Writing $E'$ for a symmetric error on the leading space, its Schur complement in the $V$ block equals
\[
 b'I+\diag(g_j)_{j\le p}+W-\tfrac14(2s_2 I)+E'
       =\diag(g_j-a+w_j)_{j\le p}+E',\qquad
                 \|E'\|\ll_{\rm p}\tau.
\]
The first index inequality restricts the diagonal block to the leading $p$ directions. The equality substitutes the definitions of the shift and weights and cancels the scalar squared-mass terms. The next index inequality keeps the same leading block. The final norm bound follows from \eqref{u:d2}--\eqref{u:d3} and the inverse expansion for the complementary block. The inverse error is multiplied by two factors of norm $O(\sqrt\tau)$ from \eqref{u:d3}. Consequently, for some fixed positive exponent $c_1$, adding $\tau n^{-c_1} I$ makes $K$ positive semidefinite. This bounds $V(A)$ from above by $b'+O(\tau n^{-c_1})$, decreasing $c_1$ if necessary.

The squared row norms of $Z$ differ from one by $\ll_{\rm p}\sqrt\tau$, because the cross term computed next cancels the initial diagonal fluctuation, while the squared correction has smaller order. In \eqref{u:row} the cross term subtracted is
\[
 n e_i^\top T D V W V^\top e_i
   =m_T\big[D_{ii}(1+D_{ii}+O(p\tau\sqrt{p/n}))+O(p\tau^2)\big]
                      +o(\sqrt\tau).
\]
The equality replaces the complementary rotation by its scalar mean using \eqref{u:d4}, then uses \eqref{u:d2} for the leading-block contribution. Also $|m_T-1|\ll_{\rm p}1$, by the reciprocal-mean estimate \eqref{u:rec}. The squared correction costs $O(n^{2\lambda}(\log n)^2 p\tau^2)\ll_{\rm p}\sqrt\tau$, by the restrictions on the cutoff and frame exponents. All errors here save powers. Moreover
\[
                         |\tr(Z^\top K Z)/n|\ll_{\rm p}\tau .
\]
The displayed bound follows by expanding the corrected factor: the leading, cross, and squared-correction terms are respectively $s_2/2,-s_2,s_2/2$, up to a power improvement over $\tau$, and hence cancel. On the support, $g_j-a+w_j=0$ by the positive-part allocation. The complementary terms use \eqref{u:d3} and $T(-A)T=T$, which holds because each retained eigenvalue of $T$ is the reciprocal depth. Finally $\|T\|(\|D\|+|b'|)\ll_{\rm p}1$, by the cutoff bound, the quadratic-form fluctuation bound, and the allocation-level estimate. Normalizing all rows changes the factor by $\ll_{\rm p}\sqrt{n\tau}$ in Frobenius norm, by summing the squared row-normalization errors against the row masses. The energy estimate persists by expansion. Indeed $\|K\|=O(1)$ by the bounded spectral depths and the diagonal fluctuation estimate. Also $\|K Z\|_{\F}/\sqrt n=O(\sqrt\tau)$ by the allocation support and the following two bounds. The leading part uses $\|DV\|=O(\sqrt\tau)$, obtained by taking the square root of the second-moment estimate in \eqref{u:d2}; the correction uses $\|A T\|\le1$, since the product is a signed spectral projector. This proves the value in Theorem~\ref{u:thm}, with a power saving relative to $b'$.

In particular, for any optimizer $X$, for some fixed positive exponent $c_2$ we have
\begin{equation}\label{u:dres}
       \sum_i(d_i^*-b'-D_{ii}/2)^2
       =\tr((K-K_*)^2 X)=\tr(K^2 X)\le n\tau n^{-c_2}.
\end{equation}
The first equality uses the diagonal form of $K-K_*$ and the unit diagonal of $X$. The second expands the square and cancels the terms involving the optimal slack. For the inequality use $K_*X=0$, by complementary slackness, and bound $K^2$ by a constant times $K+\tau n^{-c_1}I$ plus $O(\tau^2 n^{-2c_1})I$ by the spectral theorem. This also proves the dual limit law. Indeed $b'=O(\tau)$ by its definition and \eqref{u:w}, and $D_{ii}/(2\sqrt\tau)$ are independent conditional on the spectrum with variance $s_2/(2\tau)\to t_*/(\alpha+3)$. The largest coefficient of a centered square tends to zero, so the triangular-array central limit theorem applies. The empirical averages of bounded Lipschitz tests and of second moments converge in probability by independence and uniform fourth moments. This gives weak convergence and convergence of second moments, sufficient for quadratic Wasserstein distance. The coupling error in \eqref{u:dres} vanishes on this scale.

\section{The dimension curve and quantitative stability}\label{u:curve}
We next lower bound the cost of the unit-diagonal equations for all high-value configurations, including those chosen after observing the frame.
\subsection{Uniform diagonal tests}
Choose a positive exponent $\eta$ satisfying $\eta<\gamma\kappa/100$; this inequality leaves a power margin between the middle and remaining spectral ranges. Set $m=\lfloor n^{1-\eta}\rfloor$, which defines the end of the middle range, and let $U_m$ contain the first $m$ columns of the Haar eigenbasis. For each coordinate index $i$, put $v_i=V^\top e_i$; this equality records the corresponding row of the leading frame as a column vector. Define an $m$ by $m$ diagonal matrix $L$ through
\[
 L_{jj}=1\quad(j\le p),\qquad L_{jj}=\sqrt\tau(n/j)^{\gamma/2}\quad(p<j\le m).
\]
The first equality defines unit weights; its index inequality selects the leading coordinates. The second equality defines the reciprocal-energy weights; its two index inequalities select the middle coordinates and stop at the dimension of $U_m$. These weights are nonincreasing for all sufficiently large $n$.

For a real number $z$ and a positive threshold $s$, let $[z]_s$ denote $z$ clipped to the interval from $-s$ to $s$. Define $M=(\log n)^2$ as the clipping threshold; this equality chooses a threshold whose Gaussian tail is smaller than every fixed inverse power of $n$. For a symmetric $p$ by $p$ matrix $C$ of Frobenius norm one, define its centered quadratic measurements $z_i(C)$ and their clipped, empirically centered versions $f_i(C)$ by
\[
 z_i(C)=n v_i^\top C v_i-\tr C,\qquad
 f_i(C)=[z_i(C)]_M-\frac1n\sum_l[z_l(C)]_M.
\]
The first equality subtracts the population mean of the quadratic measurement; the second clips and subtracts its empirical mean over all coordinates. For any coordinate vector $a$, define $\langle a\rangle=n^{-1}\sum_i a_i$ as its empirical average; this equality fixes the averaging convention. Write $D_f=\diag(f)$ for the diagonal matrix of the vector $f$; this equality specifies its entries. For a symmetric $m$ by $m$ matrix $Q$, define
\[
 q_i(Q)=n(U_m Q U_m^\top)_{ii}-\tr Q.
\]
This equality defines the centered quadratic measurement on the larger frame. When pairing $C$ with such a matrix, extend $C$ by zero on the additional coordinates. Fix a positive constant $K$, and define $s=\sqrt\tau\,n^{\gamma\eta/2}$; this equality sets the preliminary Frobenius scale for the larger compression.

\begin{lem}[Uniform bounds for diagonal quadratic forms]\label{diaglln}
With high probability, uniformly over the matrices $C$ above and symmetric $m$ by $m$ matrices $Q$ satisfying $\|L^{-1}Q L^{-1}\|_*\le K$, which restricts the weighted nuclear norm, the following hold for a positive constant $c_{\mathrm{abs}}$:
\begin{align}
 \langle |q(Q)|\rangle &\ge c_{\mathrm{abs}}\|Q\|_{\F}-o(\sqrt\tau),\qquad
 \langle |z(C)|\rangle=O(1),\quad \langle f(C)^2\rangle=2+o(1).\label{qfirst}
\end{align}
The inequality follows from the Gaussian second and fourth moments and uniform empirical approximation. The first equality bounds the absolute moment by the Frobenius normalization; the second equality identifies the Gaussian quadratic-form variance after clipping and empirical centering. The proof below supplies the required uniformity after orthogonalization.
If also $\|Q\|_{\F}\le K s$, which restricts the Frobenius norm to the preliminary scale, then
\begin{equation}\label{qprod}
 \langle f(C)q(Q)\rangle=2\tr(CQ)+o(\sqrt\tau).
\end{equation}
This equality is the Gaussian quadratic-form covariance identity, with the uniform clipping and orthogonalization errors established below.
\end{lem}

\begin{proof}
Let $G$ have independent standard Gaussian rows $g_i$ in dimension $m$. For a symmetric matrix $H$ of order $m$ and a Gaussian vector $g$, define $Z_H(g)=g^\top H g-\tr H$; this equality centers the Gaussian quadratic form. We first work before orthogonalization. Let $\epsilon_i$ be independent uniform random signs, independent of $G$. For a class $\mathcal{H}$ of real functions on $\R^m$, define the expected signed supremum
$\mathcal{R}(\mathcal{H})=\E\sup_{h\in\mathcal{H}}|n^{-1}\sum_i\epsilon_i h(g_i)|$; this equality defines the quantity used in symmetrization. Let $\mathcal{R}_Q$ be its value for the class of $Z_H$ whose weighted nuclear norm is at most $4K$. Then
\[
 \mathcal{R}_Q\le \frac{4K}{n}\E\Big\|\sum_i\epsilon_i Lg_i g_i^\top L\Big\|
                    +O_K(n^{-1/2})
 \le (\log n)^{O(1)}\sqrt{\tr L^2/n}
 \le (\log n)^{O(1)}\sqrt\tau\, n^{-(1-\gamma)\eta/2}.
\]
The first inequality uses operator/nuclear duality for the quadratic term and bounds its trace term separately. The second applies the conditional matrix-series estimate~\cite{tropp} with Gaussian norm bounds. The third substitutes the sum of the squared weights. In detail, $\tr L^2\le p+C_1\tau n^\gamma m^{1-\gamma}$, by summing the power-law weights and comparing the tail with its integral, for a fixed positive constant $C_1$. The square sum has norm at most $\max_i\|Lg_i\|^2\|GL\|^2$. The Gaussian norm estimates and $\|GL\|\le\|G\|$, by submultiplicativity and the bound of one on the diagonal weights, give the claimed expectation. For matrices supported on the first $p$ coordinates with Frobenius norm at most four, allowing an added constant of modulus at most one, denote the corresponding expected signed supremum by $\mathcal{R}_C$. Its bound is
\[
             \mathcal{R}_C=O((p+1)/\sqrt n)=O(n^{-3\kappa}).
\]
The first equality follows from Frobenius duality and the second moment of the signed Gaussian sum. The second substitutes the leading-frame dimension and uses the initial restriction on $\kappa$.

Symmetrization and contraction \cite{lt} give uniform deviations of the empirical absolute moments of the first class of order $o(\sqrt\tau)$ with high probability. Here and below, a strict power saving in expectation absorbs all fixed logarithmic factors by Markov's inequality. The same holds for the signed first moments, and for $(|Z_H|-sM)_+$. For the second class the first absolute moment and the first two clipped moments have uniform deviations $O(n^{-2\kappa})$ with high probability. For a product of one function from each class clipped respectively at $sM,M$, uniform deviations are $o(\sqrt\tau)$, since the expected deviation is at most
\[
                 O(M\mathcal{R}_Q+sM\mathcal{R}_C).
\]
For clarity, divide each clipped class by its clipping bound, write the product as the difference of two squares of half-sums and half-differences, and apply contraction on $[-1,1]$ before restoring the scales.

Under $\|H\|_{\F}\le 4K s$, which restricts the first class to its Frobenius scale, the mean of $(|Z_H|-sM)_+$ is $O_K(s e^{-c_K M})$ by Gaussian quadratic tails. Thus in the product one may unclip the first factor, with total error $o(\sqrt\tau)$ for empirical and population averages, even after multiplication by $M$. In population one may also unclip the second factor by the same tail bound and Cauchy--Schwarz. Subtracting the empirical means in the product still gives the population covariance up to $o(\sqrt\tau)$, since the empirical mean of the centered first class is uniformly $o(\sqrt\tau/M)$. For the matrices $H_1,H_2$ defining the two quadratic forms, the resulting population covariance is $2\tr(H_1 H_2)$. For the first absolute moments we use $\E|Z_H|\ge c\|H\|_{\F}$, from the second and fourth Gaussian moments.

Let $J$ be the upper triangular factor with positive diagonal in the thin QR decomposition $G/\sqrt n=U_m J$; this equality defines the triangular factor and realizes the Haar frame from a Gaussian matrix. With high probability
$\|J^\top J-I\|=O(n^{-\eta/2})$ by the Gaussian singular-value bounds, and on the leading $p$ columns the corresponding Gram error is $O(\sqrt{p/n})$, by the Gaussian singular value bounds. For a matrix $Q$, define $H_Q=J^{-1}QJ^{-\top}$; this equality expresses its Haar quadratic form in Gaussian coordinates. Apply the same transformation to the zero-padded matrix $C$ to define $H_C$. This retains the weighted bound with factor four. Indeed $\|L^{-1}J^{-1}L\|\le\|J^{-1}\|$ because the squared weighted norm $\|L^{-1}x\|^2$ is a nonnegative combination of squared suffix norms, and suffixes of an upper triangular product use only the corresponding suffix of the input. The sample centering of $Z_{H_Q}$ gives exactly $q(Q)$. Also $\|H_Q\|_{\F}\asymp\|Q\|_{\F}$ because the singular values of $J$ and its inverse are bounded above and away from zero on the Gram-concentration event.

The transformed $H_C$ is supported on the first $p$ coordinates. Its Frobenius norm is $1+o(1)$, and $z_i(C)=Z_{H_C}(g_i)+\tr H_C-\tr C$, by substitution of the QR factorization in the quadratic measurement. The shift has size $O(\sqrt p\sqrt{p/n})=o(1)$, by the leading Gram bound, Cauchy--Schwarz for the trace pairing, and the restriction on $\kappa$. The second clipped moment after centering therefore gives $2+o(1)$. Finally
\[
 |\tr(H_C H_Q)-\tr(CQ)|\le O(n^{-\eta/2})\|C\|_{\F}\|Q\|_{\F}
                        =o(\sqrt\tau)
\]
in the product assertion. The inequality applies the Gram error to the two factors in the trace pairing. The equality substitutes the Frobenius scale and uses that $\gamma$ is strictly less than one. Indeed $J^{-\top}J^{-1}=(JJ^\top)^{-1}$ by reversing the factors when inverting. Thus $\|J^{-\top}J^{-1}-I\|=O(n^{-\eta/2})$ because $JJ^\top$ has the same eigenvalues as $J^\top J$, all within the Gram error of one. All events apply simultaneously to these random transformed matrices. This proves the lemma.
\end{proof}

\subsection{The cost in the remaining eigenvectors}
Let $R_f$ be the restriction of $R$ to spectral indices beyond $m$, extended by zero. For each test matrix $C$, take $f$ to be its clipped, centered measurement vector. Uniformly in $C$, with high probability,
\begin{equation}\label{farrotation}
 V^\top D_f R_f D_f V\preceq (1+o(1)) V^\top D_f^2 V + o(1)I.
\end{equation}
The matrix inequality follows by replacing the complementary rotation by its mean and uniformly controlling the compression error, as detailed next. Given $V$, the remaining rotation is Haar. The conditional mean of $R_f$ is $(1+o(1))(I-P)$ by \eqref{u:mean} and the bound $O((m/n)^{1-\gamma})$ for the omitted mass. Its norm is $O(n^{\gamma\eta})$. Use \eqref{u:rotate} with $u=n^{1-2\kappa}$, chosen to dominate the test-matrix mesh entropy, on the projected range of $D_f V$ for a mesh of $C$ of Frobenius radius $n^{-5}$. The cost of the mesh and the subspace nets is $\exp(O(p^2\log n))$, while the error after multiplication by the two outer factors is $O(M^2 n^{\gamma\eta-\kappa})=o(1)$, because the restriction on $\eta$ leaves a fixed negative power after the logarithmic factor. Extension off the mesh follows from the Lipschitz bound $2(n+\sqrt p)$ for $C\mapsto f(C)$ in maximum norm. This proves \eqref{farrotation}.

Fix a positive constant $K_0$. Consider simultaneously all feasible $X$ satisfying $\tr(AX)/n\ge-K_0\tau$; this inequality restricts the objective loss to a constant multiple of its critical scale. Choose a Gram factor $Y$ with $X=YY^\top$, which exists by positive semidefiniteness. Split it as $Y=Y_1+Y_2+Y_3$; this equality is its orthogonal projection onto the leading, middle, and remaining spectral intervals $[1,p]$, $(p,m]$, and $(m,n]$. Define the normalized larger compression $Q$, leading compression $B$, and remaining energy $E_3$ by
\[
 Q=U_m^\top X U_m/n,\quad B=V^\top X V/n,\quad
 E_3=\tr(Y_3^\top(-A)Y_3)/n .
\]
The first equality defines the larger compression, the second defines its leading principal block, and the third defines the remaining energy. All contributions from indices beyond $p$ to the energy loss are nonnegative and sum to $O(\tau)$ because $-g_1=o(\tau)$ by the local edge approximation at the first eigenvalue. The gap bounds give
\[
 \|L^{-1} Q L^{-1}\|_* =O(1),\qquad
 \|Y_2\|_{\F}/\sqrt n=O(n^{-\gamma\kappa/2}),\quad
 \|Y_3\|_{\F}/\sqrt n=O(s).
\]
The first equality bounds the weighted trace of the positive matrix $Q$ by the energy and the unit total trace. The second equality uses the minimum middle depth; the third uses the minimum remaining depth. Both latter bounds follow by dividing the energy bound by the corresponding depth from \eqref{u:gaps} and taking square roots. By the unit diagonal, the empirical absolute mean of $q(Q)$ is $O(s)$, since dropping $Y_3$ changes the squared row lengths by this much in absolute mean by Cauchy--Schwarz. Hence $\|B\|_{\F}\le\|Q\|_{\F}=O(s)$: the inequality is contraction under principal compression, and the equality follows from \eqref{qfirst}. Also $\tr B=1-O(n^{-\gamma\kappa})$ by the total trace constraint and the minimum depth outside the leading block.

Choose $C=B/\|B\|_{\F}$; this equality normalizes the nonzero leading block, whose trace tends to one. Applying \eqref{qprod} to the diagonal equations after multiplication by $f(C)$ gives
\[
 2\|B\|_{\F}=-2\tr(Y_3^\top D_f Y_1)/n+o(\sqrt\tau).
\]
This equality applies \eqref{qprod} to the diagonal equations and separates the leading interaction with the remaining factor. Indeed $\langle f\rangle=0$ by empirical centering. The omitted cross and square terms cost $O(Ms n^{-\gamma\kappa/2}+Ms^2)=o(\sqrt\tau)$ by Cauchy--Schwarz, the preceding factor bounds, and the chosen exponent hierarchy. Cauchy--Schwarz in the energy norm gives
\[
 \big|\tr(Y_3^\top D_f Y_1)/n\big|^2
       \le E_3\,\tr(B V^\top D_f R_f D_f V)
       \le E_3(2+o(1)).
\]
The first inequality is Cauchy--Schwarz with the positive depth operator on the remaining eigenspace and its inverse $R_f$. The second uses \eqref{farrotation} and the next bound for the leading quadratic term:
\[
 \tr(B V^\top D_f^2 V)
  =(\tr B)\langle f^2\rangle+\|B\|_{\F}\langle f^2 z(C)\rangle=2+o(1)
\]
The first equality substitutes the centered measurement of the normalized matrix $C$. The second uses \eqref{qfirst}, the trace convergence, and $M^2s=o(1)$, which follows from the chosen scales. Since $E_3=O(\tau)$ by the total-energy bound, the preceding Cauchy--Schwarz inequality first gives $\|B\|_{\F}=O(\sqrt\tau)$ by the tested diagonal equation. Substitution back into that equation then gives $E_3\ge\|B\|_{\F}^2/2-o(\tau)$, after dividing its squared form by the asymptotic factor two. Define $\mathcal{E}$ to be the sum of the leading spectral cost and half the squared Frobenius norm of its argument. Dropping the nonnegative middle cost then gives
\begin{equation}\label{sharpenergy}
 \mathcal{E}(B)=\sum_{i\le p}g_i B_{ii}+\tfrac12\|B\|_{\F}^2,\qquad
  -\tr(AX)/n\ \ge\ \mathcal{E}(B)-o(\tau).
\end{equation}

The equality defines the effective energy $\mathcal{E}$; its index inequality restricts the linear term to the leading $p$ coordinates. The final inequality combines the remaining-energy lower bound with the leading spectral cost and drops the nonnegative middle cost.

\subsection{Solving and attaining the variational problem}
Every little-oh in \eqref{sharpenergy} has a fixed power saving. In particular, the reciprocal trace error at the far cutoff has saving $\eta(1-\gamma)$, and in \eqref{qprod} one uses $s n^{-\eta/2}=\sqrt\tau\,n^{-(1-\gamma)\eta/2}$, by substitution of the preliminary Frobenius scale.

Define the trace-normalized matrix $\bar{B}=B/\tr B$; this equality rescales the positive leading block to have trace one. Substituting it in \eqref{sharpenergy} costs $o(\tau)$ because both terms in $\mathcal{E}$ are $O(\tau)$. This preserves rank. The minimum over trace-one positive matrices of rank at most $r$ occurs with eigenvalues in decreasing order in the first $r$ slots, by the trace rearrangement inequality. Let $a_r$ be the unique finite-dimensional level giving total mass one on the first $r$ available slots. The minimizing matrix is
\[
 W_r=\diag\big((a_r-g_i)_+\one_{i\le r}\big)_{i\le p},
              \qquad \tr W_r=1 .
\]
The first equality defines the minimizing diagonal allocation. Its indicator inequality enforces the rank cap, and its outer index inequality restricts the matrix to the leading frame. The last equality is the defining mass constraint for $a_r$. This finite-dimensional level is distinguished from the limiting level $a_c$. When $r/N$ tends to a positive real $c$, \eqref{u:edge} gives $a_r/\tau\to a_c$ and $\mathcal{E}(W_r)/\tau\to\Psi(c)$ by Riemann sums. Below the critical ratio, $a_c=1/c+h(c)/(1+\gamma)$ by integrating the mass constraint over the full allowed interval. At and above the critical ratio, $a_c=t_*$ because the unconstrained support is already available. Integration gives the stated curve. Its derivative is $-(a_c-h(c))^2/2<0$ below the critical ratio, since the allocation is strictly positive at the end of the allowed interval.

Repeat the primal construction of Section~\ref{u:cert} with $W_r,a_r$ in place of $W,a$. The estimates there use trace one and maximum weight $O_c(\tau)$, together with $g_i-a_r+(W_r)_{ii}=0$ on the support by the positive-part definition; this identity supplies the trace cancellation. Below the critical ratio the new $K$ need not be positive, but $\|KZ\|_{\F}/\sqrt n=O_c(\sqrt\tau)$ still follows from the same support cancellation and correction bounds, so the normalization argument still applies. The normalized factor has at most $r$ nonzero columns and earns $-a_r+\tr W_r^2/2+o(\tau)=-\mathcal{E}(W_r)+o(\tau)$, by multiplying the support identity by the weights and summing their unit total mass. Take $K_0$ above the limiting loss. Monotonicity and continuity upgrade pointwise convergence to uniform convergence on compact intervals by a finite grid. This proves the rank-constrained value assertion. In particular all optimizers must have rank at least $(c_*-o(1))N$.

\subsection{A uniform finite-size error for the value curve}\label{sec:value-rate}
We keep the preceding errors on their natural scales: value errors are measured in units of $\tau$, row and diagonal-test errors in units of $\sqrt\tau$, and operators approximating the identity in units of one. This distinction is essential when converting row normalization into objective accuracy. We retain a conservative fixed power so that the rank ratio and accuracy target may vary with dimension.

Use the fixed positive exponents $\kappa,\lambda,\eta$ chosen in the certificate and empirical-process arguments. Let $\theta$ be the minimum of the following positive quantities:
\[
\begin{gathered}
 \delta,\quad \beta\gamma,\quad \lambda(1-\gamma)/\gamma,
 \quad (1-\beta-\kappa)(1-\gamma),\quad \eta(1-\gamma)/2,\quad
 \kappa-\gamma\eta,\quad \kappa,\\
 1/2-\beta-3\kappa/2,\quad \beta/2-\kappa-2\lambda,
 \quad (1-2\beta-\kappa)/2,\quad \gamma\kappa/2,
 \quad \beta/2-\lambda,\quad \beta.
\end{gathered}
\]
Table~\ref{tab:budget} gives the role of each exponent. Define $a_0=\theta/100$, leaving room for logarithmic factors and the conversion of mean errors to probability bounds. The restrictions on $\kappa,\lambda,\eta$ imply positivity. In particular $10\kappa<1-2\beta$ handles both row and covariance errors, while $10\kappa<\beta$ and $20\lambda<\beta$ leave a positive margin in the quadratic row correction. The cutoff $\eta<\gamma\kappa/100$ separates the middle and far blocks.

\begin{longtable}{@{}p{.235\linewidth}p{.505\linewidth}p{.19\linewidth}@{}}
\caption{Normalized errors and their power savings. Fixed logarithmic factors are suppressed. The estimates cited in the first column give the middle column; the last column substitutes the fixed dimension and cutoff scales.}\label{tab:budget}\\
\toprule Error and reference & Bound after normalization & Exponent\\\midrule
\endfirsthead
\toprule Error and reference & Bound after normalization & Exponent\\\midrule
\endhead
Spectral error, \eqref{u:edge}, \eqref{u:mean} & Depth error divided by $\tau$, and reciprocal-mean error: $O(n^{-\delta})$. & $\delta$\\
Allocation Riemann sum & Energy error divided by $\tau$: $O(N^{-\gamma})$, by the $\gamma$-H\"older profile. & $\beta\gamma$\\
Reciprocal cutoff, \eqref{u:rec} & Removed reciprocal mean: $O(n^{-\lambda(1-\gamma)/\gamma})$, by integration up to depth $n^{-\lambda}$. & $\lambda(1-\gamma)/\gamma$\\
Omitted reciprocal mass & Mean on indices between $N$ and $p$: $O((p/n)^{1-\gamma})$, by \eqref{u:gaps}. & $(1-\beta-\kappa)(1-\gamma)$\\
Weighted tests and QR, \eqref{qprod} & $\mathcal R_Q/\sqrt\tau$ and $s n^{-\eta/2}/\sqrt\tau$: $O(n^{-\eta(1-\gamma)/2})$. & $\eta(1-\gamma)/2$\\
Far rotation, \eqref{farrotation} & Operator deviation from its scalar mean: $O(M^2 n^{\gamma\eta-\kappa})$. & $\kappa-\gamma\eta$\\
Leading empirical class & First and clipped second moment errors: $O(n^{-2\kappa})$ outside probability $O(n^{-\kappa})$; $sM\mathcal R_C/\sqrt\tau=O(Mn^{-2\kappa})$. & $\kappa$ retained\\
Gaussian versus Haar row, \eqref{u:row} & Row error divided by $\sqrt\tau$: $O(p\sqrt\tau\sqrt{p/n})$. & $1/2-\beta-3\kappa/2$\\
Squared row correction & Squared correction divided by $\sqrt\tau$: $O(n^{2\lambda}(\log n)^2p\tau^{3/2})$. & $\beta/2-\kappa-2\lambda$\\
Covariance, \eqref{u:d2} & Both errors divided by $\tau$: $O(\sqrt{p/(n\tau)}+\tau)$. The first term also bounds the complementary compression in \eqref{u:d3}. & $(1-2\beta-\kappa)/2$\\
Weighted rotation, \eqref{u:d3} & $\|R^{1/2}DR^{1/2}\|$, and $\|Y_2\|_{\F}/\sqrt n$: $O((\log n)^C n^{-\gamma\kappa/2})$. & $\gamma\kappa/2$\\
Centered corrected row, \eqref{u:d4} & Centered rotation error divided by $\sqrt\tau$: $O(n^\lambda\sqrt\tau\log n)$. & $\beta/2-\lambda$\\
Quadratic weights and mesh & $\|W^2\|/\tau=O(\tau)$ by the maximum weight bound; mesh size $N^{-1}$. & $\beta$\\
\bottomrule
\end{longtable}

Let $\mathsf S_n$ denote the spectral event in \eqref{u:edge}--\eqref{u:mean}, using one fixed edge window containing the compact rank interval and the unrestricted allocation. The hypotheses assert that its probability tends to one; they do not specify a power bound for its complement. We keep that probability separate.

\begin{prop}[Uniform value remainder]\label{prop:value-rate}
Fix positive constants $c_0,c_1,K_0$ with $c_0<c_1$. Conditional on every spectral list in $\mathsf S_n$, there is a Haar-frame event of probability at least $1-Cn^{-a_0}$ on which the following conclusions hold simultaneously. Constants depend only on these fixed constants and the spectral hypotheses. For every integer $r$ with $c_0N\le r\le c_1N$,
\[
 \big|V^{[r]}(A)+\tau\Psi(r/N)\big|\le C\tau n^{-a_0},
 \qquad \big|V(A)+\tau\Psi(c_*)\big|\le C\tau n^{-a_0}.
\]
The first bound combines a uniform effective-energy inequality with simultaneous capped constructions; the second uses the unrestricted certificates. Moreover, for every feasible $X$ with $-\tr(AX)/n\le K_0\tau$, let $\bar B$ be its trace-normalized leading compression. Then
\begin{equation}\label{rank:uniform-energy}
 \mathcal{E}(\bar B)\le-\tr(AX)/n+C\tau n^{-a_0}.
\end{equation}
This is the quantitative form of \eqref{sharpenergy}, including trace normalization. The event is common to all such $X$, even when they are selected after observing the entire eigenbasis. Unconditionally its failure probability is at most $\Prob(\mathsf S_n^c)+Cn^{-a_0}$.
\end{prop}
\begin{proof}
\smalltitle{Certificate event and its finite union.}
Condition on a list in $\mathsf S_n$. The unrestricted allocation and the at most $n$ capped allocations are now deterministic. Their traces are one, their largest weights are uniformly $O(\tau)$, and they are supported in the first $p$ slots. Fix any positive tail exponent $B_0$. In the Gaussian estimates use moment order $C_{B_0}\log n$; in the rotation estimates use net parameter $C_{B_0}(d+\log^2 n)$ for a compression of dimension $d$. Markov's inequality for the former and \eqref{u:rotate} for the latter give joint failure at most $n^{-B_0}$ after the union over coordinates, dyadic blocks and allocations, by increasing $C_{B_0}$. Their costs are fixed logarithmic factors. One auxiliary Gram square root may serve the entire list.

For the reciprocal mean, add the spectral error, omitted leading mass and cutoff mass in the table. The covariance and complementary-compression errors have the indicated powers after division by $\tau$; the latter follows from $\|R\|=O(n^{\beta-\gamma\kappa})$ in the bound $O(\sqrt{\|R\|p/n}+\|R\|p/n)$. The weighted inverse perturbation also includes $|b'|\|R\|=O(n^{-\gamma\kappa})$, which is smaller than the retained weighted-rotation bound. Inverting this perturbation of the identity preserves the power, since its operator norm tends to zero. The Schur-complement error is multiplied by two factors of size $O(\sqrt\tau)$, giving an error of order $\tau$ times the same relative bound.

For row normalization, let $\varepsilon_{\rm row}$ be the maximum squared-row error divided by $\sqrt\tau$. The table, reciprocal-mean estimate and \eqref{u:d1} give $\varepsilon_{\rm row}\le C(\log n)^C n^{-\theta}$. The additional products $D_{ii}^2/\sqrt\tau$ and $p\tau^{3/2}$ have larger power margins by the restrictions on $\kappa,\lambda$. The change in Gram factor divided by $\sqrt n$ is at most $C\sqrt\tau\,\varepsilon_{\rm row}$, by the reverse triangle inequality on each row. In the objective expansion its linear term pairs this change with $KZ/\sqrt n$, whose Frobenius norm is $O(\sqrt\tau)$, and its quadratic term uses bounded $\|K\|$. The objective error is at most $C\tau(\varepsilon_{\rm row}+\varepsilon_{\rm row}^2)$. Thus row normalization loses no power of the value scale. This proves the simultaneous construction errors, and the unrestricted upper certificate, with relative error at most $Cn^{-\theta/2}$ after absorbing logarithms.

\smalltitle{A single event for adaptive matrices.}
The expected suprema in Lemma~\ref{diaglln} are over the entire prescribed classes. After division by $\sqrt\tau$, the weighted-class and clipped-product deviations are at most $C(\log n)^C n^{-\theta}$ in expectation. The leading-class contribution is $sM\mathcal R_C/\sqrt\tau$, with $\mathcal R_C=O(n^{-3\kappa})$; the choice of $\eta$ leaves more than $2\kappa$ in this product. Markov's inequality at threshold $n^{-\theta/4}$ gives failure at most $Cn^{-\theta/2}$ for all sufficiently large $n$: every fixed logarithmic factor is eventually smaller than $n^{\theta/4}$. The finite list of absolute, first, second and product tests changes only the constant. Leading first and clipped second moments have the stronger bounds recorded in the table.

The QR event has failure smaller than any prescribed fixed inverse power. Its covariance change contributes $s n^{-\eta/2}/\sqrt\tau$, and its leading trace shift is $O(p/\sqrt n)$; the table covers both. Gaussian clipping tails are a fixed polynomial times $\exp(-c(\log n)^2)$ and hence smaller than every fixed inverse power eventually. Consequently the empirical estimates in \eqref{qfirst}--\eqref{qprod} hold uniformly, with errors at most their natural scales times $Cn^{-\theta/4}$.

The far-rotation net has logarithmic cardinality $O(p^2\log n)$. Its tail parameter is $n^{1-2\kappa}$, and $2\beta+4\kappa<1$ follows from the original restriction on $\kappa$. The union bound therefore fails with probability at most $C\exp(-c n^{1-2\kappa})$. Its operator error has the table's exponent. Its scalar-mean error is $O(n^{-\delta}+n^{-\eta(1-\gamma)})$, by the reciprocal-mean hypothesis and the mass omitted before $m$. These events precede the choice of $C,Q,X$.

\smalltitle{Converting the tested identity into energy.}
On that event consider all feasible matrices in the fixed objective range. The proof of \eqref{sharpenergy} gives the preliminary bounds on $Q$, $B$ and the three factors uniformly. The two omitted terms in the tested diagonal equation, divided by $\sqrt\tau$, have total size
\[
 O\!\left(Mn^{-(\gamma\kappa-\gamma\eta)/2}
              +Mn^{-\beta/2+\gamma\eta}\right).
\]
This substitutes $s=\sqrt\tau n^{\gamma\eta/2}$ into the cross and square terms. Each displayed power is at least $\theta/2$, by the restrictions on $\eta$ and the presence of $\gamma\kappa/2$ and $\beta$ in the definition of $\theta$.

The variance factor in the energy Cauchy--Schwarz estimate differs from two by at most $Cn^{-\theta/4}$. Its three errors are the empirical second moment, the trace deficit $O(n^{-\gamma\kappa})$, and $O(M^2s)$ from the centered row measurement; the last has exponent $(\beta-\gamma\eta)/2$, larger than $\theta/4$. Add the far-rotation errors just bounded. Since the remaining energy is $O(\tau)$, the tested identity first yields $\|B\|_{\F}=O(\sqrt\tau)$. Squaring that same identity and dividing by the variance factor now costs at most $C\tau n^{-\theta/4}$. This proves the unnormalized energy inequality at that rate, uniformly over the objective range.

Finally $\tr B=1-O(n^{-\gamma\kappa})$ by the depth gap beyond $p$. Both the linear cost and squared Frobenius norm of $B$ are $O(\tau)$. Dividing them by its trace and squared trace costs at most $C\tau n^{-\gamma\kappa}$. This proves \eqref{rank:uniform-energy} with room to spare. The same event and error will be used in Theorem~\ref{thm:rank-stability}.

\smalltitle{Allocation and probability accounting.}
On the fixed compact window the rescaled depths have error $O(n^{-\delta})$. Riemann sums for the $\gamma$-H\"older profile and its positive-part allocations have error $O(N^{-\gamma})$. Near the mass-one level, the active interval has a uniform positive length, which bounds the slope of the mass function below. The same errors therefore bound the allocation level and its normalized energy, uniformly over the integer caps in the interval. The mesh contributes $N^{-1}$. All these exponents occur in the budget.

The common empirical event fails conditionally with probability at most $Cn^{-\theta/2}$, while the auxiliary construction event fails with probability at most $n^{-B_0}$. The probability of a frame for which no auxiliary draw works is at most that joint failure probability, since every draw fails on such a frame. The feasible constructions therefore exist on a Haar-frame event with those bounds. Choose $B_0>1$, combine the events, and weaken both probability and error bounds to $Cn^{-a_0}$. Apply \eqref{rank:uniform-energy} to each constrained optimizer and compare with its construction to obtain the first assertion. The unrestricted primal--dual pair gives the second. Adding the spectral failure probability proves the unconditional statement.
\end{proof}

\subsection{Stability under a rank constraint}
The value calculation also identifies all configurations that nearly attain a rank-constrained optimum. A difficulty is that the set of positive matrices with a rank bound is not convex. We first separate the cost of their eigenvalues from the cost of placing their eigenspaces incorrectly. This avoids applying strong convexity on a nonconvex feasible set.

\begin{lem}[Rank-constrained allocation stability]\label{lem:rank-allocation}
Fix positive constants $c_0,c_1$ with $c_0<c_1$, which specifies a nonempty compact interval of rank ratios. Let $r$ be an integer with $c_0N\le r\le c_1N$; these inequalities restrict the rank to that interval. Let $B$ be positive semidefinite of order $p$, of trace one and rank at most $r$. Suppose its excess effective energy is $o(\tau)$, uniformly over the matrices and ranks under consideration. Then
\[
 \|B-W_r\|_{\F}=o(\sqrt\tau),\qquad \|B-W_r\|_*=o(1).
\]
The first conclusion follows from the shifted convex minimization below, after controlling mass outside the first $r$ coordinates. The second uses the rank bound on the difference of the two matrices.
\end{lem}
\begin{proof}
Let $G$ be the diagonal matrix of the first $p$ depths. Write $\lambda_1,\ldots,\lambda_r$ for the eigenvalues of $B$ in decreasing order, padding with zeros as needed, and let $w_i$ be the $i$th diagonal entry of $W_r$. Define the nonnegative rearrangement error $R$ and scalar energy excess $S$ by
\[
 R=\tr(GB)-\sum_{i=1}^r g_i\lambda_i\ge0,\qquad
 S=\sum_{i=1}^r\bigl(g_i\lambda_i+\lambda_i^2/2-g_iw_i-w_i^2/2\bigr).
\]
Trace rearrangement pairs decreasing eigenvalues with increasing depths, so the cost of misalignment is nonnegative. The scalar excess measures the remaining cost after that rearrangement. The scalar allocation minimizes a strictly convex quadratic on the probability simplex. Consequently,
\[
 \mathcal{E}(B)-\mathcal{E}(W_r)=R+S,\qquad
 S\ge\frac12\sum_{i=1}^r(\lambda_i-w_i)^2\ge0.
\]
The equality separates the linear trace term from its rearranged version; the Frobenius norm is invariant under diagonalization. The first inequality uses quadratic expansion and the nonnegative first-order term at the simplex minimizer. The second uses nonnegativity of every square. Thus both the rearrangement error and the squared eigenvalue error are $o(\tau)$.

The following quantitative form proves the lemma. Let $u$ be a nonnegative upper bound for the energy excess divided by $\tau$. We may take $u$ bounded. Write
\[
 d_n=\max_{1\le j\le(c_1+2)N}|g_j/\tau-h(j/N)|,\qquad
 v=u+d_n+N^{-1}.
\]
The maximum is over integer indices in an enlarged edge window. The two definitions keep the depth approximation and the rounding cost explicit. Write $\Pi_j$ for the coordinate projection onto indices strictly larger than $j$. Then
\begin{align}
 \sum_{i=1}^r|\lambda_i-w_i|&\le \sqrt{2r\tau u},\qquad
 \operatorname{Tr}(\Pi_r B)\le C\sqrt v,\label{rank:mass}\\
 \|(I-\Pi_r)B\Pi_r\|_*&\le C v^{1/4},\qquad
 \|B-W_r\|_{\F}\le C\sqrt\tau\,v^{1/4},\qquad
 \|B-W_r\|_*\le C v^{1/4}.\label{rank:quant}
\end{align}
The eigenvalue bound is Cauchy--Schwarz applied to the estimate for $S$. For a real diagonal matrix, its positive part replaces each negative diagonal entry by zero. To prove the mass bound, truncate $G$ entrywise at depth $g_r$ on its diagonal. This leaves the rearranged cost unchanged, since $B$ has at most $r$ nonzero eigenvalues. Rearrangement for the truncated matrix therefore gives, for a positive integer $\ell$ with $r+\ell\le p$,
\[
 u\tau\ge R\ge\tr((G-g_rI)_+ B)
       \ge(g_{r+\ell}-g_r)\tr(\Pi_{r+\ell}B).
\]
The first inequality discards $S$. The second subtracts the truncated rearrangement inequality. The last uses monotonicity of the depths beyond the strip.

For small $v$ take $\ell=\lceil N\sqrt v\rceil$, so the enlarged edge window covers the strip. The derivative of $h$ has a positive minimum $b_0$ on $[c_0,c_1+2]$. Thus
\[
 (g_{r+\ell}-g_r)/\tau\ge b_0\ell/N-2d_n
                      \ge (b_0/2)\sqrt v .
\]
The first bound is the mean value theorem with two depth errors. The second holds for sufficiently small $v$ since $d_n\le v$. The far trace is consequently $O(u/\sqrt v)$. By the variational bound for the trace on an $\ell$-dimensional space, the intervening trace is at most
\[
 \ell\max_i w_i+\sqrt{2\ell\tau u}=O(\sqrt v).
\]
Here we compare the largest $\ell$ eigenvalues with the allocation by Cauchy--Schwarz, padding by zeros if necessary. The estimate uses $\max_i w_i=O(\tau)$ and $\ell/N\le\sqrt v+1/N$. Adding the two traces proves \eqref{rank:mass}. If $v$ is bounded below, the mass estimate follows directly from trace one.

Factor $B$ as a Gram matrix. The nuclear norm of its off-diagonal block is at most the geometric mean of the two block traces by the product inequality for Frobenius norms. This gives the first bound in \eqref{rank:quant}. For the second, increase every depth after rank $r$ by $t=(a_r-g_r)_+$. This is a sufficient nonnegative shift to put every excluded depth above the allocation level. It makes all excluded depths at least $a_r$, so $W_r$ minimizes the shifted energy over the full convex set of positive semidefinite trace-one matrices. Quadratic expansion there gives
\[
 \tfrac12\|B-W_r\|_{\F}^2
 \le \mathcal{E}(B)-\mathcal{E}(W_r)+t\tr(\Pi_r B)
 \le C\tau\sqrt v .
\]
The first-order term at the shifted minimizer is nonnegative. The second bound uses \eqref{rank:mass}, $t=O(\tau)$ from the compact rank range, and the assumed energy bound. Finally $B-W_r$ has rank at most $2r$ by subadditivity. Its nuclear norm is therefore at most $\sqrt{2r}$ times its Frobenius norm. This proves the last bound and, as the depth error and excess vanish, the lemma.
\end{proof}

For a rank cap $r$ in the compact proportional range just considered, write $W_{r,n}$ for the order-$n$ diagonal matrix obtained by extending $W_r$ by zeros. The extra subscript emphasizes dependence on the finite depth list. For a feasible matrix $X$, let $\lambda_j(X)$ denote its eigenvalues in decreasing order, counted with multiplicity.
\begin{thm}[All near-optimal rank-constrained configurations]\label{thm:rank-stability}
Under the Haar hypotheses, fix a compact interval of positive rank ratios and a deterministic positive sequence $\varepsilon_n$ tending to zero. With probability tending to one, uniformly over ranks whose ratio $r/N$ lies in that interval and all feasible matrices $X$ of rank at most $r$ whose rank-constrained objective gap is at most $\varepsilon_n\tau$,
\[
 \left\|X/n-UW_{r,n}U^\top\right\|_*
       \le C(\varepsilon_n+n^{-a_0})^{1/4}.
\]
This estimate uses the power remainder from Proposition~\ref{prop:value-rate} and the alignment estimate \eqref{rank:quant}. The sum of the absolute differences between the ordered eigenvalues of $X/n$ and those of $W_{r,n}$ is at most $C(\varepsilon_n+n^{-a_0})^{1/2}$, as shown below.

For each bounded Lipschitz function $\varphi$ on the real line, the corresponding spectral assertion is
\[
 \frac1N\sum_{j=1}^r\varphi\!\left(N\lambda_j(X)/n\right)
 -\int_0^{r/N}\varphi\!\left(u_{r/N}(x)\right)\,\dd x=o(1).
\]
The summation begins at the first eigenvalue and includes all $r$ permitted eigenvalues, including zeros. The equality follows from the nuclear approximation and the allocation Riemann sums. Equivalently, the finite spectral measure with masses $1/N$ at the rescaled first $r$ eigenvalues converges weakly to the pushforward of length measure on the allocation interval. If the limiting ratio exceeds $c_*$, this limiting measure includes an atom at zero of mass equal to that excess.
\end{thm}
\begin{proof}
Put $u_n=\varepsilon_n+n^{-a_0}$ to collect the two sources of error. The compact value bound puts every admissible configuration in the objective range of \eqref{sharpenergy}. Its leading compression has trace deficit $O(n^{-\gamma\kappa})$ by the spectral gap beyond $p$. The uniform inequality \eqref{rank:uniform-energy} and the value estimate in Proposition~\ref{prop:value-rate} give an energy excess at most $C\tau u_n$ for the trace-normalized compression, by subtracting the cost of the matching allocation. The terms $d_n$ and $N^{-1}$ in \eqref{rank:mass} are $O(n^{-a_0})$ by \eqref{u:edge} and Table~\ref{tab:budget}. Hence the mass beyond $r$ is $O(\sqrt{u_n})$, including the trace outside the leading frame. The cross block at $r$ has nuclear norm $O(u_n^{1/4})$ by positivity. Undoing trace normalization costs only the trace deficit, and reattaching the part beyond $p$ costs at most the deficit plus twice its square root, by the same Gram factorization. Together with \eqref{rank:quant} this proves the nuclear bound. For eigenvalues, apply the first part of \eqref{rank:mass} before reattaching the complementary block. The normalized matrix and the original one differ after this operation by $O(n^{-\gamma\kappa/2})$ in nuclear norm, so the sharper eigenvalue rate survives.

The sum of the absolute differences between the ordered eigenvalues of two symmetric matrices is at most their nuclear distance. Apply this inequality to the first assertion. The factor $N$ in the argument of the Lipschitz test cancels the factor $1/N$ outside its sum, so the error in the spectral test tends to zero. Finally the discrete levels converge uniformly to their continuum levels on the compact rank interval, by monotonicity of the mass constraint and the uniform local edge approximation. The Riemann sums for the continuous allocation profile converge uniformly as well. Padding the discrete weights by zero preserves the terms beyond their positive support and gives precisely the stated atom. This proves the spectral assertion.
\end{proof}

In probability-measure form, when $r/N$ tends to $c>0$, choose a random variable $T$ uniformly on $[0,c]$. Then the empirical probability measure of the $r$ rescaled eigenvalues converges weakly in probability to the law of $u_c(T)$. Indeed, multiplying the preceding test by $N/r$ normalizes the total mass. The atom at zero has probability $(c-c_*)_+/c$, the fraction of the interval beyond the active support.

\begin{lem}[Stability]\label{u:stability}
Fix a positive accuracy exponent $d$. Uniformly over $X\in\mathcal{C}_n$ with $V(A)-\tr(AX)/n\le\tau n^{-d}$, which requires a power improvement over the leading loss scale, with high probability,
\[
 \|V^\top X V/n-W\|_{\F}\ll_{\rm p}\sqrt\tau,\qquad
             \|X/n-V W V^\top\|_*\ll_{\rm p}1 .
\]
The first bound follows from the strong convexity of the effective energy; the second follows by converting the leading Frobenius bound to a nuclear bound and controlling the positive complementary block. The proof below gives both steps. These conclusions also hold with ordinary little-oh for loss $o(\tau)$.
\end{lem}
\begin{proof}
The unconstrained minimum of $\mathcal{E}$ on positive matrices of trace one is attained at $W$ and equals $-b'$. Strong convexity bounds $\|\bar{B}-W\|_{\F}^2/2$ by the excess over this minimum. The value certificate, \eqref{sharpenergy} and the power saving in the trace normalization give the first assertion. Compress to the support of $W$, of dimension $O(N)$, to turn the Frobenius error into a nuclear error $\ll_{\rm p}1$, by Cauchy--Schwarz over the singular values and the reciprocal relation between the dimension and depth scales. The remaining positive diagonal block of $X/n$ has trace $\ll_{\rm p}1$, because the total trace is one and the leading block has the limiting unit mass. Its off-diagonal block has nuclear norm bounded by the square root of the product of the two block traces by factoring $X$. This proves the second assertion. The same estimates give the little-oh version.
\end{proof}

\section{Block deletion rules out many small dual coordinates}\label{u:block}
We now use the trace-norm conclusion to establish the following bound for a fixed positive margin $c_0$ chosen later:
\begin{equation}\label{u:margin}
             \#\{i:d_i^*<-1+c_0\}=o(N)
\end{equation}
Inside the count, the strict inequality selects coordinates below the proposed margin. The equality asserts that their number is negligible on the critical scale; the deletion argument below proves it. The number $-1$ comes from the normalized reciprocal depth. The proof needs the strict positive margin. Define a deletion size $s$ and a spectral resolution $w$ by
\[
            s=\left\lfloor N/(\log n)^{10}\right\rfloor,\qquad
            w=N/(n(\log n)^6).
\]
The first equality sets the deletion size below the critical scale by a logarithmic factor; the second sets the resolution used for the minor resolvent. Excluding even one exceptional set of this size proves the desired count. These letters are local to this section. For a set $S_0$ of size $s$, let $A_{00}$ be the deleted principal block, let $A_-$ be the retained minor, and let $H$ be their rectangular coupling. Order the coordinates of $S_0$ first, giving
\[
             A=\begin{pmatrix}A_{00}&H^\top\\H&A_-\end{pmatrix}
\]
The equality defines the block representation in this coordinate order. Write $\Pi=\Pi_{S_0}$ for the coordinate-restriction map; this equality abbreviates its dependence on the deleted set. Choose two positive fixed depths $a_1,a_2$ with $a_1<a_2<t_*$; the first inequality leaves a separation between the two cutoff depths and the second places them inside the allocation support. Let $P_-$ denote the spectral projection of $-A_-$ onto depths at most $a_1\tau$.

\begin{lem}[Coupling of a deleted block]\label{u:couple}
With high probability, simultaneously for all such sets,
\begin{align}
  cN/n\,I_s&\preceq H^\top P_- H\preceq C N/n\,I_s,\label{u:couple1}\\
       \|e^\top H\|^2&\le C w
           \quad\text{for every unit eigenvector $e$ in the range of $P_-$.}\label{u:couple2}
\end{align}
The two matrix inequalities in the first row follow from the high resolvent powers and the inverse-series expansion below. The second row follows by taking the imaginary part of the compressed resolvent at the eigenvalue of the chosen eigenvector. For a sufficiently small fixed positive shift $z$, define $Q_z=(zI-A_-)^{-1}H$; this equality gives the retained resolvent applied to the coupling. Then
\begin{align}
 &\|Q_z\|\le C_z,\qquad
       \max_{j\notin S_0}\|(Q_z)_{j,*}\|^2\le C_z s\log n/n,\label{u:couple3}\\
 & H^\top Q_z\succeq -A_{00}-(1+o_z(1)+o_n(1)) I_s .\label{u:couple4}
\end{align}
The first inequality follows from the bounded full resolvent and the inverse-compression identity. The second follows by adjoining one coordinate to the compression net, which controls each retained row. The final matrix inequality follows from the Schur complement and the limiting reciprocal-depth mean. These three assertions are proved next. Here $o_z(1)$ can be made small by first choosing $z$ small and then taking $n$ large.
\end{lem}
\begin{proof}
For a positive integer $j$ and a spectral parameter $t$ outside the spectra of $A$ and $A_-$, define $F_j(t)=\Pi(tI-A)^{-j}\Pi^\top$; this equality compresses the full resolvent power to the deleted coordinates. By \eqref{u:rotate} we may compare all the required compressions with their scalar means using $u=C s\log n$, a choice paying for the coordinate-set entropy, with failure $o(1)$ after all nets, choices of $S_0$ and polynomially many arguments. The same holds if one more coordinate is included. The Schur identity is
\begin{equation}\label{u:schur}
       F_1(t)^{-1}=tI-A_{00}-H^\top(tI-A_-)^{-1}H .
\end{equation}
The equality is the block-inverse Schur identity, valid because the two resolvents are defined. At the fixed positive shift $z$, the full inverse is bounded by $2/z$. The normalized trace is $1+o_z(1)+o_n(1)$ by \eqref{u:mean} and integrability of $x^{-\gamma}$ at zero. In detail, fix a sufficiently small positive cutoff $\varepsilon$ and discard indices below $\varepsilon n$, whose contribution in the limit is $O(\varepsilon^{1-\gamma})$ for either reciprocal, then take $z$ small relative to $\varepsilon^\gamma$. The first $N$ terms of the shifted trace cost $O(N/(nz))$. Thus \eqref{u:schur} proves \eqref{u:couple4}. The complementary off-diagonal block of $(zI-A)^{-1}$ equals $Q_z F_1(z)$. Its individual row norms are bounded by $C_z\sqrt{s\log n/n}$ by including one more coordinate, and $\|F_1(z)^{-1}\|=O_z(1)$ because its scalar limit is bounded away from zero and its compression error vanishes. This proves \eqref{u:couple3}.

For the first coupling bound take $t=\tau$, which chooses the edge-depth resolvent. Define the local exponent $d=1/\gamma$; this equality is the reciprocal of the depth-profile exponent, so $d$ exceeds one. Then $\tau^d=N/n$, by the definitions of the dimension and depth scales. For each of the finitely many fixed integers $j$ used below, the normalized trace of $(\tau I-A)^{-j}$ is
$O_j((1+\tau^{d-j})\log n)$ by \eqref{u:edge}--\eqref{u:gaps}, and is comparable, with constants depending on $j$, to $\tau^{d-j}$ when $j$ is larger than $d$, by summing the edge contribution. The normalized first trace tends to one by the argument at fixed $z$, now with cost $O(N/(n\tau))$ on the first $N$ terms. For every $j$, the matrix is positive with norm $O_j(\tau^{-j})$ and its trace is at least $c_j N\tau^{-j}$. Hence \eqref{u:rotate} gives a relative error $o(1)$ for these compressions, since $s\log n=o(N)$ by the definition of the deletion size. In particular $F_1(\tau)=I+o(1)$ by the first reciprocal-mass limit and this compression estimate.

For completeness, fix a spectral parameter $t$ at which the full and minor resolvents exist, and take a scalar increment $\zeta$ small enough for their convergent resolvent series. The expansion is
\[
 F_1(t+\zeta)=F_1(t)+\sum_{q\ge1}(-1)^qF_{q+1}(t)\zeta^q.
\]
The equality follows from the geometric series on each eigenspace followed by compression. The index inequality begins the sum with the first nonconstant term. Inverting this matrix series and comparing coefficients in the Schur identity, for every fixed integer $j$ greater than two, yields
\[
 H^\top(tI-A_-)^{-j}H
 =\sum_{\ell=1}^{j-1}(-1)^{\ell-1}
 \sum_{\substack{r_1+\cdots+r_\ell=j-1\\r_i\ge1}}
 F_1^{-1}F_{r_1+1}F_1^{-1}\cdots F_{r_\ell+1}F_1^{-1}.
\]
The equality compares the coefficient of degree $j-1$. The outer summation begins with products of one increment; the inner equality requires their orders to sum to the extracted degree; the inner inequalities require every increment order to be positive. The linear term in the Schur identity contributes nothing at this order. The inverse-series and resolvent signs combine as displayed; differentiating instead would introduce the same factorial on both sides, which cancels. All matrices on the right are evaluated at the base point. The term with one factor is $F_1^{-1}F_jF_1^{-1}$. Every other term has at least two factors, and there are finitely many terms for fixed $j$. Thus the preceding simultaneous compression estimates apply to every product. Now fix $j>\max(d,2)$; this range both removes the linear Schur term and makes lower inverse-series products negligible on the leading resolvent scale. Taking the base point to be $\tau$ and separating the leading term gives

\begin{equation}\label{u:high}
 H^\top(\tau I-A_-)^{-j}H
  =F_1^{-1} F_j F_1^{-1}+o(\tau^{d-j}) I_s
\end{equation}
The equality separates the single-factor contribution in the inverse series from the lower products, in operator norm, with all $F$ terms evaluated at $\tau$. The notation for the error denotes a symmetric matrix bounded in norm by $o(\tau^{d-j})$. Indeed all remaining terms in differentiating the inverse are bounded products of $F_1^{-1}$ and at least two $F_{j_i}$ with $j_i\ge2$, since every resolvent increment has positive order, and $\sum(j_i-1)=j-1$, because the product contributes to the chosen coefficient. Their possible negative powers have exponent $\sum(j_i-d)_+<j-d$: the strict inequality follows from the total-order identity, the presence of at least two factors, and the fact that $d$ exceeds one. This can also be seen by expanding the inverse at $\tau$ in powers of $t-\tau$. The leading coefficient has the indicated sign because $(\dd/\dd t)^{j-1}(tI-A)^{-1}=(-1)^{j-1}(j-1)!(tI-A)^{-j}$, by repeated differentiation of the scalar reciprocal on each eigenspace.

Fix an integer $j_0>\max(d,2)$; this ensures that the preceding resolvent asymptotic applies. By \eqref{u:high} the contribution of the minor depths up to $a_1\tau$ to the unweighted Gram is at most $C N/n$ in norm, by multiplying the bound at $j_0$ by $((1+a_1)\tau)^{j_0}$. For a lower bound choose a sufficiently large fixed integer $j>j_0$; the inequality makes high resolvent powers separate the two depth ranges. The normalized trace giving the leading term at $j$ is at least $c (1+a_1/2)^{-j}\tau^{d-j}$ using the positive fraction of $N$ depths at most $a_1\tau/2$. Here $c$ is independent of $j$. The contribution from minor depths larger than $a_1\tau$ is at most
$C_{j_0}(1+a_1)^{-(j-j_0)}\tau^{d-j}$ using the bound at $j_0$. This is below half the preceding lower bound for large fixed $j$. On the remaining depths the weights are at most $2\tau^{-j}$ for sufficiently large $n$, since the smallest minor depth is at least $g_1\ge-o(\tau)$ by the local edge assumption at its first index. This proves \eqref{u:couple1}.

For \eqref{u:couple2}, let the real variable $v$ range over a mesh of spacing $w$ in $[-\tau,2a_1\tau+\tau]$. Define $t=-v+\mathrm{i} w$; this equality places the resolvent at height $w$ above the relevant depth. Choose a sufficiently large fixed constant $M$. For a positive radius $r$, \eqref{u:edge} bounds the number of full depths among the first $MN$ within distance $r$ of $v$ by
\[
                    C_M N(r/\tau+n^{-\delta})+2 .
\]
This uses the bounded derivative of the inverse of $h$ on bounded intervals. The fixed constant $M$ is chosen large enough that the remaining depths are at least $2|v|+c\tau$, using \eqref{u:gaps}. For the initial part sum dyadic shells from $w$ through $O_M(\tau)$. Their normalized absolute reciprocal sum is
\[
      O_M\left(\frac{N\log n}{n\tau}+
                  \frac{N n^{-\delta}+1}{n w}\right)=o(1).
\]
The equality to a vanishing quantity follows by substituting $w$: the first term vanishes by the strict upper bound of one half on $\beta$, the edge-error term vanishes by the positive exponent $\delta$, and the discretization term vanishes because $N$ grows polynomially. For the remaining terms the mean reciprocal tends to one by \eqref{u:mean}, again discarding a small initial fraction by integrability. Thus the total normalized absolute sum is bounded and the normalized complex trace is $1+o(1)$. The squared Frobenius norm of the full inverse is at most $C n/w$ by multiplication by its maximum reciprocal. Since $s\log n/(n w)=o(1)$ by the logarithmic separation in the definitions of $s,w$, \eqref{u:rotate} gives $F_1(t)=I+o(1)$ uniformly, by combining the compression estimate with the scalar trace limit. Taking imaginary parts in \eqref{u:schur} yields
\[
 \operatorname{Im}F_1(t)^{-1}
   = wI+H^\top w\big((vI+A_-)^2+w^2 I\big)^{-1}H .
\]
The identity follows by taking imaginary parts in the Schur formula: the scalar spectral parameter gives the first term and the imaginary part of the inverse gives the positive second term. The left side has bounded norm. Each depth of the minor in the specified interval is within $w$ of a mesh point, so its entire eigenspace contributes with weight at least $1/(2w)$. This proves \eqref{u:couple2}, including for multiple eigenvalues.
\end{proof}

\subsection{A lower bound uniform over the deleted sets}
For each minor choose an optimal Gram matrix $X_-$ measurably using only that minor. For instance the minimizer of squared Frobenius norm on the optimal face is the limit of the unique maximizers after subtracting a vanishing positive multiple of that norm squared from the linear objective. Each regularized choice is continuous by compactness. Define $Y=X_-^{1/2}$; this equality selects the positive semidefinite square root as a measurable Gram factor.

Restrict the margin by $c_0<1$, which will make the resulting coupling upper bound smaller than its lower bound. Call a set a candidate if $d_i^*\le-1+c_0$ for every coordinate in $S_0$; this inequality selects the hypothesized exceptional coordinates. For any candidate extend the minor optimum by $I_s$ on $S_0$ with zero cross terms, calling the result $\widetilde{X}$. The unnormalized objective gap is $O(s)$. Define $K_b=\diag(d^*_{-S_0})-A_-$, the retained principal block of the optimal slack; this equality fixes its entries. Define $K_t=\diag(d^*_{S_0})-A_{00}$, its deleted principal block; this equality fixes those entries. The gap is
\[
      \tr K_t+\tr(Y^\top K_bY).
\]
This expression expands the objective difference using the two principal blocks of the optimal dual slack. The first term is $O(s)$ because $0\preceq K_t$ by principal compression of the positive slack, and its diagonal is bounded above. For the second term restrict a full optimizer to the minor. Its objective on that minor is at most the minor optimum. Since $K_*X=0$ by complementary slackness, the trace of $K_b$ against this restriction equals the trace of $K_t$ against the deleted principal block of $X$ (both equal the cross trace). This is at most  $s\|K_t\|=O(s)$ because the candidate bound and the bounded input norm bound the deleted slack norm. As $s/n\ll_{\rm p}\tau$ by the strict upper bound of one half on $\beta$, Lemma~\ref{u:stability} gives
\begin{equation}\label{u:extclose}
                    \|\widetilde{X}/n-V W V^\top\|_*\ll_{\rm p}1 .
\end{equation}

The inequality follows by applying the power-rate stability lemma to the extended matrix and its preceding objective-gap bound.

Let $\Phi$ have orthonormal columns spanning $P_-$, chosen as a measurable eigenbasis of the minor. We claim that for every candidate, $\Phi^\top X_-\Phi$ has all but $o(s)$ eigenvalues at least $c n\tau$. To see this let $l$ be the rank of $P_-$, and embed its basis by zero extension to $\Phi_0$. Interlacing and the edge profile give $l\asymp N$, because deletion can reduce the count of full depths up to the first cutoff by at most $s$, negligible compared with the count. They also give $g_l\le a_1\tau$, because the minor cutoff contains its first $l$ depths. For the first $l$ full eigenvectors $U_l$, uniformly for $l\le C N$, the preceding bound on the cutoff dimension, and the sets considered,
\[
              \|\Pi U_l\|^2=O(N/n),\qquad
              \|\Pi U_l\|_{\F}^2=O(sN/n)
\]
The first equality follows by applying \eqref{u:rotate} to the projector of rank $\lceil C N\rceil$ and compressing to the deleted coordinates. The second bounds its trace by the deletion size times that operator-norm bound. Project the columns of $U_l$ off the deleted coordinates and orthonormalize. Their total depth increases by at most $O(sN/n)$. Indeed the lost Gram matrix has that trace and norm $o(1)$. Before orthonormalizing, the two cross traces involving the deleted coordinates are bounded by the same order since $(-A)U_l=U_l\diag(g_j)_{j\le l}$: the equality is the eigenvector relation and the index inequality selects its first $l$ columns. The squared term uses $\|A\|=O(1)$, which follows from the global depth bound and the negligible lowest depth. Inverting the new Gram matrix costs that same order in trace norm. By the variational principle the increase for $\Phi_0$ is no larger. If $P_2$ projects on full depths at most $a_2\tau$, it follows that
\[
           \|(I-P_2)\Phi_0\|_{\F}^2
                 \le C s N/(n(a_2-a_1)\tau)\ll_{\rm p}s .
\]
For the first inequality, subtract $g_l$ from all depths in the variational excess and keep the nonnegative terms beyond the second cutoff. For the second, substitute the dimension and depth scales; the resulting factor vanishes by a fixed power because $\beta$ is less than one half. The matrix $V W V^\top$ dominates $c\tau P_2$ by \eqref{u:w}. Compress \eqref{u:extclose} to $\Phi_0$. An error whose nuclear norm improves on one by a fixed power can affect only $o(s)$ directions by a fixed multiple of $\tau$, because $s\tau$ is inverse polylogarithmic. This proves the claim.

We show that, for a positive constant $c_3$ independent of the margin $c_0$, with high probability every candidate satisfies
\begin{equation}\label{u:nuclear}
                              \|Y^\top H\|_*\ge c_3 s
\end{equation}
This inequality follows from the minor-eigenspace overlap and the independent-sign argument below. It is important to justify sign randomness without conditioning on candidacy. For a fixed set, conditional on $A_-$ the joint law is unchanged by any orthogonal transformation on the remaining coordinates commuting with $A_-$. In particular, arbitrary independent sign changes on the columns of $\Phi$ may act on $H$.

The conditional invariance used here can be justified explicitly. Write $B$ for the retained minor in this paragraph. Let $\mu_B$ be any regular conditional distribution of the pair consisting of the deleted principal block and the coupling, given $B$. For an orthogonal matrix $O$ on the retained coordinates, let its action on that pair fix the principal block and multiply the coupling on the left by $O$. For a measurable transformation, the subscript $\#$ denotes pushforward of a measure. Integrals over orthogonal matrices use normalized Haar measure. Replace the conditional kernel by
\[
 \widetilde{\mu}_B=\int O^{-1}_{\#}\mu_{OBO^\top}\,\dd O.
\]
This equality defines the averaged conditional probability kernel by transporting each rotated conditional law back to the original coordinates. Orthogonal invariance of the joint input law and invariance of the marginal law of $B$ show, by integrating a bounded test function of both variables and changing variables, that this is still a regular conditional distribution. For a fixed orthogonal matrix $R$, Haar invariance and the substitution of $OR$ for $O$ give
\[
 \widetilde{\mu}_{RBR^\top}=R_{\#}\widetilde{\mu}_B.
\]
This equality follows by substituting $OR$ for $O$ in the Haar integral and composing the pushforwards; it states equivariance of the averaged kernel. If $R$ commutes with $B$, its left side is $\widetilde{\mu}_B$, so the conditional law is invariant under that transformation. In particular, independent signs on an orthonormal eigenbasis of the minor preserve the conditional law; rotations within repeated eigenspaces are also permitted. This conditioning concerns the minor alone. A set's candidacy is not added to it.

Define $C=\Phi^\top H$; this equality expresses the coupling in the selected minor eigenbasis. The two bounds \eqref{u:couple1}--\eqref{u:couple2} and the eigenvalue condition just proved for $\Phi^\top X_-\Phi$ are invariant under these sign changes. On these conditions, let $\xi$ and $\xi'$ be two independent vectors of uniform random signs. Each acts by multiplying $C$ on the left by its diagonal matrix. If the probability over signs of violating \eqref{u:nuclear} is $p_0$, independence gives probability $p_0^2$ that both draws violate it. On that event the unchanged part of the coupling cancels on subtraction, so
\[
           \|Y^\top\Phi\,\diag(\xi-\xi')C\|_*<2c_3 s .
\]
The inequality is the triangle inequality applied to two sign choices that both violate the proposed lower bound. Define $B=\diag(\xi-\xi')C$; this equality forms the difference of the two signed couplings. We have $\|B\|\le C_1\sqrt{N/n}$ by the upper coupling-Gram bound and the bound of two on the sign differences, and except with probability $\exp(-c N/(nw)\cdot s)$,
\[
                         \|B\|_{\F}^2\ge c_4 s N/n .
\]
The lower bound follows from a weighted Chernoff estimate for the independent sign disagreements. In detail, the squared norm is a sum of independent indicators of mean $1/2$ weighted by four times the squared row norms of $C$. These have sum comparable to $sN/n$ and maximum $O(w)$, so the assertion follows by the weighted Chernoff bound. Projecting $B$ off the $o(s)$ exceptional right singular directions of $Y^\top\Phi$ loses only $o(sN/n)$ of squared Frobenius norm. The remaining matrix has nuclear norm at least $c s\sqrt{N/n}$ by division by its operator norm. Multiplication by $Y^\top\Phi$ then gives nuclear norm at least a fixed constant times $s$ by singular-value monotonicity, since $\sqrt{n\tau}\sqrt{N/n}=1$ by the reciprocal relation between $N$ and $\tau$. This contradicts the two-draw inequality for small fixed $c_3$.

Thus on the sign-invariant conditions the probability of failure is at most $\exp(-c s(\log n)^6)$. Integrate and take the union bound over at most $\exp(C s\log n)$ sets. The fact that candidates satisfy the conditions was proved on simultaneous high probability events. No assertion that candidacy itself is sign invariant is needed. This proves \eqref{u:nuclear}.

\subsection{The opposite bound from the dual slack}
Write $K_b^\dagger$ for the Moore--Penrose inverse, which inverts positive eigenvalues and is zero on the kernel. The block matrix $K_*$ is positive semidefinite with off-diagonal block $-H$. Hence $H$ takes values in the range of $K_b$, and $H^\top K_b^\dagger H\preceq K_t$ by the generalized Schur-complement criterion. For a candidate and a fixed sufficiently small positive shift $z$, \eqref{u:couple3}--\eqref{u:couple4} imply
\begin{align*}
 \|K_b^{\dagger/2}H-K_b^{1/2}Q_z\|_{\F}^2
  &\le\tr K_t-2\tr H^\top Q_z+\tr Q_z^\top K_b Q_z\\
  &\le (c_0+o_z(1)+o_n(1))s .
\end{align*}
The first inequality expands the squared Frobenius norm and applies the generalized Schur-complement bound. The second uses the candidate diagonal bound and \eqref{u:couple4}, after the following substitution. The identity $(zI-A_-)Q_z=H$ follows from the definition of the resolvent-coupling matrix. The contribution of the optimal diagonal in the last term is $o(s)$ in absolute value. Use $\sum |d_i^*|\le C n\sqrt\tau\log n$ from \eqref{u:dres} and \eqref{u:d1}, and the maximum row bound in \eqref{u:couple3}. The term $-z\|Q_z\|_{\F}^2$ is nonpositive. Since $\|K_b^{1/2}Y\|_{\F}^2=O(s)$ by the objective-gap bound for the candidate extension,
\begin{equation}\label{u:opposite}
   \|Y^\top H\|_*\le C s\sqrt{c_0+o_z(1)+o_n(1)}
                              +\|Y^\top K_b Q_z\|_* .
\end{equation}

The inequality factors the difference through $K_b^{1/2}Y$ and applies Frobenius-to-nuclear duality, using the preceding two bounds.

We verify that the remaining nuclear norm is $o(s)$. Write $d^-$ for the minor's optimal dual diagonal. Define $e=d^*_{-S_0}-d^-$; this equality is the difference between the full and minor diagonals on the retained coordinates. Complementary slackness gives $K_bY=\diag(e)Y$, because the minor's own slack annihilates its Gram factor. Choose a sufficiently large fixed constant $C_2$ and define $L=\diag(C_2+d^*_{-S_0})$; this equality supplies a positive diagonal comparison. Then $L\succeq I$, because the dual diagonal is bounded below by the input diagonal. Also $0\preceq K_b\preceq L$: the first inequality is principal positive semidefiniteness, and the second follows because their difference is $C_2I+A_-$. Thus $K_b L^{-1}K_b\preceq K_b$ by conjugation, and
\[
                   \sum_j e_j^2/L_{jj}\le\tr(Y^\top K_bY)=O(s).
\]
The inequality applies the preceding matrix-order bound to the columns of $Y$, using its unit row lengths and the diagonal residual identity. The equality is the candidate-extension energy bound. For a matrix $B$ with $n-s$ rows and $s$ columns and operator norm at most one, write $y_j^\top$ for the rows of $Y$. Then
\begin{align*}
 |\tr B^\top Y^\top K_b Q_z|
     &\le O(\sqrt s)\left(\sum_j L_{jj}\|B^\top y_j\|^2
                                             \|(Q_z)_{j,*}\|^2\right)^{1/2}.
\end{align*}
The inequality is weighted Cauchy--Schwarz over the rows, with the preceding bound on the weighted squared residual. Here $\sum_j\|B^\top y_j\|^2$ is at most the sum of the top $s$ eigenvalues of $X_-$, which is $O(n/(\log n)^{10})$ by \eqref{u:extclose} and  $\|W\|=O(\tau)$ by the allocation bound \eqref{u:w}. Each $\|B^\top y_j\|\le1$ by contraction and the unit diagonal of the minor optimum, so the nonconstant part of $L$ adds at most $C n\sqrt\tau\log n$ before multiplying by the maximum squared row norm of $Q_z$. By \eqref{u:couple3} the sum in parentheses is $o(s)$ for fixed $z$. Nuclear norm duality now gives the assertion. First choose $c_0$ and $z$ small and then $n$ large in \eqref{u:opposite}, contradicting \eqref{u:nuclear}. This proves \eqref{u:margin}.

\section{Counting the null directions}\label{u:count}
\begin{lem}[Counting eigenvalues under three types of error]\label{lem:inertia-explicit}
Let $J,E,F,P$ be symmetric matrices of the same dimension, and let $a$ be positive. Assume
\[
 J\succeq aI,\qquad \|E\|\le a/4,\qquad P\succeq0.
\]
These are respectively a positive reference margin, an operator-norm bound, and positivity of the trace-controlled error. The number of nonpositive eigenvalues of $J+E+F-P$ is at most
\[
 \frac{16\|F\|_{\F}^2}{a^2}+\frac{4\tr P}{a}.
\]
The bound follows from the spectral-subspace argument below; integer rounding downward is implicit. For a nonnegative integer $r$, a further perturbation of rank at most $r$ increases this bound by at most $r$, by interlacing.
\end{lem}
\begin{proof}
Remove the eigenspaces of $F$ on which the absolute eigenvalue exceeds $a/4$, and those of $P$ on which the eigenvalue exceeds $a/4$. The first removed dimension is at most $16\|F\|_{\F}^2/a^2$, by summing squared eigenvalues. The second is at most $4\tr P/a$, by summing nonnegative eigenvalues. On the intersection of their orthogonal complements, every unit vector $v$ satisfies
\[
 v^\top(J+E+F-P)v\ge a-a/4-a/4-a/4=a/4>0.
\]
The inequality uses the four stated bounds in order; the equality is subtraction and positivity uses the assumption on $a$. The min--max principle bounds the nonpositive eigenspace dimension by the codimension of this intersection. For an additional rank-$r$ perturbation, intersect also with its kernel. Its codimension is at most $r$, giving the final assertion.
\end{proof}

\paragraph{Application after congruence.}
A positive definite change of coordinates preserves inertia. If its operator norm is bounded, an operator error tending to zero remains such an error, and a squared-Frobenius error negligible compared with $N$ remains negligible compared with $N$. A positive trace error has the same property under this bounded congruence. Apply Lemma~\ref{lem:inertia-explicit} with a fixed positive margin to obtain only a number of nonpositive directions negligible compared with $N$. This is the final step of the dual-nullity argument, not an assertion that nuclear-norm stability alone controls exact rank.

In this section $K,T,R,D,V,p$ again have the meanings of Section~\ref{u:cert}.
\subsection{Uniform estimates for diagonal perturbations}
We record two geometric bounds for blocks of a Haar eigenbasis. Work conditionally on the spectrum, with a given family of $O(\log n)$ column blocks. Blocks in each pair below are either identical or disjoint. For two column-index sets $I,J$, write $U_I,U_J$ for the corresponding blocks and $m_I,m_J$ for their numbers of columns. For a row-index set $S$, let $\Pi_S$ restrict to those coordinates. With high probability, for all such pairs, all nonempty row sets $S$ of cardinality $s$, and all $x\in\R^n$ with zero sum,
\begin{align}
 &\|\Pi_S U_I\|\le C\big(\sqrt{m_I/n}+\sqrt{s\log(en/s)/n}\big),\label{u:sparseproj}\\
 &\|U_I^\top\diag(x) U_J\|_{\F}
       \le (\log n)^C\left(n^{-1/2}+\sqrt{m_I m_J}/n\right)\|x\|_2
             \qquad(m_I,m_J=o(n)).\label{u:twoblock}
\end{align}
The first inequality follows from spherical projection tails and a union bound over coordinate sets. The second follows from the Gaussian matrix-series argument and orthogonalization described below. Its asymptotic condition requires each block dimension to be negligible relative to $n$. For \eqref{u:sparseproj} use sphere projection tails on a $1/4$-net in the coordinate space of each $S$, whose size is at most $9^s$, and sum over the $\binom ns$ choices. This uses the ratio of chi-squares representation, or Gaussian concentration for a projection of a uniform sphere vector.

Here are details for \eqref{u:twoblock}. Let $l,h$ be the two block sizes, labeled so that $l\le h$; this inequality orders the sizes. Let $G_l,G_h$ be independent standard Gaussian matrices with $n$ rows and respectively $l,h$ columns. For these matrices the map $x\mapsto G_l^\top\diag(x)G_h$, with output norm Frobenius, has norm at most $(\log n)^C(\sqrt n+\sqrt{lh})$ with high probability. For identical blocks, let $I_l$ denote the identity of order $l$. The same bound holds for $G_l^\top\diag(x)G_l-(\sum x_i)I_l$. Denote the rows of the two Gaussian matrices by $g_i^\top,h_i^\top$, and let $\operatorname{vec}$ stack the columns of a matrix into a vector. The rectangular matrices of these maps have independent columns $g_i\otimes h_i$ or $g_i\otimes g_i-\operatorname{vec}I_l$. Each column has mean zero, covariance norm at most two by Gaussian fourth moments, and expected squared length $O(lh)$. Truncate row lengths at $C(\sqrt l+\log n)$ and $C(\sqrt h+\log n)$ and recenter. This changes the matrix by a negligible amount with high probability by Gaussian tails and Cauchy--Schwarz. Matrix Bernstein \cite[Chapter 6]{tropp} applied to the one-column summands has variance parameter $O(n+lh)$ and summand bound $(\log n)^C\sqrt{lh}$, proving the estimate.

For identical blocks normalize the Gaussian columns by their Gram inverse square root, of norm $O(n^{-1/2})$. For distinct blocks first normalize $G_l$ and then the projection of $G_h$ onto the orthogonal complement of $G_l$. This gives the joint Haar law. Both normalizations have the same bound since $l+h=o(n)$ by the assumed bounds on both block dimensions. The correction inside the product is
\[
 G_l^\top\diag(x)G_l (G_l^\top G_l)^{-1}G_l^\top G_h .
\]
The final two factors together have bounded norm, and the first product satisfies the centered estimate since $\sum x_i=0$ by the zero-sum hypothesis on the perturbation vector. This proves \eqref{u:twoblock}. When a larger block occurs we subdivide its columns before using this estimate.

\subsection{The reference slack above the critical rank}
Fix a positive rank excess $\varepsilon$. Set $k=\lceil(c_*+\varepsilon)N\rceil$; this equality chooses a dimension above the limiting optimal rank. Compress to spectral indices beyond $k$. Let $R_+$ have eigenvalues $1/g_j$ there and be zero elsewhere. Inverses on this space are taken only on the compressed space. Define $B_0=b'I+D/2$; this equality isolates the diagonal part of the certificate. Define the preconditioned slack $J$ by
\[
 J=R_+^{1/2}KR_+^{1/2}=I+R_+^{1/2}B_0R_+^{1/2}.
\]
The first equality defines the congruence on the compressed space. The second substitutes the certificate and cancels each positive depth against its reciprocal. For a fixed positive constant $c_\varepsilon$, we have $J\succeq c_\varepsilon I$ by the block Schur-complement estimates justified next. In fact the block above index $p$ is $I+o(1)$ and the Schur complement on the indices between $k$ and $p$ is the diagonal $(g_j-a)/g_j$ plus $o(1)$ in norm, by Section~\ref{u:cert}. On these indices $w_j=0$ by the allocation-support asymptotic. For a positive constant $c_\varepsilon'$, they satisfy $g_j\ge(t_*+c_\varepsilon')\tau$ by \eqref{u:edge} and the fixed rank excess. The off-diagonal block has norm $O_\varepsilon(1)$ because $\|R^{1/2}D V\|=O(\sqrt\tau)$ by \eqref{u:d3}, and $\|R_+\|=O_\varepsilon(1/\tau)$ by the minimum retained depth. Complete the square to obtain the uniform lower bound.

Let $x$ be the coordinatewise clipping of $d_i^*-b'-D_{ii}/2$ to $[-1+c_0/2,1]$. The upper clipping decreases the diagonal and hence can only increase the number of nonpositive eigenvalues. The lower clipping changes $o(N)$ entries by \eqref{u:margin}. Thus it costs at most $o(N)$ in the desired upper bound by interlacing. Let $\bar{x}$ denote the average of the coordinates of $x$. For a fixed positive exponent $a_{\rm res}$, we have
\begin{equation}\label{u:residual}
 \|x\|^2\le n\tau n^{-a_{\rm res}},\qquad |\bar{x}|\le \tau n^{-a_{\rm res}}.
\end{equation}
The first inequality uses \eqref{u:dres} and the contraction of clipping. The second uses the power improvement in the value relative to $b'$ together with \eqref{u:d1} for the mean before clipping. The mean change is at most a constant times the original average squared residual since both clipping thresholds are bounded away from zero. The exponent $a_{\rm res}$ may decrease here without affecting the value exponent in Proposition~\ref{prop:value-rate}.

\subsection{Blocks touching a large reciprocal}
Consider the perturbation $R_+^{1/2}\diag(x)R_+^{1/2}$. Separate the block with reciprocal depths at most $n^\lambda$, which is precisely the support of $T$ for large $n$, from the remaining blocks. Indeed $g_p=O(n^{-\beta+\gamma\kappa})$ by the global depth bound at the chosen leading dimension. Also $\lambda<\beta-\gamma\kappa$ follows from the initial restrictions on the two auxiliary exponents. Subdivide dyadically on both sides of the cutoff. Consider a pair with reciprocal upper bounds $s,t$ within a factor two of the entries, touching at least one block above the cutoff. Its block dimensions are bounded by $C n s^{-(1+\alpha)}, C n t^{-(1+\alpha)}$ by \eqref{u:gaps}. Here $c\le s,t\le C_\varepsilon/\tau$: the first bound for both reciprocal scales follows from bounded global depth, and the second follows from the minimum depth retained above the critical rank.

If $st\ge1/\tau$, which selects the range controlled by squared Frobenius norm, apply \eqref{u:twoblock} to $x-\bar{x}\one$. The squared Frobenius norm of the weighted centered block is at most
\[
    C(\log n)^C n\tau n^{-a_{\rm res}}
          \big(st/n+(st)^{-\alpha}\big)
        \le C_\varepsilon(\log n)^C N n^{-a_{\rm res}},
\]
The inequality substitutes the residual bound and the reciprocal-scale restrictions in each term. It uses $n\tau^{1+\alpha}=N$, which follows by substituting the critical dimension exponent. Any block larger than $n/\log^2 n$ can first be subdivided into pieces of at most that size. This costs only logarithmic factors, and the same proof of \eqref{u:twoblock} holds for any fixed power of $\log n$ blocks by a union bound. The scalar mean contributes $o(1)$ in operator norm by \eqref{u:residual}.

When $st<1/\tau$, which selects the complementary range for an operator-norm estimate, decompose $|x_i|$ into dyadic levels with upper heights $h$. These heights satisfy $h\le2$ because the clipped coordinates have magnitude at most one and a dyadic upper endpoint is at most twice the entry. Omit heights below $n^{-a_{\rm res}/8}/\sqrt{st}$ at an operator cost $O(n^{-a_{\rm res}/8})$. Each retained level has at most $4n\tau n^{-a_{\rm res}}/h^2$ coordinates. Applying \eqref{u:sparseproj} on both sides and restoring the weights, the norm of the corresponding block is at most
\[
 C(\log n)^C\left[
   h(st)^{-\alpha/2}
  +\sqrt{\tau n^{-a_{\rm res}}}\big(s^{1/2} t^{-\alpha/2}+t^{1/2} s^{-\alpha/2}\big)
  +\tau n^{-a_{\rm res}}\sqrt{st}/h\right].
\]
The first term improves by a power because $\max(s,t)\ge n^\lambda$, as at least one block meets the large-reciprocal range, and the edge exponent is positive. The second uses $s,t\le C_\varepsilon/\tau$, the previously established upper bounds on both scales. The third uses the lower retained height and $st<1/\tau$, the condition of the present case. Summing levels and pairs proves that, apart from the block on the support of $T$, the perturbation is the sum of a matrix of operator norm $o(1)$ and one of squared Frobenius norm $o(N)$.

\subsection{The bounded-reciprocal block and inertia}
The remaining block is $T^{1/2}\diag(x)T^{1/2}$. Entries of size at most $n^{-2\lambda}$ cost $o(1)$ in norm. The other entries are supported on a set $S_1$ of size at most $n^{1-\beta+4\lambda}$. Uniformly for all such sets,
\[
                 \|\Pi_{S_1} T \Pi_{S_1}^\top\|\le1+o(1).
\]
The inequality follows from \eqref{u:rotate} for the full Haar conjugation. On each coordinate subspace choose $u=n^{1-\beta+5\lambda}$; this equality sets the tail parameter above the combined set and net entropy. This dominates the cost of all nets and sets. The error is $O(n^{\lambda+(-\beta+5\lambda)/2})=o(1)$ by the smallness restriction on $\lambda$, and $\tr T/n=1+o(1)$ by the reciprocal normalization and the negligible removed trace.

Define $Z=T^{1/2}\Pi_{S_1}^\top$; this is the truncated reciprocal map from the selected coordinates. The remaining perturbation is bounded below by $-(1-c_0/2)Z Z^\top$. To compare with $J$, define $M=J-I$, the difference from the identity, and use
\[
    Z^\top J^{-1}Z= Z^\top Z-Z^\top MZ+(MZ)^\top J^{-1}(MZ).
\]
The inverse identity follows by expanding the exact algebraic identity for the inverse of $I+M$ through second order, retaining the inverse in the remainder. We have $\|Z\|^2\le 1+o(1)$ by the preceding coordinate-compression estimate. Moreover $\|Z^\top MZ\|\le\|B_0\|\|T\|^2=o(1)$: the inequality uses submultiplicativity and the identity defining $M$, and the equality uses the certificate bound on $B_0$ and the cutoff on $T$. In $MZ=R_+^{1/2} B_0 T\Pi_{S_1}^\top$, the equality following from the definitions and commutation of the spectral operators, the output above index $p$ has operator norm at most $C n^{-\gamma\kappa/2+\lambda}\log n=o(1)$ by \eqref{u:rec}. For output indices strictly above $k$ and at most $p$, the scalar part vanishes and the squared Frobenius norm is at most
\[
 C_\varepsilon \tau^{-1}|S_1| n^{2\lambda}(\log n)^2 \tau p/n
              \le C_\varepsilon n^{6\lambda+\kappa}(\log n)^2=o(N)
\]
The inequality substitutes the bounds on the support size and leading dimension into the row estimate \eqref{u:d4}; the equality follows from $6\lambda+\kappa<\beta$, a consequence of the chosen exponent restrictions. As $J\succeq c_\varepsilon I$ by the reference-slack estimate, the right hand side of the inverse identity is bounded above by $(1+o(1))I$ plus a positive matrix of trace $o(N)$, by the squared triangle inequality.

The nonzero eigenvalues of $Z^\top J^{-1}Z$ are those of $J^{-1/2}ZZ^\top J^{-1/2}$. After congruence by $J^{-1/2}$, the identity minus $1-c_0/2$ times the latter matrix is at least $c_0/4$ outside $o(N)$ dimensions. The remaining operator and Frobenius errors retain their bounds under this bounded congruence and remove the margin on at most $o(N)$ additional dimensions. The min--max principle therefore bounds the number of nonpositive eigenvalues after compression by $o(N)$, also accounting for the lower clipping. A kernel loses at most $k$ dimensions upon restriction to a subspace of codimension $k$, and the positive congruences preserve inertia there. Thus $\dim\ker K_*\le k+o(N)$, by restoring the removed subspace and the negligible exceptional dimensions. Let $\varepsilon$ decrease and use $K_*X=0$, the complementary-slackness identity, together with the rank lower bound of Section~\ref{u:curve}. This completes the proof of Theorem~\ref{u:thm}.

\renewcommand{\headname}{Random optimization\enspace / \enspace Low-degree transfer}
\renewcommand{\footname}{Exact optimal rank without an invariant input law}
\section{The comparison input for Gaussian smoothing}\label{sec:comparison-input}
The transfer proof uses the following comparison theorem, proved in full in Appendices~\ref{auxa:sec:smooth} and~\ref{auxa:sec:angular}, building on the comparison framework of the companion manuscript~\cite{companion}. We state its normalization and test class here so the transfer has one precise interface.

Let $Q$ be the law of a real symmetric Gaussian matrix $W$ with independent centered upper-triangular entries, off-diagonal variance $1/n$, and diagonal variance $2/n$. Let $P$ be a law on real symmetric matrices, and let $Y$ have law $P$. For a positive integer $D$, let $f$ range over real polynomials on the space of real symmetric matrices. Define
\[
 \chi_D=\sup\{|\E_P f|:\deg f\le D,\ \E_Q f=0,\ \E_Q f^2=1\}.
\]
This equality defines the centered low-degree advantage. In the supremum, the inequality imposes the degree cutoff, the first equality centers the test under $Q$, and the second equality fixes its squared second norm. The stated moments are assumed to exist. The norm of the uncentered degree-$D$ moment functional on the polynomial subspace of $L^2(Q)$ is $\sqrt{1+\chi_D^2}$, by orthogonal decomposition into constants and mean-zero polynomials. This finite-dimensional norm does not require $P$ to have a density relative to $Q$. Bounded centered advantage does not imply that the norm tends to one or that the full input laws converge.

Let $M$ denote a real symmetric matrix argument, let $b$ be a nonnegative integer, and let $i,j$ be entry indices. For a nonnegative integer $k$, let $\mathcal{A}_k$ be the $L^2(Q)$ closure of the span of products containing at most $k$ factors of the form $(M^b)_{ij}$ and any number of traces of powers of $M$. No total-degree bound is imposed in this closure. The space $\mathcal{A}_0$ contains every square-integrable function of the ordered eigenvalues: conjugation averaging and Gaussian polynomial density reduce this to density of symmetric polynomials in the eigenvalues.

\begin{thm}[Spectral and eigenprojector comparison]\label{angular}
Fix a real smoothing parameter $\rho$ strictly between zero and one. Let $A_0$ be the sum of $\rho Y$ and $\sqrt{1-\rho^2}W$, with independent $Y,W$. There are positive constants $a_4,b,c,C$, depending on $\rho$, with the following property. Put $d_*=\min(D,\lfloor n^{a_4}\rfloor)$, which defines the effective degree. Assume $d_*\ge C\log n$, which is the effective-degree hypothesis, and $\chi_D\le1$, which bounds the centered advantage. There is an event $\mathcal{E}$, common to the tests below, of probability at least $1-e^{-bd_*}$. For $F$ in $\mathcal{A}_k$ with $k\le cd_*/\log n$, the allowed complexity range, one has
\begin{equation}\label{angularineq}
 |\E[\one_{\mathcal{E}}F(A_0)]-\E_QF|
 \le (\chi_D+e^{-bd_*})\|F\|_{L^2(Q)}.
\end{equation}
The inequality is proved in Appendices~\ref{auxa:sec:smooth} and~\ref{auxa:sec:angular}, following the comparison argument of~\cite{companion}. The event may include intermediate Gaussian randomness. The proof identifies the expectation with the actual smoothed law, including for the $L^2(Q)$ closure.
\end{thm}
For a spectral event $B$, this comparison gives
\[
 \Prob(A_0\in B)\le Q(B)+(\chi_D+e^{-bd_*})\sqrt{Q(B)}+e^{-bd_*}.
\]
The bound follows by applying \eqref{angularineq} to the indicator in $\mathcal{A}_0$, whose Gaussian second norm is the square root of its probability, and adding the exceptional probability. In particular, a spectral event with superpolynomially small Gaussian probability remains negligible for bounded advantage. We do not infer total-variation convergence of the full spectral laws from bounded advantage alone.

Products of a fixed number of spectral-projector entries with square-integrable spectral coefficients also belong to this closure. For simple spectrum, interpolation expresses each projector as a matrix polynomial with spectral coefficients; truncation and Gaussian polynomial approximation justify the closure. Averaging over independent column signs reduces the even eigenvector monomials below to projector products. The proof of Theorem~\ref{angular} is included in Appendices~\ref{auxa:sec:smooth} and~\ref{auxa:sec:angular}. The preceding Haar theorem does not use it.

\section{Transfer of the exact optimal rank beyond Haar eigenvectors}\label{a:main}
We now consider the Gaussian-smoothed model of Section~\ref{sec:comparison-input}. The optimal rank involves every vector in an adaptively chosen kernel. Controlling the spectrum and fixed products of eigenprojectors alone does not immediately give this assertion.

\begin{thm}[Transfer of optimal rank and stability]\label{a:thm}
Let $W_0$ be a normalized GOE matrix independent of $Y$. Fix a smoothing parameter $\rho$ strictly between zero and one, and define $A_0=\rho Y+\sqrt{1-\rho^2}\,W_0$, the smoothed input. Assume $\chi_D\le1$, which bounds centered advantage, and $D\ge\lfloor\log^2 n\rfloor$, which supplies the comparison degree used below. Define $t_0=(15\pi/4)^{2/5}$ and $c_*=5/(2t_0)$, the GOE allocation level and dimension constant, respectively. With probability tending to one, simultaneously for every optimizer of the correlation-matrix SDP and its dual slack,
\begin{align*}
 \operatorname{rank}X&=(c_*+o(1))n^{2/5},\qquad
                  \dim\ker K_*=(c_*+o(1))n^{2/5},\\
 V_1(A_0)&=2-\left(5t_0/7+o(1)\right)n^{-2/5}.
\end{align*}
The first equality combines the rank lower bound from nuclear-norm stability with the rank upper bound from inertia. The second equality is the corresponding inertia conclusion for the dual kernel. The third equality follows from the transferred matching primal--dual pair. Write $\lambda_i(A_0)$ for the eigenvalues in decreasing order and define $g_i=2-\lambda_i(A_0)$, their increasing depths from the semicircle edge. Let $U$ be the associated eigenframe. Choose $a$ so that $\sum_i(a-g_i)_+=1$, the unit-mass normalization of the positive-part allocation. Every feasible $X$ of loss $o(n^{-2/5})$ from the optimum satisfies
\[
   \left\|X/n-U\diag\big((a-g_i)_+\big)U^\top\right\|_*=o(1).
\]
The equality asserts nuclear-norm convergence to the spectral allocation; it is proved by the uniform measurement and energy argument below. For a power saving in the loss there is a power saving in this conclusion. In particular, attaining the value expansion requires rank at least $(c_*-o(1))n^{2/5}$. No invariance or entry independence of $Y$ is needed. The full dimension curve in Theorem~\ref{u:thm} is asserted under its Haar hypothesis.
\end{thm}

We prove the power-saving stability first. The extension to arbitrary little-oh losses will follow by a separate limiting argument. We use the notation of Sections~\ref{u:main}--\ref{u:count} with $A=A_0-2I$, $\gamma=2/3$, and $\beta=2/5$: these equalities define the shifted objective and specialize the edge exponents to the semicircle law. In particular $N=n^{2/5}$ and $\tau=N^{-1}$ by the definitions of the critical dimension and depth scales. We distinguish the low-degree parameter from the diagonal matrix $D$ in Section~\ref{u:cert} by writing $D_{\rm in}$ for the former in the proof. The shift by $2I$ preserves both the slack and the optimizers.

\subsection{What transfers directly}
With high probability \eqref{u:edge}--\eqref{u:mean} hold with the GOE constants. Indeed apply \eqref{angularineq} to the indicator of failure of the GOE quantile bound. We will often use the following rule. Fix a spectral event with the stated depth bounds and consider a polynomial number of scalar, vector or matrix tests $M$. Their row and column dimensions are polynomially bounded in $n$. Each entry is a polynomial of bounded degree in the signed frame, with coefficients depending measurably on the spectrum. They may also use the independent draw $S$ in Section~\ref{u:cert}, conditioned on $\|S/\sqrt n-I\|\le C\sqrt{p/n}$, the Wishart normalization event. Suppose the entries are bounded by $n^{O(1)}$ on these events. For each test $M$, introduce a positive bound scale $b_M$. Fix a positive transfer loss $\zeta$, and let $L$ range over fixed positive tail exponents. If under the null the tests satisfy $\|M\|\le b_M$, the assumed null bound, simultaneously outside probability $O_L(n^{-L})$ for every such $L$, with $b_M\ge n^{-O(1)}$, which prevents a superpolynomially small normalization, then they satisfy $\|M\|\le n^\zeta b_M$ under the alternative with high probability. This is the test-transfer conclusion proved next. Set every test to zero off the spectral event. The null estimates can be proved conditionally on each admissible spectrum, but the comparison is applied to the resulting tests under the full laws, including this spectral indicator. Take each scale $b_M$ deterministic or spectral, with the same lower bound throughout the event. Choose a fixed sufficiently large positive integer $q$ and sum $\tr[(MM^\top/(n^\zeta b_M)^2)^q]$. This nonnegative sum dominates failure, and has null second norm $o(1)$ by taking $q$ and then $L$ large. Averaging over signs and the auxiliary draw leaves a test in $\mathcal{A}_{O(q)}$ since odd occurrences of a column vanish on sign averaging, and even occurrences can be paired into projector entries as in Theorem~\ref{angular}. Equation~\eqref{angularineq} applies. A statement true with high probability jointly with the auxiliary draw suffices whenever its conclusion concerns the input alone.

Apply the rule to \eqref{u:d1}--\eqref{u:d4}. Test centered row lengths $\|V^\top e_i\|^2-p/n$ at scale $O(\sqrt p\log n/n)$, and for the other bounds test the displayed scalar, vector or matrix differences. The Gaussian and net estimates in Section~\ref{u:cert} have the stated arbitrarily high polynomial probability by using $\log^2 n$ in the tails or moments and increasing the logarithmic factors. All power savings survive for sufficiently small $\zeta$. Here and below bounds with a logarithmic loss, such as the bounds for $\|D\|$ and the first maximum in \eqref{u:d4}, may instead take an arbitrarily small fixed power loss. Its exponent is chosen smaller than every strict power margin where it is used. The bound $2\sqrt{p/n}$ on the row length is retained by centering. It follows from the matching pair in Section~\ref{u:cert} that for some positive exponent $c$,
\begin{equation}\label{a:pair}
 K\succeq -\tau n^{-c}I,\qquad |V(A)-b'|\le \tau n^{-c},
 \qquad n^{-1}\sum_i(d_i^*-b'-D_{ii}/2)^2\le \tau n^{-c}.
\end{equation}
The first matrix inequality is the transferred certificate bound. The second inequality compares its value with the feasible witness. The final inequality is the transferred squared residual estimate from the matching-pair argument. In particular $V_1(A_0)=2+V(A)$ by the scalar shift of the objective, and this has the asserted expansion. Here $V_1$ denotes the unrestricted correlation-matrix value, as in Section~\ref{sec:model}.

Two further consequences will be useful. First, \eqref{u:twoblock} holds with $n^\zeta$ in place of logarithmic factors, for any fixed positive $\zeta$, for the specified blocks. Test the operator from the zero-sum subspace of $\R^n$ to the Frobenius space. The proof by matrix Bernstein and Gaussian normalization has the requisite tails. In particular, for a symmetric $p$-by-$p$ matrix $B$,
\begin{equation}\label{a:diagupper}
 \left\langle |z(B)|^2\right\rangle^{1/2}\le n^\zeta\|B\|_{\F}
\end{equation}
The inequality holds for all symmetric $p$-by-$p$ matrices $B$ by duality applied to the transferred two-block operator, since $p^2=o(n)$ by the upper bound on $\kappa$. Here we extend $z$ in Section~\ref{u:curve} by linearity. Second, for a spectral function $M$ of norm at most $b$ the entrywise errors from $(\tr M/n)I$ are at most $b n^{-1/2+\zeta}$ for any preassigned polynomial size list of such functions. This follows from \eqref{u:rotate} and the same test rule. We use this only for functions bounded by a fixed power of $n$ after restriction to the spectral event.

The degree of a monomial counts its frame entries, regardless of the size of the leading frame. For a test of entry degree $b$ in the signed frame, the trace of the $q$th power of its squared matrix has degree at most $2bq$. Sign averaging leaves at most $bq$ projector factors. If the sum contains at most $n^s$ tests with at most $n^t$ singular values apiece, its value on the Gaussian good event is at most $n^{s+t-2q\zeta}$. This follows by bounding each normalized singular value by $n^{-\zeta}$. Choose $2q\zeta>s+t+1$, which makes the total good-event contribution vanish. On the complement the crude polynomial bounds for fixed $q$ permit a sufficiently large fixed tail exponent. For the certificate tests, $D$ has frame degree two, $V$ degree one, and a spectral operator of the form $U\diag(a_i)U^\top$ degree two. Thus degree eight suffices for \eqref{u:d1}--\eqref{u:d4}, including the centered rows. The independent square root $S$ contributes no frame degree. The same rule is applied to explicit linear maps, before choosing their input. It does not take a union over a continuum of inputs or over all deleted sets.

\begin{cor}[Rank caps after smoothing]\label{rank:saturated}
Under Theorem~\ref{a:thm}, uniformly for $r/N$ in a fixed compact subinterval of the positive reals,
\[
 V^{[r]}(A_0)\ge 2-\tau\big(\Psi(r/N)+o_{\mathbb P}(1)\big).
\]
The right side is attained up to the stated error by the transferred spectral construction. If $(c_*-r/N)_+=o(1)$, the reverse bound holds to the same precision. In this same regime, every feasible matrix within $o(\tau)$ of that capped optimum satisfies the nuclear approximation of Theorem~\ref{a:thm} and the corresponding approximation by $UW_{r,n}U^\top$ after normalization by $n$.
\end{cor}
\begin{proof}
Conditional on the depths, the capped allocations form a prescribed list of at most $n$ matrices. Their uniformly bounded maximum weight in units of $\tau$ and unit trace are exactly the hypotheses for \eqref{u:d1}--\eqref{u:d4}. Include this list in the preceding sum of tests, increasing $s$ by one. Section~\ref{u:curve} uses only the primal construction for this direction, so the absence of dual feasibility at a subcritical cap causes no loss. The shift adds two because the normalized trace is one. When the cap approaches the critical ratio from below or lies above it, continuity and saturation of $\Psi$ make the constructed value differ from the unrestricted optimum by $o_{\mathbb P}(\tau)$. The unrestricted optimum bounds every capped value from above. Theorem~\ref{a:thm} then gives the asserted stability. Finally, the capped and unrestricted allocations have nuclear distance twice the unrestricted mass beyond $r$: removing those weights only increases the retained ones, and total mass is preserved. This tail is $o(1)$ by \eqref{u:w} and the maximum weight bound. For a fixed strictly subcritical ratio the constructed value differs from the unrestricted optimum at the leading correction scale, since the curve is strictly decreasing up to saturation. The uniform measurement lower bound proved next gives a positive constant but does not determine the sharp covariance factor in \eqref{qprod}. A converse at that ratio would require the latter precision or a different argument.
\end{proof}

\subsection{A uniform bound for diagonal measurements after Gaussian smoothing}\label{a:measurement}

Choose an integer $m$ strictly larger than $p$ and at most $n/8$, so the frame leaves enough complementary dimensions. Let $L$ and $q(Q)$ be defined as in Section~\ref{u:curve} for this $m$, and let $K_0$ be fixed. All constants in the next lemma may depend on $\rho,K_0$. We use two choices of cutoff to avoid any assumption on the rate of the little-oh in the theorem.
\begin{lem}\label{a:small}
Let $e$ be a positive error parameter; the two cutoff choices below give its admissible ranges. There is a positive constant $c_0'$ independent of the cutoff such that, with high probability, simultaneously for all symmetric $Q$ with $\|L^{-1}Q L^{-1}\|_*\le K_0$, the hypothesis defining the weighted nuclear ball,
\[
             \langle |q(Q)|\rangle\ge c_0'\|Q\|_{\F}-e\sqrt\tau .
\]
The inequality is the uniform measurement lower bound established in the proof. Fix a sufficiently small positive $\eta$. At the cutoff $m=\lfloor n^{1-\eta}\rfloor$, which defines the sublinear measurement dimension, there is a positive error power $c_\eta$ for which one may take $e=n^{-c_\eta}$. This equality specifies a power-saving error. Alternatively, fix positive $e$ and a sufficiently small fixed positive fraction $\delta$. The same conclusion holds at $m=\lfloor\delta n\rfloor$, which defines the fixed-fraction cutoff.
\end{lem}
\begin{proof}
Condition on $Y$ and the ordered eigenvalues of $A_0$ with their norms bounded by a fixed constant. Spectral comparison bounds the norm of $A_0$. The Gaussian norm bound controls $W_0$. The relation $\rho Y=A_0-\sqrt{1-\rho^2}W_0$, by definition of the smoothed input, then bounds the norm of $Y$ by the triangle inequality since $\rho$ is fixed and positive. Write $\Lambda$ for the diagonal of these eigenvalues. By the Gaussian density, the eigenframe with independent signs has density relative to Haar proportional to
\begin{equation}\label{a:gibbs}
                \exp\{c_\rho n\,\tr(YU\Lambda U^\top)\},
          \qquad c_\rho=\rho/(2(1-\rho^2)).
\end{equation}
The equality defines the Gaussian tilt coefficient. The displayed density follows by taking the likelihood ratio to a centered GOE of variance parameter $1-\rho^2$ before conditioning. We first prove exponential small-ball estimates for a fixed $Q$, and then bound the number of approximations required.

\smalltitle{A simultaneous spread event.}
There is a fixed positive $a$ such that, except with probability $\exp(-\Omega(n))$,
\begin{equation}\label{a:spread}
       \|\Pi_{I^c} U_m x\|\ge a\|x\|\qquad
                 (|I|\le n/4,\ x\in\R^m).
\end{equation}
The norm inequality is the simultaneous spread conclusion proved next. Its cardinality condition allows removal of at most one quarter of the coordinates, and the vector condition ranges over the entire leading frame. For fixed unit $x$, the density of $U_m x$ relative to a uniform sphere vector is bounded by $\exp(C n)$. In fact a reflection maps any unit vector to any other, carries the conditional Haar fibers onto each other, and changes $U\Lambda U^\top$ by a bounded matrix of rank at most two. This bounds the density ratio by \eqref{a:gibbs}. A uniform sphere vector has probability at most $\exp(C'n)(2a)^{n-|I|}$ of lying within distance $2a$ of that coordinate space by the beta density for the squared projected length. It suffices to consider $|I|=\lfloor n/4\rfloor$, because enlarging the removed set can only decrease the remaining norm. Use an $a$-net of size $(3/a)^m$ and at most $2^n$ choices of $I$, and take $a$ small.

\smalltitle{A change of variables on a rectangular block.}
Fix a symmetric $Q$ normalized by $\|Q\|_{\F}=1$, which is permitted by homogeneity. On \eqref{a:spread} at least $\lfloor n/4\rfloor$ rows $y_i$ of $U_m$ satisfy $\|y_i Q\|\ge a/(2\sqrt n)$, by applying \eqref{a:spread} to all columns of $Q$ off the largest rows. For a positive constant $b$, suppose $\langle|q(Q)|\rangle\le b$, the small measurement event to be bounded. Define $k=\lfloor n/10\rfloor$, the number of rows used in the change of variables. Then there exists a set $I$ of $k$ such rows on which $|n y_i Q y_i^\top-\tr Q|\le 20 b$, by Markov's inequality and the supply of large rows. Define $B=\Pi_I U_m$, the selected rectangular block. On this event also $\|B\|\le\sqrt{1-a^2}$, by applying the spread event to every unit vector and subtracting the complementary squared norm from one. We bound the probability of these three conditions for a fixed $I$ without conditioning on the spread event.

In these coordinates Haar measure has block density proportional to
\[
          \det(I_m-B^\top B)^{(n-k-m-1)/2}\,\dd B,\quad \|B\|<1 .
\]
The strict norm inequality specifies the support of this density. To derive its determinant power, reveal the rows in succession. Given the first $i-1$ rows the remaining frame is uniform with column Gram $G_{i-1}=I_m-\sum_{j<i}y_j^\top y_j$; the equality subtracts the already exposed row contributions, and the index condition selects precisely those preceding rows. Thus the next row has density proportional to $\det(G_{i-1})^{-1/2}(1-y_iG_{i-1}^{-1}y_i^\top)^{(n-i-m-1)/2}$, from the first $m$ coordinates of a sphere vector. The determinant lemma gives the formula by cancellation. After moving the chosen rows first, let $(F,F_\perp)$ be an independent Haar orthogonal matrix of size $n-k$, with $m$ columns in $F$, and let $O$ be an independent Haar orthogonal matrix of size $n-m$. The remaining orientation variables can be drawn independently of $B$ under Haar by taking the first $m$ columns and their complement to be
\[
  \begin{pmatrix} B\\ F(I_m-B^\top B)^{1/2}\end{pmatrix},
 \qquad
  \begin{pmatrix}(I_k-BB^\top)^{1/2}&0\\-FB^\top&F_\perp\end{pmatrix}O .
\]
These columns are orthonormal, since the two square roots intertwine $B$. Uniformity on the two successive fibers verifies the formula.

Fix these orientation variables in the integral. Write $f(B)$ for the resulting density factor, including \eqref{a:gibbs}. Fix a positive margin $c_a$. Let $E$ be a rectangular matrix of the same dimensions as $B$, and let $t$ be a real scalar increment. On $\|B\|\le 1-c_a$, which keeps the square roots away from singularity, the absolute second derivative of $\log f(B+tE)$ at zero is bounded by $C_a n\|E\|_{\F}^2$. For the log determinant this follows by two differentiations. For the square roots use the power series in $B^\top B$ or $BB^\top$ on this smaller ball. The first derivatives have Frobenius norm $O_a(\|E\|_{\F})$, and the second derivatives nuclear norm $O_a(\|E\|_{\F}^2)$, using two differentiated factors and a convergent series with quadratic factors in the degree. These estimates pass to $U$, and two differentiations of the trace in \eqref{a:gibbs} give the bound since $Y$ and $\Lambda$ have bounded norms.

Let $t_{\rm loc}$ be a sufficiently small positive constant depending only on $a$. Independently for each of the $k$ rows, take $t_i$ uniform on $[-t_{\rm loc},t_{\rm loc}]$. Map
\[
              y_i\longmapsto y_i(I_m+t_i Q).
\]
The increment is $\diag(t_i)B Q$ of Frobenius norm at most $t_{\rm loc}$, so the whole segment stays in a smaller ball on the event. Its mean is zero. The logarithm of the Jacobian $\prod_i\det(I_m+t_iQ)$ has mean at least $-C k t_{\rm loc}^2$, since $\tr Q^2=1$ by symmetry and the Frobenius normalization. Taylor's formula and Jensen therefore show that the mean transformed density times Jacobian at each original point of the event is at least $\exp(-C_a n) f(B)$.

Conversely, for fixed transformed rows $z_i$ the preimage at parameter $t$ is $z_i(I_m+tQ)^{-1}$. The quadratic statistic of this preimage has derivative
\[
         -2n z_i Q^2(I_m+tQ)^{-3}z_i^\top .
\]
If an admissible preimage exists then $\|z_i Q\|\ge(1-t_{\rm loc})a/(2\sqrt n)$, by the lower singular-value bound for the row transformation and the large-row condition, so this derivative has magnitude at least a fixed positive constant throughout the interval. Thus the probability in $t_i$ of an admissible preimage is at most $C_a b$. Integrate the previous lower bound, change variables for each parameter vector and use Fubini. The probability of the three conditions is at most $\exp(C_a n)(C_a b)^k$. The estimate is uniform in the orientation variables. Sum over $I$ and choose $b$ sufficiently small. It follows that for any fixed family of at most $\exp(c_1 n)$ matrices, for some fixed positive $c_1$, with high probability $\langle|q(Q)|\rangle\ge b\|Q\|_{\F}$ on the whole family, by the union bound and homogeneity. This includes arbitrary norms by scaling.

\smalltitle{Approximating the weighted nuclear ball.}
The finite family can be fixed before the frame is drawn, though the choice of approximant may use the frame. Factor $Q=L M_1 M_2^\top L$ with $\|M_i\|_{\F}\le\sqrt{K_0}$; the equality follows by splitting the singular values of the weighted matrix between two factors, and the norm inequality follows from its nuclear-ball constraint for either factor. Split the columns of $U_m$ into the first $p$ and doubling blocks thereafter. Use nominal widths $h$ equal to $p$ for the first block and to the preceding endpoint for the later blocks. Define $l_h=1$ on the first block and $l_h=\sqrt\tau(n/h)^{\gamma/2}$ on later blocks; these equalities assign their respective weight bounds. Choose a positive exponent $\nu$ as restricted below and a positive error parameter $e_0$. For an ordered pair with larger nominal width $h$ and other width $j$, set
\[
     e_{hj}=e_0(h/m)^\nu(p/j)^\nu,\qquad
     r_{hj}=\left\lceil C_{K_0}\frac{l_h^2 l_j^2}{\tau e_{hj}^2}\right\rceil ,
                 \qquad 0<2\nu<1-\gamma .
\]
The first equality defines the blockwise error budget, and the second defines the number of Gaussian approximation columns. The two inequalities require a positive exponent and make the entropy sum over larger blocks converge. We explain first how to approximate a single rectangular block to accuracy proportional to $e_{hj}\sqrt\tau$. For a rectangular block matrix $Z$, pad it by zeros to an $m$ by $m$ matrix in the corresponding block positions and use the seminorm
\[
          \|Z\|_{\F}+\sum_i|(U_m Z U_m^\top)_{ii}|
\]
It dominates half the empirical absolute mean of $q(Z)$ and is at most twice the nuclear norm. Let $E,F$ be the corresponding row blocks of $LM_1,LM_2$, respectively. Then $Z=E F^\top$ by the factorization of $Q$. Let $G$ be a standard Gaussian matrix with $r_{hj}$ columns and as many rows as the common number of columns of $E,F$. Replace the block by $E G G^\top F^\top/r_{hj}$. The mean Frobenius error and the mean diagonal absolute sum of the error are each at most $C\|E\|_{\F}\|F\|_{\F}/\sqrt{r_{hj}}$. Indeed for two row vectors $v,w$ the variance of the bilinear error is at most $2\|v\|^2\|w\|^2/r_{hj}$. Sum these variances for the Frobenius norm, and sum the standard deviations using Cauchy--Schwarz for the diagonal after applying the frame. After dividing each factor by the square root of the number of Gaussian columns, the two factors of the approximant have expected squared Frobenius norms $\|E\|_{\F}^2,\|F\|_{\F}^2$. By Markov's inequality there is a realization with the stated errors up to an absolute constant and both factor norms at most four times the originals. Euclidean nets for the two factors then suffice since the product error in nuclear norm is controlled by the two Frobenius errors times the corresponding opposite factor norms.

If $l_h l_j\le e_{hj}\sqrt\tau$, which makes the block smaller than its allowed approximation error, use the zero approximant for that block. Otherwise the ceilings in $r_{hj}$ cost at most a constant factor. The product nets, with relative precision a constant times $e_{hj}\sqrt\tau/(l_h l_j)$ in the factor balls of radii $O_{K_0}(l_h)$ and $O_{K_0}(l_j)$ respectively, have log size bounded by
\[
 C_{K_0} h\,\frac{l_h^2 l_j^2}{\tau e_{hj}^2}
              \log\left(2+\frac{C_{K_0} l_h l_j}{e_{hj}\sqrt\tau}\right).
\]
The displayed expression bounds the logarithm of the net size by multiplying the factor dimensions by the logarithm of the inverse relative precision. For $h\ge j$, the ordering condition on the nominal widths, we have $l_j(j/p)^\nu\le C$ by the weight formula, provided $2\nu<\gamma$, an additional choice ensuring geometric summability. The sum of its squares over the dyadic widths is then bounded, since $\tau(n/p)^\gamma\le1$ by the definition of the leading dimension. Apart from the first block paired with itself, the sum of log sizes is thus at most
\[
 C' e_0^{-2} \sum_{h}
     n^\gamma h^{1-\gamma}(m/h)^{2\nu}
      \left(1+\log(1/e_0)+\log(n/h)\right)
 \le C'' e_0^{-2} n^\gamma m^{1-\gamma}
                   (1+\log(1/e_0)+\log(n/m)).
\]
The inequality sums the geometric series in the larger width; its decay follows from the strict upper restriction on twice the approximation exponent. When the widths tie at $p$ put the later block first if only one block is initial. The initial pair costs $O_{K_0}(p\tau^{-1}e_0^{-2}(m/p)^{2\nu}\log(n/e_0))$. Choose $\nu$ also small enough that $2\beta+\kappa+2\nu<1$; this makes the initial-pair entropy sublinear in the ambient dimension. Since $\sum_{h,j}e_{hj}=O_\nu(e_0)$ by two geometric-series sums, symmetrizing the assembled matrices gives total approximation error $O_{K_0,\nu}(e_0\sqrt\tau)$ in the displayed seminorm. Choose $e_0$ a sufficiently small constant multiple of $e$. We may take $e_0$ below one, reducing it by a constant factor if needed. For fixed $e$ the total log size is below $c_1 n$ when $\delta$ is small, since $\delta^{1-\gamma}\log(1/\delta)\to0$ as the fraction decreases, by positivity of the exponent. For the power cutoff the log size is $o(n)$ when $c_\eta$ is small enough. Apply the finite family bound and the triangle inequality. This proves the lemma.
\end{proof}

\subsection{Stability for data-dependent optimizers}\label{a:stability}
Let $R_f$ as before keep the reciprocal depths only beyond $m$. Define $b_f=\tr R_f/(n-p)$, $L_f=(n/m)^\gamma$, and $\Delta_f=R_f-b_f(I-P)$: these are respectively the complementary average, the reciprocal cutoff scale, and the centered reciprocal operator. We have $\|R_f\|\le C L_f$ by the minimum depth beyond the cutoff. Moreover, for some positive exponent $c$,
\[
    |1-b_f|\le C(m/n)^{1-\gamma}+O(n^{-c})
\]
The inequality integrates the omitted reciprocal depths up to the cutoff and adds the power-saving error in their normalized mean. The following additional linear test is important. For a symmetric $p$-by-$p$ matrix $B$, let $\diag_{\rm vec}$ denote the vector of diagonal entries of a square matrix. Fix a positive loss exponent $\zeta$. With high probability simultaneously in $B$,
\begin{equation}\label{a:cross}
 \left\langle \left| n\,\diag_{\rm vec}(\Delta_f D V B V^\top)\right|^2
           \right\rangle^{1/2}
     \le n^\zeta L_f\sqrt\tau\,\|B\|_{\F}.
\end{equation}
The inequality bounds the empirical second norm of the diagonal vector; its null estimate is proved next and transferred by the polynomial test rule.

We give the null proof for the polynomial test rule. Condition on $V,S$ and write $F$ for an orthonormal basis of the range of $(I-P)DV$ of width at most $p$. The factor giving $(I-P)DV$ in this basis has norm $O(\sqrt\tau)$. By \eqref{u:rotate} we have $\|F^\top\Delta_f F\|\le C L_f\sqrt{p/n}$ with the requisite probability; the inequality uses the centered complementary rotation on the fixed conditioned span. The part of $\Delta_f F$ in the range of $F$ therefore costs at most $C L_f\sqrt\tau\,p/\sqrt n$ in \eqref{a:cross}, using the following bound, valid for every compatible rectangular matrix $M$:
\[
          \sqrt n\|\diag_{\rm vec}(M B V^\top)\|_2
                 \le \sqrt n\max_i\|v_i\|\,\|M\|\|B\|_{\F}.
\]
The inequality applies Cauchy--Schwarz to each diagonal entry and then bounds the Frobenius norm of the remaining product. The remaining part is invariant under rotations orthogonal to $V,F$ and has norm $O(L_f)$. Given its Gram matrix, let $G$ be an independent standard Gaussian matrix with $n$ rows and at most $p$ columns, and introduce a compatible coefficient matrix $C_0$. The remaining part can be represented as $(I-P-FF^\top)G C_0$, with $\|C_0\|\le C L_f/\sqrt n$ on the requisite probability event. Indeed use the normalized projected Gaussian frame times the Gram square root. Removing the projection from this representation incurs the same cost as the first part since $\|(P+FF^\top)G\|=O(\sqrt p)$ by the Gaussian operator-norm bound on a subspace of dimension at most twice the leading dimension. Finally, let $B'$ be a rectangular matrix with as many rows as the number of columns of $G$ and with $p$ columns. The operator taking $B'$ to $\diag_{\rm vec}(G B' V^\top)$ has norm at most $(\log n)^C$ from Frobenius to Euclidean space. Its rows are the independent centered tensor products of the Gaussian rows with $v_i$. The sum of row covariance matrices is the identity, the maximum expected squared row length is $O(p^2/n)$ and row lengths after Gaussian truncation are $O(p/\sqrt n)$, using $p\gg\log n$, which follows because the leading dimension grows polynomially. Apply rectangular matrix Bernstein to the independent one-row summands. The same bounds hold with any required polynomial tail by increasing logarithmic factors. This proves the null estimate, and the operator in \eqref{a:cross} is itself a bounded-degree polynomial in the frame. Thus the rule applies without using $F$ in the test.

Let $X$ be feasible, and write $X=YY^\top$, a Gram factorization in which $Y$ is used locally for the factor. Let $\xi$ be a real number between zero and one measuring normalized loss. Suppose the value of $X$ is within $\xi\tau$ of optimality. Use $Y_1,Y_2,Y_3,Q,B$ as in Section~\ref{u:curve}, with the chosen cutoff $m$. The deterministic trace and norm estimates there give
\[
 \|L^{-1}Q L^{-1}\|_*=O(1),\quad
 \|Y_2\|_{\F}/\sqrt n=O(n^{-\gamma\kappa/2}),\qquad
 \|Y_3\|_{\F}/\sqrt n=O(\sqrt{\tau L_f}).
\]
The first equality bounds the weighted nuclear norm by the block energies. The second and third use the minimum depths in the middle and far blocks, respectively. As there, dropping $Y_3$ gives $\langle|q(Q)|\rangle=O(\sqrt{\tau L_f})$ by expansion of the unit diagonal and Cauchy--Schwarz. Lemma~\ref{a:small} now implies $\|B\|_{\F}=O(\sqrt{\tau L_f})$, since the leading block is a compression of $Q$. We always choose $\eta$ sufficiently small, so that $L_f\le C n^{\gamma\eta}$, by the definition of the reciprocal cutoff, also covers the fixed cutoff for large $n$.

Complete the square in $K$ from \eqref{a:pair} between $V$ and its complement as in Section~\ref{u:cert}. In coordinates on that complement write the complementary block as $K_b=R^{-1/2}(I+E)R^{-1/2}$, which defines its relative error matrix $E$. Here $\|E\|\ll_{\rm p}1$ by the transferred certificate estimates. The Schur complement is bounded below by $-\tau n^{-c}I$ for some positive $c$ by the certificate calculation. Also $\tr(K X)/n\le \tau(\xi+O(n^{-c}))$, by the value gap and the dual candidate value. Hence, for some positive $c'$,
\[
 \frac1{\sqrt n}\left\|R^{-1/2}
       \left(Y_2+Y_3+\tfrac12 R D Y_1\right)\right\|_{\F}
               \le C\sqrt\tau\,(\sqrt\xi+n^{-c'})
\]
The inequality is the energy bound obtained by completing the square and absorbing the power-saving Schur error. In this expression the inverse acts on the complement. Indeed the exact correction uses $K_b^{-1}(I-P)$ in place of $R$, and the error in the energy norm follows from $\|R^{1/2}D V\|=O(\sqrt\tau)$ by the transferred quadratic correction estimate. Project beyond $m$ and use $\|R_f\|\le C L_f$, the reciprocal cutoff bound.

Expand the unit diagonal and use Cauchy--Schwarz on the terms involving $Y_3$. The squared term and the cross term with $Y_2$ have empirical absolute means at most $C(\tau L_f+\sqrt{\tau L_f}\,n^{-\gamma\kappa/2})\ll_{\rm p}\sqrt\tau$ by substituting the reciprocal cutoff bound and taking $\eta$ sufficiently small relative to the fixed leading-frame and depth exponents. The mean removed in $q(Q)$ is accounted for by $\|Y_3\|_{\F}^2/n$. For a positive residual exponent $c''$, the cross term with $Y_1$ therefore gives
\begin{equation}\label{a:eq}
 \left\langle\left|q(Q)-n\,\diag_{\rm vec}(R_f D V B V^\top)\right|\right\rangle
       \le C\sqrt{\tau L_f}\,(\sqrt\xi+n^{-c'})+O(\sqrt\tau\,n^{-c''})
\end{equation}
The inequality follows by substituting the completed-square estimate into the far-block cross term; the remaining unit-diagonal terms have a power-saving bound, represented by a positive exponent $c''$. Replace $R_f$ by $b_f(I-P)$ using \eqref{a:cross}. This costs $O(n^\zeta L_f^{3/2}\tau)\ll_{\rm p}\sqrt\tau$, since the sum of the transfer loss and three halves of the reciprocal-cutoff exponent is smaller than half the dimension exponent. Dropping the $P$ part costs at most $C\|V^\top D V\|\|B\|_*=O(\tau)$, by the transferred certificate covariance estimate and the bounded positive trace of $B$. The remaining vector is
$b_f\,\diag_{\rm vec}(D)(\tr B+z(B))$ with coordinatewise multiplication. Since $\tr B=1-O(n^{-\gamma\kappa}+\tau L_f)$ by the middle and far trace bounds, \eqref{a:diagupper} and \eqref{u:d1} bound its difference from $b_f\diag_{\rm vec}(D)$ in empirical absolute mean by $\ll_{\rm p}\sqrt\tau$, by Cauchy--Schwarz for the centered measurement term and the vanishing trace deficit. Finally \eqref{u:row} identifies $\diag_{\rm vec}(D)$ with $q(W)$ up to such an error, padding $W$ by zeros.

Apply Lemma~\ref{a:small} to $Q-b_f W$, whose weighted nuclear norm is bounded by a fixed constant independent of the cutoffs. We obtain
\begin{equation}\label{a:stable}
 \|Q-b_fW\|_{\F}\le C\sqrt\tau
      \left(e+\sqrt{L_f}(\sqrt\xi+n^{-c'})+n^{-c''}\right).
\end{equation}
The inequality applies the uniform measurement lemma to the preceding diagonal identity and its two approximation errors. All constants multiplying the errors here can be taken independent of the cutoff. The power $c'$ in the square completion is independent of $\eta$. For a fixed positive loss exponent $d$, assume $\xi\le n^{-d}$, the power-saving loss regime. Then first choose $\eta$ small enough relative to $d,c',\kappa$ and take the power-saving version of Lemma~\ref{a:small}. Then $\|B-W\|_{\F}\ll_{\rm p}\sqrt\tau$ by the bound for $b_f$. If $\xi=o(1)$, the general vanishing-loss regime, take a fixed arbitrarily small $e$ and then a fixed $\delta$ small enough for that lemma and $\delta^{1-\gamma}\le e$, which bounds the omitted reciprocal mean by the chosen tolerance. Taking $n\to\infty$ and then $e\downarrow0$ gives $\|B-W\|_{\F}=o(\sqrt\tau)$, by the uniform constant in \eqref{a:stable} and the reciprocal-mean estimate. Compressing to the support of $W$ and using positivity as in Lemma~\ref{u:stability} gives the claimed nuclear error in both cases. For every fixed positive $\varepsilon$ smaller than the critical rank coefficient, $W$ has at least $(c_*-\varepsilon)N$ eigenvalues bounded below by $c_\varepsilon\tau$ for large $n$. The nuclear approximation therefore also gives the rank lower bound by the variational principle.

\subsection{Sparse projections from the Gaussian evolution}\label{a:flow}
We need \eqref{u:sparseproj} near the edge, where a union bound over coordinate sets is too large for fixed-degree tests. We give a continuous-time argument. With high probability, for every integer prefix length $j$ at least $N$ and every nonempty row set $S_0$ of size $s$, with $U_j$ denoting the first $j$ columns of the eigenframe,
\begin{equation}\label{a:sparse}
           \|\Pi_{S_0} U_j\|^2\le C(j+s\log n)/n ,
\end{equation}
The inequality bounds the restricted projection uniformly over prefixes and row sets; the continuous-time argument below proves it. Constants may depend on $\rho$.

Let $t$ range over nonnegative time, and let $H_t$ be symmetric matrix Brownian motion with independent upper triangular increments of variances $\dd t/n$ off and $2\dd t/n$ on the diagonal. Define $T_0=-2\log\rho$, the evolution time that gives the prescribed smoothing. Let $\mathcal{B}_t$ solve $\dd \mathcal{B}_t=-\mathcal{B}_t\,\dd t/2+\dd H_t$, the matrix Ornstein--Uhlenbeck equation, starting at $Y$. Thus $\mathcal{B}_{T_0}$ has the law of $A_0$ in Theorem~\ref{a:thm}. 

With high probability at all times $t\in[T_0/2,T_0]$ the eigenvalues differ from their semicircle quantiles by at most $n^{-2/3+1/50}$. For each fixed time apply \eqref{angularineq} to the spectral failure event with half that threshold. The constants can be uniform by performing a final evolution of length $T_0/2$ from the intermediate input at time $t-T_0/2$. This intermediate input still has $\chi_{D_{\rm in}}\le1$, by the $L^2$ contraction of the stationary Gaussian transition on polynomials. GOE rigidity \cite{eyy} and the degree hypothesis give failure smaller than any inverse polynomial. Use a mesh of step $n^{-8}$. Between mesh points the deterministic drift of the initial matrix at the left endpoint is $O(n^{-8})$ in norm on its good event. Each noise increment has supremum $O(n^{-9/2}\log n)$ there with overwhelming probability, by multiplying the equation by $e^{t/2}$ and using the Brownian maximum bound for each scalar integral. The Frobenius bound and Weyl's inequality suffice for interpolation.

Fix a positive terminal depth $u$ between $\tau$ and one. Let $z$ be a real scalar argument strictly larger than two. Define the semicircle Stieltjes transform $m$ and the backward scalar trajectory $z_t$ by:
\[
      m(z)=(z-\sqrt{z^2-4})/2,\qquad
      z_{T_0}=2+u,\qquad
      \dot z_t=m(z_t)-z_t/2 .
\]
The first equality defines the transform on the real axis above the spectrum. The second specifies the terminal condition, and the third is the characteristic differential equation. Then $z_t=2\cosh(\operatorname{arcosh}(1+u/2)+(T_0-t)/2)$ by direct differentiation and the terminal condition. Define $g=z_t-2$, the time-dependent spectral gap. It is comparable to $(\sqrt u+T_0-t)^2$. Work until the first violation of the spectral event just stated, stopping immediately if it fails initially. Define $R_t=(z_t I-\mathcal{B}_t)^{-1}$, $m_n=\tr R_t/n$, $q_n=\tr R_t^2/n$, and $q(z)=-m'(z)$: these are the resolvent, its normalized first and second traces, and the limiting second trace, respectively. Set $\Delta=n^{-2/3+1/50}$, the rigidity error. On the stopped interval $\|R_t\|\le 2/g$ for large $n$, because the quantile error is negligible relative to the gap. Moreover,
\[
  |m_n-m(z_t)|\le C(\Delta g^{-1/2}+1/(ng)),\qquad
  |q_n-q(z_t)|\le C(\Delta g^{-3/2}+1/(ng^2)).
\]
The first inequality compares the first resolvent trace with its semicircle integral, and the second does the same for the squared resolvent. To justify both, let $l$ be a positive integer. The monotone quantile error for the $l$th reciprocal power is $O(1/(n g^l))$. The integral against the semicircle for each of the two powers $l$ equal to two or three is $O(g^{3/2-l})$. By the mean value theorem and $\Delta=o(g)$, which follows uniformly from the minimum gap $\tau$, these estimates give the displays. Here $ng^{3/2}\gg1$ follows from the same minimum gap and the GOE dimension exponent.

Fix a deterministic unit vector $x$ and define $q_x=x^\top R_t^2 x$, the squared resolvent norm of that vector. The matrix It\^o rule gives
\[
 \dd R_t=R_t\dd H_t R_t+
   \left(\tfrac12 R_t+(m_n-m(z_t))R_t^2+n^{-1}R_t^3\right)\dd t .
\]
The differential identity follows from the inverse-matrix It\^o rule and the characteristic equation. Specifically, for any adapted matrix $M$, $\dd H_t M\dd H_t=(\tr(M)I+M^\top)\dd t/n$ by the covariance of the independent symmetric Brownian increments. Applying the product rule to $R_t^2$ therefore gives
\begin{align*}
  \dd q_x={}&2x^\top R_t^2\dd H_t R_t x\\
   &+\left((1+q_n)q_x+
             2(m_n-m(z_t))x^\top R_t^3 x
                 +3n^{-1}x^\top R_t^4 x\right)\dd t .
\end{align*}
The equality is the scalar product rule: the first line is the martingale increment, and the second combines twice the resolvent drift with its quadratic variation. In $\dd\log q_x$ the negative quadratic variation drift may be discarded for an upper bound. The martingale has quadratic variation rate at most $C/(n g^2)$, since $\|R_t^2x\|\le(2/g)\|R_t x\|$ by the stopped resolvent bound. Its total stopped quadratic variation is at most $C/(n u^{3/2})$. The integrated error in the upper drift from replacing it by $1+q(z_t)$ is
\[
 O\left(\int_{T_0/2}^{T_0}
          \left(\Delta g^{-3/2}+\frac1{ng^2}\right)\dd t\right)
       =O\left(\Delta/u+1/(nu^{3/2})\right)=o(1).
\]
The first equality integrates powers of the characteristic gap, using its comparison with the squared remaining time plus terminal square root. The second uses the minimum terminal depth and the rigidity exponent. The exact leading integral of $1+q(z_t)$ is at most $C+\log(1/\sqrt u)$. Indeed define $v_t$ by $z_t=2\cosh v_t$, the hyperbolic parametrization of the characteristic. The integrand becomes $(1+\coth v_t)/2$, and $\dot v_t=-1/2$ by the characteristic equation. Also $q_x$ is initially bounded on the event, since the initial gap at time $T_0/2$ is bounded away from zero. The exponential martingale inequality now gives
\begin{equation}\label{a:tail}
 \Prob\left(q_x(T_0)>C/\sqrt u,\ \text{the spectral event holds}\right)
                     \le \exp(-c n u^{3/2}).
\end{equation}
Inside the probability, the strict inequality defines the upper-tail event. The probability inequality follows from the exponential martingale bound using the stopped quadratic-variation estimate. For example, for a continuous local martingale of quadratic variation at most $v$, applying the nonnegative exponential supermartingale with parameter $1/v$ bounds a rise of one at the terminal time by $e^{-1/(2v)}$.

Choose a sufficiently large fixed constant $C_1$ and set $u=(C_1(j+s\log n)/n)^{2/3}$; this definition balances the concentration exponent with the coordinate-net entropy. When this exceeds one, \eqref{a:sparse} is trivial after increasing $C$. Otherwise the first $j$ eigenvalues have depths at most $C u$ by the quantile bound. Thus $\|U_j^\top x\|^2\le C u^2 q_x(T_0)\le C u^{3/2}$: the first inequality compares each leading spectral coefficient with its squared reciprocal at the chosen shift, and the second uses the preceding tail bound. This holds outside the event in \eqref{a:tail}, on the common spectral event. Take nets on all coordinate sets, of total size at most $\binom ns 9^s$ for each $s$, and sum over $s,j$. The exceptional spectral event is charged once. This proves \eqref{a:sparse}.

\subsection{Eliminating extra null directions}\label{a:end}
First we establish \eqref{u:margin}. Choose a sufficiently small fixed positive exponent $\nu$ and set $s=\lfloor N n^{-\nu}\rfloor$, the deletion size for the transfer argument, instead of the logarithmic cutoff in Section~\ref{u:block}. Use the same definitions of a candidate set, its minor and the chosen minor optimizer $Y Y^\top$ there, with $Y$ again denoting the factor. From the deterministic gap calculation in that section the extension $\widetilde{X}$ has normalized loss $O(s/n)\le \tau n^{-1/10}$; the inequality follows by substituting the GOE dimension and depth scales. Thus, for some positive exponent $b$ independent of the sufficiently small deletion exponent, Section~\ref{a:stability} gives
\[
                    \|\widetilde{X}/n-V W V^\top\|_*\le n^{-b}
\]
The inequality is the power-saving nuclear stability bound for the extended feasible matrix. Choose $0<\nu<\min(b/2,1/20)$; the positivity condition makes the deletion size smaller than the critical dimension by a power; the upper restriction involving $b$ protects the nuclear-stability error, and the remaining upper restriction preserves the fixed error margins. As in Section~\ref{u:block}, $\Phi$ spans the minor directions of depth at most $a_1\tau$ with positive constants $a_1,a_2$ strictly ordered below $t_0$, leaving a fixed gap between the two depth cutoffs. We have $\operatorname{rank}\Phi\asymp N$ by interlacing. The projection bound used in that argument now follows from \eqref{a:sparse}, since $s\log n=o(N)$ by the polynomial reduction in deletion size. The same variational estimate gives squared Frobenius leakage $O(sN/(n\tau))=o(s)$ beyond depth $a_2\tau$, because the ratio of the critical dimension to the ambient dimension times the depth tends to zero. The nuclear error divided by $\tau$ is $O(N n^{-b})=o(s)$ by the choice of deletion exponent below $b$. Thus $\Phi^\top Y Y^\top\Phi$ has at least $c N$ eigenvalues at least $c n\tau$. In particular $Y Y^\top$ has this property. Its largest $s$ eigenvalues have sum $O(n^{1-\nu})$ by the same nuclear approximation.

Here a simpler proof of \eqref{u:nuclear} is available. Condition on the original unsmoothed input and the minor of $A$. For a fixed set, the coupling $H$ has independent Gaussian entries of variance $(1-\rho^2)/n$ with arbitrary means, and the minor factor is fixed. On the stated eigenvalue condition for $Y Y^\top$, project $H$ onto $l=\lfloor c N\rfloor$ orthonormal eigenvectors, where the equality chooses a fixed critical-size subspace, having the stated lower bound. The nuclear norm of $Y^\top H$ dominates $\sqrt{c n\tau}$ times the nuclear norm of the projected matrix. After rescaling, the latter is a fixed translate of an $l$-by-$s$ standard Gaussian matrix. Except with probability $\exp(-c'ls)$ this translated matrix has nuclear norm at least $c'' s\sqrt l$. To see this, two independent draws violating the bound would give a centered difference of nuclear norm at most $2c'' s\sqrt l$. The centered matrix has expected nuclear norm at least a constant times $s\sqrt l$ by its Frobenius norm squared divided by its operator norm, using the Gaussian norm bounds and $s=o(l)$, which follows from the polynomial deletion reduction. Its nuclear norm is $\sqrt{s}$-Lipschitz in Frobenius distance, so Gaussian concentration \cite{blm} gives the asserted exponential bound after taking the square root of the failure probability for the difference. This proves \eqref{u:nuclear} uniformly by a union bound, without conditioning on candidacy.

For a fixed small positive shift $z$, the entrywise estimate after \eqref{a:diagupper} applied to $(zI-A)^{-1}$ gives the diagonal scalar approximation to the compression on $S_0$ in operator norm, since $s n^{-1/2+\zeta}=o(1)$ for a sufficiently small transfer loss, by the GOE dimension exponent. As in \eqref{u:schur}, the isotropic scalar is $1+o_z(1)+o_n(1)$. We get \eqref{u:couple4} and $\|Q_z\|\le C_z$ by the same Schur argument, and
\[
        \max_j\|(Q_z)_{j,*}\|^2\le C_z s n^{-1+2\zeta}.
\]
The inequality bounds each resolvent-coupling row by summing the squared entrywise errors and using the uniformly invertible compressed resolvent. Choose $\zeta<\nu/5$; this makes all transfer losses smaller than the deletion exponent. The argument of \eqref{u:opposite} now applies verbatim with the following error bounds. The diagonal contribution in the energy estimate is $O_z(s n^{3\zeta}\sqrt\tau)=o(s)$ by \eqref{a:pair}. The sum in parentheses in the nuclear duality argument is bounded by
\[
       C_z s n^{-1+2\zeta}
                  (n^{1-\nu}+n^{1+\zeta}\sqrt\tau)=o(s).
\]
The equality follows by dividing by the deletion size: both terms vanish by the chosen relation between transfer loss and deletion exponent, and the fixed GOE depth exponent. The two bounds on $\|Y^\top H\|_*$ contradict each other for sufficiently small $c_0,z$. This proves \eqref{u:margin}.

Finally use the inertia argument of Section~\ref{u:count}. The reference lower bound for $J$ and \eqref{u:residual} follow from the transferred certificate and \eqref{a:pair}. For reciprocal block scales $s,t$, the condition $st\ge 1/\tau$ selects the Frobenius-error regime. Its block estimates use \eqref{u:twoblock} with arbitrarily small power loss, absorbed by the residual saving $n^{-a_{\rm res}}$ from \eqref{u:residual}. For $st<1/\tau$, the complementary regime, \eqref{a:sparse} supplies the needed bounds because each block of reciprocal scale $s$ lies in a prefix of length $O(n s^{-3/2})$ by the gap bounds, enlarged to at least $N$ if necessary. The analogous statement holds for $t$.

For the bounded-reciprocal block we require a final change. On every set $S_1$ of size at most $n^{1-\beta+4\lambda}$ the entrywise estimate for $T$ implies
\[
 \big\|\Pi_{S_1} T\Pi_{S_1}^\top-(\tr T/n) I\big\|_{\F}^2
    \le C n^{1-2\beta+10\lambda+2\zeta}=o(N).
\]
The inequality sums the squared entrywise errors over the coordinate block. The equality follows from $10\lambda+2\zeta<3\beta-1$, a strict margin available under the exponent choices. Thus $Z^\top Z$ in Section~\ref{u:count} is bounded above by $(1+o(1))I$ outside $o(N)$ dimensions, by taking a sufficiently slowly vanishing operator threshold. No uniform operator bound on $Z$ is needed. Indeed $\|Z^\top M Z\|\le \|B_0\|\|T\|^2=o(1)$: the inequality is the same submultiplicative bound as in the invariant argument, and the equality uses the certificate and reciprocal cutoff. Moreover, the two estimates for $MZ$ in that section use only the bounds on $B_0,R,T$ and \eqref{u:d4}, all with strict power margins. It follows from the inverse identity there and the min--max principle that $Z^\top J^{-1} Z$ has at most $o(N)$ eigenvalues above $1+c_0/8$. This suffices for the same inertia conclusion. Sending the fixed $\varepsilon$ in the compression to zero finishes the rank upper bound and the proof of Theorem~\ref{a:thm}.

\section{Compatibility of the auxiliary parameters}\label{sec:parameters}
All auxiliary choices are made with the edge exponent, the edge-profile constants, and any fixed smoothing parameter held fixed. They do not assert an optimized convergence rate. The following order makes the power margins used above compatible.

First choose the positive leading-frame exponent $\kappa$ so that
\[
 10\kappa<\min\{\beta,1-2\beta\}.
\]
The inequality leaves room both below the critical dimension exponent and below the quadratic-frame threshold. The right side is positive because the density exponent is positive. Next choose the positive reciprocal cutoff exponent $\lambda$ so that
\[
 \lambda<\min\{\beta,\gamma\kappa\}/20.
\]
This inequality keeps the truncated reciprocal operator smaller than the frame and depth errors. It implies the conditions used in the invariant inertia argument:
\[
 7\lambda<\beta,\qquad 6\lambda+\kappa<\beta,
 \qquad 2\lambda<\gamma\kappa/2.
\]
The first inequality follows directly from the cutoff restriction. For the second, the same restriction bounds six times the cutoff exponent by three tenths of the dimension exponent, while the leading-frame restriction bounds the remaining term by one tenth. The third follows from the cutoff restriction involving the edge exponent.

Choose the positive far-cutoff exponent $\eta$ smaller than $\gamma\kappa/100$. This restriction makes its reciprocal-energy loss smaller than the leading-frame gain. For a near-optimality hypothesis with a prescribed power saving, shrink $\eta$ further after fixing that saving and the power in the square-completion estimate of Section~\ref{a:stability}. For an arbitrary little-oh loss, use a fixed error tolerance first, then a sufficiently small fixed fractional cutoff, and finally let the tolerance tend to zero after the matrix dimension. Thus no unknown rate of convergence is used to select a power cutoff.

The polynomial exponents in the edge hypotheses impose a further finite set of positive margins. Any auxiliary exponent above may be decreased to fit those margins. All empirical-process and certificate estimates then have fixed positive power savings. In the rectangular-block approximation, choose its local positive exponent $\nu$ so that
\[
 2\nu<\min\{1-\gamma,\gamma,1-2\beta-\kappa\}.
\]
The three upper bounds make the larger-block sum converge, make the smaller-block sum converge, and keep the initial-block entropy sublinear, respectively. Each is positive under the preceding choices. At the sublinear cutoff choose the measurement-error power $c_\eta$ sufficiently small that
\[
 2c_\eta<\eta(1-\gamma),\qquad
 2\beta+\kappa+2\nu+2c_\eta<1.
\]
The first inequality makes the remaining entropy bound sublinear after the inverse squared error is included. The second does the same for the initial pair. The available strict margins ensure that such a positive choice exists.

For the deleted-block resolvents, the local exponent $d$ is the reciprocal of $\gamma$. Choose a fixed integer moment order $j_0$ larger than both $d$ and two, then a sufficiently large fixed integer $j$ larger than $j_0$. These choices give the strict exponent gap in the inverse-series expansion and the spectral separation used to bound the coupling. The moment orders remain fixed as the matrix dimension grows.

For Gaussian smoothing, the edge exponents specialize to their GOE values. Choose the polynomial-test loss $\zeta$ positive and smaller than every finite strict power margin in the transferred certificate and dyadic estimates. In particular require
\[
 10\lambda+2\zeta<3\beta-1.
\]
This inequality is the squared-Frobenius margin in the final bounded-reciprocal compression. A positive choice is possible because the GOE dimension exponent is two fifths and the cutoff is smaller than one twentieth of that exponent. The comparison degree grows at least as the square of the logarithm, so every fixed moment order used by the polynomial-test rule lies within its allowed complexity budget for all sufficiently large dimensions.

Finally choose the positive exponent in the Gaussian deleted-set size after obtaining the nuclear stability exponent $b$, smaller than both $b/2$ and $1/20$. Choose the transfer loss there smaller than one fifth of that deletion exponent. This last choice is compatible with every earlier upper restriction on the loss. The fixed rank excess, depth-separation constants, and positive clipping margin are selected before the small fixed resolvent shift; the dimension is then taken large. Sending a fixed rank excess to zero or an accuracy tolerance to zero is a subsequent limit, as specified in the corresponding conclusions.

\section{Further consequences of the variational formula}\label{sec:consequences}
This section separates consequences of the proved limiting curve from extensions requiring new uniform probabilistic estimates.

\subsection{The cubic loss at the critical dimension}
Use the positive constants $c_*,t_*,\gamma$ and the function $\Psi$ of Theorem~\ref{u:thm}. Define $K_\gamma$ by
\[
 K_\gamma=\frac{(1+\gamma)^2}{6c_*^4}
 =\frac{\gamma^4t_*^4}{6(1+\gamma)^2}.
\]
The first equality defines the coefficient; the second substitutes $c_*=(1+\gamma)/(\gamma t_*)$, which is the main theorem's critical-rank formula in the parameter $\gamma$.
\begin{prop}[Cubic expansion of the limiting value curve]\label{prop:cubic}
As a positive real $s$ tends to zero,
\[
 \Psi(c_*-s)-\Psi(c_*)=K_\gamma s^3+O(s^4).
\]
This expansion follows from differentiating the explicit limiting curve, as proved below; its limit is taken after the large-matrix limit in Theorem~\ref{u:thm}.
\end{prop}
\begin{proof}
For $c$ strictly between zero and $c_*$ define the residual level $f(c)$ by
\[
 f(c)=a_c-h(c)=\frac1c-\frac{\gamma}{1+\gamma}h(c).
\]
The first equality defines the residual; the second substitutes the formula for $a_c$ obtained by integrating the unit-mass constraint. Differentiation of the value and this residual gives
\[
 \Psi'(c)=-\frac{f(c)^2}{2},\qquad
 f(c_*)=0,\qquad f'(c_*)=-\frac{1+\gamma}{c_*^2}.
\]
The first identity follows by differentiating the displayed formula for $\Psi$; the second is the defining saturation condition. For the third, differentiate the residual formula, use $h'(c)=\gamma h(c)/c$, the derivative of the power profile, and substitute the saturation condition. For a positive increment $u$, Taylor's theorem on a fixed neighborhood of the positive point $c_*$ now gives
\[
 f(c_*-u)=\frac{1+\gamma}{c_*^2}u+O(u^2).
\]
This is the first-order Taylor expansion with a bounded second derivative. Integrating the derivative of $\Psi$ yields
\[
 \Psi(c_*-s)-\Psi(c_*)
 =\frac12\int_0^s f(c_*-u)^2\,\dd u
 =\frac{(1+\gamma)^2}{6c_*^4}s^3+O(s^4).
\]
The first equality is the fundamental theorem of calculus with reversed limits; the second squares the preceding expansion and integrates the quadratic leading term and cubic remainder separately.
\end{proof}

\begin{thm}[A shrinking cubic window]\label{thm:shrinking-cubic}
Let $a_0$ be the positive remainder exponent of Proposition~\ref{prop:value-rate}. Let $s_n$ be a positive sequence tending to zero and satisfying
\[
 n^{-a_0}+N^{-1}=o(s_n^3).
\]
This assumption makes the value remainder and rank-rounding error negligible compared with the cubic loss. Define the integer rank cap $r_n=\lfloor(c_*-s_n)N\rfloor$; this equality rounds the desired dimension downward. Then, with high probability,
\[
 V(A)-V^{[r_n]}(A)=\tau K_\gamma s_n^3(1+o(1)).
\]
This equality combines the uniform finite-size remainder with the cubic expansion, as proved below. Since $a_0\le\beta/100$ by the definition of the minimum $\theta$, the rank-rounding power is smaller than the displayed value remainder. Thus any power window whose positive exponent is less than $a_0/3$ satisfies both parts of the hypothesis.

More generally, let $\varepsilon_n$ be a positive sequence tending to zero and suppose
\[
 n^{-a_0}+N^{-1}=o(\varepsilon_n).
\]
This assumption makes the finite-size error negligible compared with the requested objective accuracy. Let $R_n(\varepsilon_n)$ be the smallest rank of a feasible matrix with objective gap at most $\varepsilon_n\tau$ from the unrestricted optimum. Then
\[
 \frac{R_n(\varepsilon_n)}N
 =c_*-K_\gamma^{-1/3}\varepsilon_n^{1/3}
       +o_{\mathbb P}(\varepsilon_n^{1/3}).
\]
The equality states matching necessity and feasibility: every matrix meeting the target has at least this many dimensions up to the stated error, and an optimizer at a matching rank attains the target.
\end{thm}
\begin{proof}
The ratio of the rounded rank differs from the intended ratio by at most $N^{-1}$, by the defining floor operation. The function $\Psi$ is Lipschitz on a fixed compact neighborhood of the positive critical point, because its one-sided derivative there is bounded. Proposition~\ref{prop:value-rate} and Proposition~\ref{prop:cubic} give
\[
 \frac{V(A)-V^{[r_n]}(A)}\tau
 =K_\gamma s_n^3+O(s_n^4+n^{-a_0}+N^{-1}).
\]
The equality combines the two value remainders, the cubic Taylor remainder, and the rounding bound. The assumed error comparison proves the first assertion.

For the second assertion, fix a positive real $\zeta$ smaller than one; this restriction gives two positive multiples of the target rank deficit. Consider the two rank caps obtained by rounding the critical ratio minus, respectively, $1+\zeta$ and $1-\zeta$ times $K_\gamma^{-1/3}\varepsilon_n^{1/3}$. The first part, with these two sequences, implies that their optimal losses divided by $\varepsilon_n\tau$ converge respectively to $(1+\zeta)^3$ and $(1-\zeta)^3$. The first limit exceeds one, so no matrix of the smaller rank meets the accuracy target. The second limit is below one, so an optimizer at the larger rank does meet it. Such optimizers exist by compactness of the closed rank-constrained feasible set. Monotonicity in the rank cap brackets $R_n(\varepsilon_n)$ between these two ranks. Letting the fixed tolerance $\zeta$ tend to zero proves the stated convergence in probability. The construction of Section~\ref{sec:algorithm}, with its weights restricted to the chosen cap, gives the same feasibility conclusion when the tolerance is fixed, because its additional error is negligible on the accuracy scale.
\end{proof}
The lower bound applies to every feasible configuration; it does not assume that an algorithm finds a global optimizer. The supported shrinking window is deliberately conservative. We do not assert a cubic law for arbitrary sequences tending to zero.

\subsection{A deterministic variational observation}
Let $c$ be positive and let $h$ be a continuous increasing real function on the interval $[0,c]$. For a square-integrable nonnegative function $u$ of integral one, define its energy by
\[
 \mathcal{J}_h(u)=\int_0^c\bigl(h(x)u(x)+u(x)^2/2\bigr)\,\dd x.
\]
This equality defines the functional. Let $a$ be the unique real number for which the integral of $(a-h)_+$ is one, and write $u_*=(a-h)_+$ for the resulting function; this equality defines the candidate minimizer. Existence and uniqueness of $a$ follow from continuity and strict increase of the integral once it is positive, together with its unbounded growth.
\begin{prop}[Variational solution and stability for a general profile]\label{prop:general-profile}
For every admissible $u$,
\[
 \mathcal{J}_h(u)-\mathcal{J}_h(u_*)\ge\tfrac12\|u-u_*\|_{L^2[0,c]}^2.
\]
The inequality is the optimality and stability conclusion proved below. In particular, $u_*$ is the unique minimizer up to equality almost everywhere.
\end{prop}
\begin{proof}
Put $v=u-u_*$, which defines the difference. Expanding the quadratic term gives
\[
 \mathcal{J}_h(u)-\mathcal{J}_h(u_*)
 =\tfrac12\|v\|_2^2+\int_0^c(h+u_*)v
 =\tfrac12\|v\|_2^2+\int_{\{h\ge a\}}(h-a)u.
\]
The first equality is the quadratic expansion. For the second, subtract $a\int v$, which vanishes because both functions have integral one, and use the defining positive-part formula: on its positive support $h+u_*$ is $a$, while on the complementary set $u_*$ vanishes. The index inequality selects the region where the profile reaches or exceeds the allocation level. The final integral is nonnegative since both factors are nonnegative there. This proves the inequality and uniqueness.
\end{proof}
This proposition identifies the variational solution for a general profile. Establishing the corresponding random-matrix rank theorem still requires uniform diagonal measurement, deletion, and inertia estimates at the appropriate spectral scale. The deterministic formula alone does not supply those estimates.

\subsection{Perturbation of objective values}
\begin{lem}[Operator-norm perturbation]\label{lem:perturbation}
Let $A,B$ be symmetric matrices of the same size. For every positive rank cap $r$,
\[
 |V^{[r]}(A)-V^{[r]}(B)|\le\|A-B\|.
\]
The bound follows from the trace constraint and positive semidefiniteness, as proved below, and is uniform in the rank cap. It also holds without a rank constraint.
\end{lem}
\begin{proof}
For a feasible $X$, diagonalization and positivity give
\[
 |\tr((A-B)X)|\le\|A-B\|\tr X=n\|A-B\|.
\]
The inequality follows from the operator bounds on the symmetric difference; the equality uses the unit diagonal of $X$. Divide by $n$, take suprema over the common feasible set, and interchange $A$ and $B$ to obtain the absolute difference bound.
\end{proof}
Consequently an operator perturbation negligible compared with $\tau$ preserves the leading rank-constrained value curve. This conclusion concerns values; exact optimizer rank can change under arbitrarily small perturbations and requires separate structural control.

\section{Constructing a feasible matrix from spectral data}\label{sec:algorithm}
The proof of Section~\ref{u:cert} is an explicit randomized construction. It takes the spectral data, the leading dimension and the reciprocal cutoff as inputs. We count exact real arithmetic, comparisons and scalar square roots, with independent Gaussian sampling and one positive matrix square root as additional primitives. We state this interface explicitly: an arithmetic count after an eigendecomposition does not assert that an exact eigendecomposition is obtainable using a finite number of field operations.

\par\medskip\noindent\begin{minipage}{\linewidth}
\newcounter{certalgorithm}\refstepcounter{certalgorithm}
\begin{center}\rule{.95\linewidth}{.7pt}\end{center}
\noindent\textbf{Algorithm 1: Corrected spectral Gram factor}\label{alg:certificate}

\noindent\textit{Input:} An orthonormal eigenbasis, ordered depths satisfying the spectral hypotheses, the dimension $p$ and cutoff $n^\lambda$ prescribed in Section~\ref{u:cert}, and optionally a positive integer rank cap $r$ whose ratio to $N$ lies in a fixed compact subinterval of the positive reals. \textit{Output:} A positive semidefinite matrix with unit diagonal, represented by a unit-row Gram factor.
\begin{enumerate}
\item Extract the first $p$ eigenvectors as the matrix $V$.
\item Determine the unique level whose positive differences from the depths sum to one, and place those differences in the diagonal matrix $W$. For a supplied rank cap in a fixed compact proportional range, use only the first $r$ slots in this calculation and place zeros afterward, obtaining $W_r$; use this matrix as $W$ in every subsequent step. Scanning the ordered depths and their prefix sums determines the active support and level.
\item Draw an independent standard Gaussian matrix with $n$ rows and $p$ columns. Let $S$ be the positive square root of its Gram matrix. Form $H$ by multiplying $V$ and $S$.
\item Form the diagonal fluctuation matrix $D$ whose $i$th entry is $h_i^\top W h_i-1$, the squared weighted row length minus its target. Construct the truncated complementary reciprocal operator $T$ from the supplied spectral data.
\item Form $Z$ as the product of $\sqrt n$, $V-TDV/2$, and $W^{1/2}$. Normalize each nonzero row to Euclidean length one. If a zero row occurs, replace the factor by the single column with every entry one, which is a unit-row factor of rank one. Discard all zero columns from the resulting factor.
\item Return the normalized factor as a representation of its product with its transpose.
\end{enumerate}
\begin{center}\rule{.95\linewidth}{.7pt}\end{center}
\end{minipage}\par\medskip

The output is positive semidefinite with unit diagonal by construction. With a rank cap, use the selected allocation in every subsequent step. Proposition~\ref{prop:value-rate} gives its uniform objective guarantee; its factor has at most the permitted number of nonzero columns, and the algorithm discards the zero columns. On the high-probability certificate event every row before normalization has squared length tending uniformly to one, so the fallback is never used there. The rank is at most the number of positive weights. Without a rank cap, Section~\ref{u:cert} proves that the objective differs from the optimum by an amount negligible compared with $\tau$ and that the number of positive weights is $(c_*+o(1))N$; this equality is the active-support asymptotic \eqref{u:w}.

Any supplied signs of the leading eigenvectors give the same output law. Indeed, for a diagonal sign matrix $E$, replace $V$ by $VE$ and $S$ by $ESE$. The latter has the original law conditional on the eigenbasis by Gaussian sign symmetry and uniqueness of the positive square root. The product $H$ changes to $HE$. The fluctuation matrix $D$ is unchanged since $E$ commutes with the diagonal weights and $E^2=I$. Thus $Z$ changes to $ZE$. Row normalization preserves this relation, and the Gram matrix and zero-row decision are unchanged.

After these inputs are supplied, a dense implementation uses $O(n^3)$ arithmetic operations, $np$ independent standard Gaussian samples, one positive matrix square root of order $p$ and $O(n^2)$ storage. The operation bound follows from dense products with at most $n$ rows or columns, including application of the complementary operator. The storage bound holds if that operator or the full eigenbasis is stored densely. Storing only the returned Gram factor uses $O(nN)$ real entries on the certificate event, both without a cap and in the stated proportional-cap range. The arithmetic count assumes the supplied spectral data; it is not an end-to-end complexity bound from raw matrix entries. The following result separates the accuracy required for the leading asymptotic from that required for its finite-size remainder.

\begin{prop}[Perturbations of the supplied factors]\label{rank:approx}
Use the spectral certificate on its success event. Put $F=VW^{1/2}$ and $J=TD$, using the selected allocation, capped or uncapped. Discard the zero columns of $F$ and use the same ordering of the remaining columns in its approximation $\widehat F$. Suppose $\widehat F$ has this reduced column count, and $\widehat J$ is an approximate correction. Define
\[
 e_F=\|\widehat F-F\|_{\F},\qquad
 e_J=\|(\widehat J-J)F\|_{\F},\qquad
 e=(1+\|\widehat J\|/2)e_F+e_J/2 .
\]
These measure factor error, correction error on the occupied directions, and their combined effect. For normalized rows of $\sqrt n(I-\widehat J/2)\widehat F$, replacing individual zero rows by any unit row in the same dimension, feasibility and the cap hold exactly. The change in normalized objective is at most $8\|A\|e$ for all sufficiently large $n$. In particular, $\|A\|=O(1)$ and $e=o(\tau)$ preserve the leading guarantee. To preserve the remainder $O(\tau n^{-a_0})$ in Proposition~\ref{prop:value-rate}, it suffices instead that $e=O(\tau n^{-a_0})$ under the same operator-norm bound. An error of order $o(\tau)$ alone does not preserve that finer rate.
\end{prop}
\begin{proof}
Subtract the two unnormalized factors, first changing $F$ and then $J$. The triangle inequality bounds the Frobenius difference by $\sqrt n e$. Every exact row has norm at least $1/2$ eventually on the certificate event. Normalizing a perturbed row changes its distance from the normalized exact row by a factor at most four, by the reverse triangle inequality and division by the exact row norm. The same bound holds at a zero row, since two unit vectors are at most two apart. The two normalized factors have Frobenius norm $\sqrt n$ and differ by at most $4\sqrt n e$. Expand the difference of their Gram matrices into two products and apply the Frobenius product inequality to obtain the claimed objective bound. The argument requires no independence of the perturbations. It specifies sufficient accuracy for an approximate leading factor and complementary inverse, without assigning a cost to computing them.
\end{proof}

\section{Scope and remaining extensions}\label{sec:extensions}
\paragraph{Eigenvector assumptions and universality.}
The invariant proof uses more than eigenvalue rigidity: it requires uniform diagonal covariance estimates, weighted empirical-process control, sparse projection and two-block estimates, and the deleted-block coupling bounds. A non-Haar extension must establish their joint adaptive versions. The dual-diagonal limit additionally requires rowwise quadratic-form asymptotics and concentration of empirical second moments. These are the relevant interfaces; fixed-dimensional eigenvector universality does not supply them.

Theorem~\ref{a:thm} gives rank, value, and stability after fixed Gaussian smoothing. Corollary~\ref{rank:saturated} transfers the construction at all proportional caps and proves the matching statement in the saturated regime. The subcritical converse and Gaussian empirical dual law are established under the Haar hypothesis. Transferring those conclusions, weakening the advantage or degree assumptions, or allowing the Gaussian noise to vanish requires quantitative comparison and measurement estimates. Constants depending on fixed smoothing cannot be used uniformly as that smoothing vanishes.

Ordinary non-Gaussian Wigner matrices, generalized variance profiles, and non-Gaussian sample covariance matrices require uniform estimates for growing edge eigenspaces. Dense random-graph Max-Cut additionally contains a rank-one mean penalty, as well as discrete entries and non-Haar eigenvectors. The centered Gaussian theorem does not remove that penalty. The minimum rank among graph optima and the rank of every optimum are distinct questions.

\paragraph{Rank regimes and optimizing configurations.}
The value curve treats rank proportional to $N$. Growing ranks negligible compared with $N$ require an energy inequality at a larger loss scale; fixed rank is a separate limit. Theorem~\ref{thm:rank-stability} characterizes all near-optimal rank-constrained configurations and their rescaled eigenvalue measures in the Haar model. The proof controls spectral misalignment before using strong convexity; it does not apply convexity directly to the rank-constrained set. Theorem~\ref{thm:shrinking-cubic} gives a shrinking cubic window using the conservative remainder in Proposition~\ref{prop:value-rate}. Finer windows require a sharper error estimate; no arbitrary exchange of limits is used.

\paragraph{General edges and finite-size behavior.}
Proposition~\ref{prop:general-profile} solves the deterministic variational problem for continuous increasing profiles. A random-matrix theorem still needs matching uniform measurement and deletion estimates. Slowly varying factors change the relation between spectral depth and active dimension. At zero or negative density exponent, reciprocal-depth mass diverges and the present normalization fails. These regimes require separate arguments. The positive spectrum of the dual slack, its smallest positive eigenvalues, finite-coordinate and moderate-deviation limits for its diagonal, and joint fluctuations of rank and value are not determined by the first-order result. Empirical Gaussian convergence alone does not determine extremes or joint coordinate laws.

\paragraph{Perturbations and computation.}
Lemma~\ref{lem:perturbation} gives value stability for operator perturbations negligible on the leading scale. Outliers, a positive fraction of modified edge directions, and anisotropic deformations can change the allocation. The construction in Section~\ref{sec:algorithm} has an exact spectral interface. Proposition~\ref{rank:approx} supplies a sufficient error bound for perturbed factors. Obtaining that accuracy from raw entries in a specified computational model is a separate problem. Finally, the value curve describes global optima of low-rank factorizations; it does not exclude spurious local minima or characterize second-order stationary points.

\appendix
\section*{Proof of the comparison used after smoothing}
For completeness, we give the full comparison argument developed in the companion manuscript~\cite{companion}, including the high-degree truncation at a fixed number of matrix entries and the subsequent removal of the total-degree cutoff using rigidity and Gaussian smoothing. In these appendices the notation is local, and $A$ denotes the unshifted smoothed matrix $A_0$ of Theorem~\ref{angular}.

The comparison proof below is included in full; its random-matrix inputs remain external. The Gaussian examples use GOE rigidity~\cite[Theorem~2.2]{eyy} and covariance rigidity~\cite[Theorem~3.3]{py}, with their variance normalizations checked after Theorem~\ref{u:thm}. The intermediate perturbation uses deformed-Wigner rigidity~\cite[Corollary~3.4]{lssy}: after conditioning on the deformation, the added matrix has off-diagonal variance $1/n$, diagonal variance $2/n$, and Gaussian tails. The deformation must have a compact limiting law, polynomial Stieltjes-transform convergence away from its support, and a uniform inverse-square integral strictly above one on its convex hull. Lemma~\ref{auxa:rig} verifies these hypotheses after variance rescaling. The free-convolution parametrization~\cite[Section~3]{biane} is used only to compare its deterministic quantiles with semicircle quantiles; the implicit-function and edge estimates needed for that comparison are supplied in Lemma~\ref{auxa:rig}. Gaussian hypercontractivity~\cite{od} and Gaussian concentration~\cite{blm} supply the remaining analytic inputs, with their normalizations displayed where used.

In both appendices, $n$ is the matrix dimension, $Q$ is the normalized Gaussian orthogonal ensemble law, $P$ is an arbitrary input law, and $Y$ has law $P$. Let $W$ have law $Q$ independently of $Y$. Fix a correlation $\rho$ strictly between zero and one and put
\[
 A=\rho Y+\sqrt{1-\rho^2}\,W.
\]
The equality defines the smoothed matrix in the appendix notation. The positive integer $D$ is the input moment degree. The quantity $\chi_D$ is the centered advantage of Section~\ref{sec:comparison-input}; its tested moments are assumed to exist. Unsubscripted vector and matrix norms are Euclidean and operator norms, respectively. The symbol $\G$ denotes a good event determined by the input. Positive constants denoted by $c,C$ and indexed variants may change, with dependence on the fixed correlation allowed. An index on a vector, matrix or tensor ranges over its corresponding coordinate set. Indices of polynomial sequences are nonnegative integers unless a positive range is specified. The notation $\tr$ is the unnormalized trace, and subscripts $\op$ and $\F$ indicate the operator and Frobenius norms.

\section{When smoothing controls higher degrees}\label{auxa:sec:smooth}
Let $X$ be a real symmetric matrix of dimension $n$, and let $k$ be a nonnegative integer. Matrix powers below have nonnegative integer exponents $b$, and their indices $i,j$ belong to $\{1,\ldots,n\}$. We consider linear combinations of products of at most $k$ matrix-power entries $(X^b)_{ij}$ and any number of trace factors $\tr X^b$. Count total degree in the entries of $X$ before evaluation. Coefficients and index choices are arbitrary. In the expansion of a matrix-power entry, the two endpoint indices remain unsummed; a trace sums those endpoints as well.

\begin{thm}[Smoothing for products of matrix-power entries]\label{auxa:smooth}
Fix $0<\rho<1$. There are constants $a_1,b,c,C>0$ and, for each dimension $n$ and input degree $D$, a measurable set $\G=\G_{n,D}$ of matrices such that the following holds. Set $d=\min\{\lfloor D/8\rfloor,\lfloor n^{a_1}\rfloor\}$, and suppose $d\ge C\log n$ and $\chi_D\le1$. Then $P(\G^c)\le e^{-bd}$ by the trace and coordinate moment tests in Section~\ref{auxa:sec:smooth}. For every polynomial $F$ of degree at most $n^{a_1}$ with at most $k$ matrix-power factors, where $k\le cd/\log n$,
\begin{equation}\label{auxa:smoothineq}
 \left|\E[\one_{\G}(Y)F(A)]-\E_Q F\right|
      \le (\chi_D+e^{-bd})\norm{F}_{L^2(Q)} .
\end{equation}
The proof separates low, intermediate and high Gaussian degrees. The lower bound on $d$ pays for the union bounds, and the restriction on $k$ lets the smoothing decay absorb the number of exposed indices. The cost of the exceptional event enters only once.

The set is common to all these polynomials. Independent auxiliary randomness is allowed by averaging the polynomial first and using Jensen's inequality. The restriction to $\G$ is essential in this argument since high moments on exceptional inputs need not be controlled.
\end{thm}

\subsection{Trace coordinates}
Let $T_j$ and $U_j$ be the first- and second-kind Chebyshev polynomials, respectively, and let $x$ be their real scalar argument. For a square matrix argument $B$, let $\operatorname{tr}_n(B)=n^{-1}\tr B$ denote its normalized trace. Write $V_j(x)=U_j(x/2)$, $C_j(x)=2T_j(x/2)$ for their matrix-scaled versions, $V_0=1$, $V_{-1}=0$. For $j\ge1$, $C_j=V_j-V_{j-2}$ by the standard first- and second-kind Chebyshev identity at the rescaled argument. Define $u_j,z_j$ for positive integer $j$ and $b_j$ for nonnegative integer $j$ by
\[
 u_j=\tr C_j(X)+n\one_{j=2}-\one_{2\mid j},\qquad
 z_j=\frac{u_j}{\sqrt{2j}},\qquad b_j=\tr V_j(X)-n\one_{j=0}.
\]
The first equality defines the trace coordinate with its explicit semicircle and order-one shift. Its indicator selects the second trace, the only positive-order first-kind trace with a nonzero semicircle mean. The next equality defines its Gaussian normalization. The last definition subtracts the semicircle contribution to the second-kind trace. This is not exact Gaussian expectation centering. The last indicator selects its constant polynomial, the only second-kind polynomial with nonzero semicircle mean.

In particular $b_0=0$ because the trace of the identity is the dimension, and $b_j$ for $j>0$ is the sum of $u_i+\one_{2\mid i}$ over positive $i\le j$ of the same parity. Let $\He$ denote the probabilists' Hermite polynomials, and let $m$ be a sequence of nonnegative integer multiplicities with finite support. Define
\[
       h_m=\prod_{j\ge1}\frac{\He_{m_j}(z_j)}{\sqrt{m_j!}},
       \qquad |m|_*=\sum_{j\ge1}j m_j ,
\]
The first equality defines the normalized Hermite product. Its product runs through all positive trace orders. The second equality defines the weighted degree. Its sum uses the same positive orders, weighted by their multiplicities.

Only finitely many factors differ from one by the finite-support convention.

The Gaussian chaos of order $j$ is the span of products of one-dimensional Hermite polynomials of total degree $j$ in standardized independent entries. Denote orthogonal projection onto it by $\Pi_j$.

Let $\mathcal{L}$ be the Ornstein--Uhlenbeck generator for $Q$, normalized to act as $-j$ on its $j$th Gaussian chaos. For real scalar polynomials $f,g$ in the matrix entries, write $\Gamma(f,g)=(\mathcal{L}(fg)-g\mathcal{L} f-f\mathcal{L} g)/2$. Use the Kronecker symbol $\delta_{ab}$ for the indicator that its two coordinate indices coincide. For the matrix entries
\[
 \Gamma(X_{ab},X_{cd})=n^{-1}(\delta_{ac}\delta_{bd}+\delta_{ad}\delta_{bc}).
\]
The equality follows by applying the Gaussian covariance bilinear form to two matrix coordinates: the two Kronecker-delta terms are the two possible orientations of a symmetric matrix entry.

For a correlation parameter $\eta$ between zero and one, write $T_\eta$ for Gaussian averaging: it sends a function $f$ to the function of $X$ given by the expectation of $f(\eta X+\sqrt{1-\eta^2}W)$ over an independent matrix $W$ with law $Q$. Conditional Gaussian averaging multiplies $\Pi_j$ by $\eta^j$, since the Hermite basis diagonalizes that averaging operator.

\begin{lem}[Triangular identities]\label{auxa:tri}
Let $t$ be a nonnegative integer, let $\lambda_1,\ldots,\lambda_t$ be positive integer path lengths, and let $m$ be a finite-support sequence of nonnegative integer trace multiplicities. For positive total weighted degree $j=|m|_*+\sum_{\ell=1}^t \lambda_\ell$, consider the tensor
$H=h_m\bigotimes_{\ell=1}^t V_{\lambda_\ell}(X)$ with $2t$ free matrix indices. There is a finite family of lower-weight tensors $H_\nu$ and real coefficients $c_\nu$, indexed by $\nu$, such that
\begin{equation}\label{auxa:triangular}
       (\mathcal{L}+j)H=n^{-1}\sum_{\nu} c_\nu H_\nu,\qquad
       \sum_\nu |c_\nu|\le (Cj)^C
\end{equation}
The equality follows from the generator product rule and the Chebyshev differentiation identities proved next. The inequality counts the polynomially many contractions and Hermite coefficients at the stated degree.

Here the index $j$ is positive. Each $H_\nu$ has the same number of pairs of free indices, possibly re-paired, allows $V_0=I$, and has weighted degree at most $j-2$. Let $a_2$ be a positive absolute cutoff exponent. Choose $a_2$ small enough that the recursion errors are summable. For a positive integer $J\le n^{a_2}$ and a standard Gaussian scalar $g$, we have the following absolute-moment bound.
\begin{equation}\label{auxa:absmon}
       \left|\E_Q\prod z_i^{m_i}\right|\le 2\prod\E |g|^{m_i}
       \qquad(|m|_*\le J,\ g\sim N(0,1)).
\end{equation}
The moment inequality follows from the stationary recursion and the summable lower-weight errors. The weight restriction limits the recursion to the chosen cutoff. The auxiliary scalar has the standard Gaussian law, which supplies the comparison moments.

\end{lem}
\begin{proof}
Let $t$ be a formal generating-function variable. For a symmetric matrix direction $H$, use $\dd V_j[H]=\sum_{a+b=j-1}V_a H V_b$ (by differentiating the matrix generating function term by term; the two remaining powers have the original degree minus one), from the generating function $(1-tX+t^2)^{-1}$, and $C'_j=j V_{j-1}$ by differentiating the rescaled first-kind Chebyshev polynomial. In the next identities, every second-kind polynomial is evaluated at the same matrix $X$. With negative-index sums empty, differentiation gives
\begin{align*}
 \mathcal{L}\tr C_j
 &=-j\tr(XV_{j-1})+
 \frac jn\sum_{a+b=j-2}\big(\tr V_a\tr V_b+\tr(V_aV_b)\big),\\
 \Gamma(\tr C_i,\tr C_j)&=2ij\,\operatorname{tr}_n(V_{i-1}V_{j-1}),\\
 \mathcal{L} V_j&=-XV'_j+\frac2n\sum_{a+b+c=j-2}
       \big(V_a V_c\tr V_b+V_aV_bV_c\big).
\end{align*}
The first equality applies the Gaussian generator to the trace polynomial. The first convolution enumerates powers left after two derivatives. The second equality contracts the two trace gradients using the GOE covariance. The third equality applies the same generator to a matrix entry. Its three-factor convolution again has the degree remaining after two derivatives. The factor two in the matrix-valued second derivative counts the two orders of inserting the differentiation slots. It is essential for the leading Chebyshev action; the remaining terms still carry the inverse-dimension factor and only change the absolute coefficient bound.

The identity
$V_iV_j=\sum_{u=0}^{\min(i,j)}V_{i+j-2u}$ (by the Chebyshev product formula; the sum begins with the uncontracted term) gives
$\operatorname{tr}_n(V_iV_j)=\delta_{ij}+n^{-1}\sum_{u} b_{i+j-2u}$ by taking the normalized trace and inserting the definition of the centered second-kind traces.
Substitution in the first line gives exactly
\[
 (\mathcal{L}+j)u_j=\frac jn\sum_{a+b=j-2}
       \left(b_a b_b+\sum_{v=0}^{\min(a,b)} b_{a+b-2v}\right).
\]
The outer equality substitutes the generator formulas, the Chebyshev product formula, and trace centering. The first convolution has the degree remaining after two derivatives. The inner sum begins with the uncontracted product term; the deterministic and parity terms cancel.

In the last line $-XV'_j+2\sum_{a+c=j-2}V_aV_c=-jV_j$ (the sum enumerates the powers remaining after two derivatives; the equality follows by differentiating the generating function and comparing coefficients), also from the generating function. The leading scalar action on the $z_i$ is therefore $\sum_i i(\partial_i^2-z_i\partial_i)$, with all remaining terms of order $1/n$ and weight reduced by at least two.

For clarity, a contraction of two open derivatives pairs the two inserted matrix slots in the two possible ways with coefficient $1/n$. For deterministic coefficient matrices $P,Q,R,S$ of dimension $n$ and matrix-coordinate indices $a,b,c,d$, contracting the slots $(P\,\dd X\,Q)_{ab}$ and $(R\,\dd X\,S)_{cd}$ gives
\[
 n^{-1}\big((PR^\top)_{ac}(Q^\top S)_{bd}+(PS)_{ad}(RQ)_{cb}\big).
\]
A contraction with a trace replaces the slot by $2iV_{i-1}/n$ for $\tr C_i$. In the product rule for $\mathcal{L}$ each unordered pair contributes $2\Gamma$. Thus there are no additional free sums producing a factor $n$. Multiplication by $z_i$ and differentiation of a normalized Hermite each give at most two terms with coefficients at most $\sqrt{j+2}$. There are at most $j$ active factors, and each displayed convolution has polynomially many terms of polynomial size. This proves \eqref{auxa:triangular}.

For \eqref{auxa:absmon}, apply stationarity to the ordinary monomial of weight $j$. The leading recursion for its expectation is the sum of the moments with $m_i$ reduced by two, multiplied by $i m_i(m_i-1)/j$. Write $M$ for the sequence of absolute moments of a standard Gaussian scalar. Divide by $\prod M(m_i)$, with $M(k)=\E|g|^k$. Integration by parts gives $M(k)=(k-1)M(k-2)$ for $k\ge2$. Thus the resulting coefficients are nonnegative and sum to at most one. All error terms have smaller weight and change only a bounded number of powers by bounded amounts, hence the total additional absolute coefficient is at most $(Cj)^C/n$ by the Gaussian moment formula. Induction from the constant gives the bound $\prod_{j\le J}(1+(Cj)^C/n)\le2$ after reducing $a_2$. Indeed the logarithm of this product is at most $\sum_{j\le J}(Cj)^C/n$, which tends to zero for sufficiently small $a_2$.
\end{proof}

\paragraph{One cutoff for the recursions.}
Choose an absolute integer $C_{\rm rec}$ and constant $A_{\rm rec}$ bounding every one-step total coefficient by $A_{\rm rec}j^{C_{\rm rec}}$, including the normalized Gaussian moment ratios. Such a choice exists because each contraction changes a bounded number of slots, every convolution has polynomially many terms, and the Hermite coefficients are polynomially bounded. Reduce $a_2$ so that $(C_{\rm rec}+2)a_2<1/2$. Then the sum of these bounds divided by $n$, over weights through $n^{a_2}$, tends to zero by the power-sum estimate. This one choice controls the moment induction above and the chaos-projection recursion below. It is independent of the input law and endpoint coefficients.

\subsection{Evaluating a Gaussian chaos}
For $\lambda$ a list of $t$ positive path lengths and $m$ a cycle count vector, put
$H_{\lambda,m}=h_m\bigotimes_i V_{\lambda_i}(X)$ (the tensor product indexed by the path lengths and trace multiplicities). A coefficient tensor on the $2t$ endpoints has zero traces if summing over equal values in any pair of slots gives zero. We use the ordinary Euclidean tensor inner product.

\begin{lem}[Coefficient bound]\label{auxa:coeff}
Let $f$ be the $j$th chaos projection of a polynomial with at most $k$ matrix-power factors, $j\le n^{a_2}$ (the degree range where injective labelings retain a constant fraction of the coefficient mass), with $a_2$ reduced if necessary. The following sums run over sorted lists $\lambda$ of positive path lengths and finite multiplicity sequences $m$ whose combined weighted degree is $j$. The list length $t$ is at most $k$. There exist coefficient tensors $T_{\lambda,m}$ with two slots per path, traceless and invariant under path reversal and permutation of equal-length paths, such that
\[
       f=\sum_{\lambda,m}\langle T_{\lambda,m},\Pi_j H_{\lambda,m}\rangle,
 \qquad \sum_{\lambda,m} n^{-t}\|T_{\lambda,m}\|_{\F}^2\le 2\|f\|_{L^2(Q)}^2 ,
\]
The equality is the decomposition by free tensor indices constructed in the proof. The inequality retains injective labelings and averages the coefficient tensors with zero traces under a common orthogonal rotation.

The stipulated index set accounts for every term in this decomposition; shorter lists arise when a contraction joins paths or closes one into a trace.
\end{lem}
\begin{proof}
\smalltitle{Decompose the endpoint tensors.} The first task is algebraic: write the chaos component in a basis indexed by paths and cycles without losing its endpoint symmetries. Project a monomial to Gaussian chaos by pairing some matrix entries with covariances and Wick ordering the rest. A pairing cuts two edges and joins their ends in one of two ways. The remaining components are paths and cycles, allowing also length-zero components. No new free endpoints appear. At degree $j$ one can replace powers and trace powers by the monic polynomials in $H_{\lambda,m}$ with their indicated normalizations. For arbitrary endpoint coefficients split orthogonally into the common kernel of all pair traces and its complement. The latter is a sum of insertions of Kronecker deltas because the adjoint of a pair trace inserts a delta. Each insertion joins paths or closes one, reducing their number. Iterate and symmetrize. This proves existence.

\smalltitle{Separate the number of endpoints.} Different numbers $t$ of paths give orthogonal sums. Indeed in a Wick inner product all edges are paired across the two diagrams. Each covariance identifies the ends of two edges, with either orientation. Following the resulting identifications gives closed components or chains pairing free endpoints, since each internal vertex has two incident ends. If the numbers of endpoints differ there must be a pair in the same coefficient tensor, which gives zero because every tensor trace vanishes.

\smalltitle{Recover the coefficient norm.} Fix the number $t$ of paths. Coordinates with distinct vertex labels distinguish the path and cycle type without cancellation. Removing all pair traces first prevents diagrams with fewer endpoints from contributing to these same coordinates. Keep only monomials whose $j+t$ path and cycle vertices all have distinct labels. Their edge multisets determine the component lengths, and no assignment with a vertex identification at this same $t$ can give such a multiset. These are orthogonal coordinates in the independent-entry Hermite basis. For a real number $v$ and a nonnegative integer $a$, write $(v)_a$ for the product of the $a$ successive factors starting at $v$ and decreasing by one, with the empty product equal to one. For each type the contribution is at least
\[
       n^{-t}\,\frac{(n-2t)_{j-t}}{n^{j-t}}
       \sum_{\text{distinct }i_1,\ldots,i_{2t}} |T_{\lambda,m}(i_1,\ldots,i_{2t})|^2 ,
\]
The notation in the numerator is the falling factorial just defined. To see the factors, the $j-t$ nonendpoint vertices can be assigned injectively after the endpoints. Every ordinary edge has variance $1/n$. A cycle of length $i\ge3$ (the range of cycles with distinct edge occurrences) has $2i$ orderings giving the same monomial, a doubled edge has two orderings and Hermite variance factor $2$, and a loop has variance $2/n$. This cancels the $2i$ in the squared normalization. Permuting identical cycles cancels $m_i!$. The path symmetries can only increase this bound, since the corresponding coefficients are equal.

\smalltitle{Remove dependence on a chosen coordinate basis.} For a fixed type, write $T$ for its coefficient tensor. Apply a common Haar orthogonal rotation to all endpoints, equivalently conjugating $X$, which preserves the norm of $f$. Averaged over this rotation the squared mass on equality of any two particular slots is at most $2\|T\|_{\F}^2/(n+2)$. Indeed the spherical fourth moment gives the sum of $\|T\|_{\F}^2$, its inner product with the slot swap and the squared pair trace, divided by $n+2$; the last term is zero. A union bound loses $O(t^2/n)$, and the falling factorial loses $O(j^2/n)$. This proves the claim.
\end{proof}

\begin{lem}[Two evaluation bounds]\label{auxa:eval}
Fix $0<s<1$ (positivity permits weighted Hermite products; the upper bound gives geometric decay). Choose a sufficiently small positive spectral margin $\eta_s$, depending on $s$. For a chaos $f$ as in Lemma~\ref{auxa:coeff} of order $j\ge1$ and any $Y$ with $\opnorm{Y}\le 2+\eta_s$,
\begin{equation}\label{auxa:evalgood}
 |f(Y)|\le \norm{f}_{L^2(Q)} n^{Ck}
  \exp\left(C_s+C\sqrt j\log(2j)+C\sum_{i=1}^j s^{2i}z_i(Y)^2\right)s^{-j}
 \quad (j\ge1).
\end{equation}
The bound combines the coefficient estimate, Mehler identity, and spectral Chebyshev estimate. The sum starts at the first nonconstant trace coordinate. The final restriction excludes the constant chaos, whose bound is immediate from its constant value.

For $\chi_D\le1$ and $8j\le D$, without any restriction on $Y$,
\begin{equation}\label{auxa:evalglobal}
 \E_P |f(Y)|\le \norm{f}_{L^2(Q)}
        n^{C(k+1)}\exp\left(C\sqrt j\log(2j)\right).
\end{equation}
The inequality uses nonnegative polynomial majorants of degree within the assumed moment bound, as constructed below.
No pointwise restriction on the input is used.

Both hold up to an absolute positive power of $n$.
\end{lem}
\begin{proof}
For a real scalar $x$ and a real correlation parameter $v$ of absolute value strictly less than one, the normalized one-variable Mehler identity gives
\[
 \sum_{m\ge0} v^{2m}\He_m(x)^2/m!
  =(1-v^4)^{-1/2}\exp\big(v^2 x^2/(1+v^2)\big).
\]
The sum includes every nonnegative Hermite order. The equality is Mehler's identity at the squared correlation parameter.

With $v=s^i$ (the geometric weight assigned to trace order $i$), multiplying the square roots bounds the weighted product $s^{|m|_*}|h_m|$ by the exponential in \eqref{auxa:evalgood} without the partition-count term. For the nonnegative integer power $a$, define $\theta$ as the inverse hyperbolic cosine of the larger of one and half the operator norm of $Y$. Also $s^a\opnorm{V_a(Y)}\le C_s$ (because the geometric factor dominates the Chebyshev growth on the assumed spectral interval) for all $a$, by the elementary Chebyshev bound
$\opnorm{V_a(Y)}\le (a+1)e^{a\theta}$, which follows from the scalar Chebyshev formula and spectral decomposition. It follows that $H_{\lambda,m}$ has Frobenius norm at most $(C_s\sqrt n)^t s^{-j}\exp(C_s+C\sum_{i\le j}s^{2i}z_i^2)$.

For the second estimate we need a polynomial majorant that is integrable from the given moments. For $m\ge1$ (the nonconstant Hermite orders; the constant polynomial needs no majorant),
\begin{equation}\label{auxa:majorant}
   |\He_m(x)|/\sqrt{m!}\le C(m+1)^2
       \sum_{a=0}^m \frac{x^{2a}}{4^a a!}.
\end{equation}
The inequality follows from Mehler's identity with a parameter chosen separately in the two scalar ranges below. The sum starts with the constant term and stops at the Hermite order.

Interpret the minimum in the following formula as one when its scalar argument vanishes. Put $v=\frac{m}{m+1}\min(1,4m/x^2)$ (the chosen Mehler parameter balances its geometric prefactor and exponential term) in Mehler. Use $v^2/(2+2v^2)\le v/4$ because the square of the difference between the parameter and one is nonnegative, and the parameter is nonnegative. If $x^2/4\le m$ (the range where the truncated exponential contains its largest term), the sum dominates $e^{x^2/4}/(C\sqrt{m+1})$ by its term at $\lfloor x^2/4\rfloor$ and Stirling's bound. Otherwise its last term dominates $(ex^2/(4m))^m/(C\sqrt{m+1})$. These bounds imply \eqref{auxa:majorant}.

Let $g$ be a standard real Gaussian in the following scalar moment estimates. Multiplying the majorants gives a nonnegative polynomial $B_m$ of degree at most $2|m|_*$ in $Y$. Its $L^2(Q)$ norm is at most $\exp(C\sqrt j\log(2j))$. Indeed \eqref{auxa:absmon} compares its square with the same expression on independent standard Gaussian coordinates up to a factor two, and $\sqrt{\E g^{4a}}/(4^a a!)\le C$ by Stirling's estimates for the factorial and the even Gaussian moment. At most $\sqrt{2j}$ distinct indices are active. For $A_0=\sum \lambda_i\ge1$, $e^{A_0\theta}\le 1+\tr(C_{A_0}(Y)^2)$ where the trace is taken after squaring the matrix. This follows from the additive constant and nonnegativity when the growth parameter vanishes, and by the extreme-eigenvalue hyperbolic bound when it is positive. The latter polynomial has $L^2(Q)$ norm $O(n)$ by $C_a^2=2+C_{2a}$ (by the double-angle identity for the first-kind Chebyshev polynomial) and \eqref{auxa:absmon}. To avoid needing fourth norms of $B_m$, apply \eqref{auxa:absmon} to the product of $B_m^2$ and the square of $1+2n+\tr C_{2A_0}$. Replace any negative scalar coefficients by absolute values. On independent Gaussians the extra linear coordinate costs at most $O(n+j^2)$ in the $L^2$ norm, using $\E g^{2a+2}=(2a+1)\E g^{2a}$ (by integration by parts in the standard Gaussian density) term by term. For $A_0=0$ (the constant-path case, for which the majorant is one) use one. Thus $\E_P\|H_{\lambda,m}\|_{\F}$ is bounded by
$n^{C(t+1)}\exp(C\sqrt j\log(2j))$, using the defining moment bound on this majorant. The same estimates allow zero-length paths, whose matrix factor is the identity. The majorant below is a polynomial, so its input expectation is controlled by the moment functional without assuming an input density. More explicitly, when the total open length is positive, a majorant for the tensor norm is
\[
 n^{t/2}\prod_{i=1}^t(1+\lambda_i)\ B_m(Y)
 \bigl(1+\tr(C_{A_0}(Y)^2)\bigr).
\]
The product bounds the path norms after extracting the exponential growth, and the last factor absorbs that growth. Its degree together with $B_m$ is at most $2(A_0+|m|_*)=2j$, while the null second norm uses weight at most $4j$. We decrease the admissible exponent for $j$ so that this larger weight lies within \eqref{auxa:absmon}.

It remains to pass both estimates to the projection $\Pi_j$. From \eqref{auxa:triangular}, for $l<j$ (this restricts the projection to chaos orders below the tensor weight),
\[
 \Pi_l H=\frac{1}{n(j-l)}\sum_\nu c_\nu\Pi_l H_\nu .
\]
The equality is the lower-chaos projection of the triangular generator identity, using the fact that the generator acts by minus the chaos degree.
\par

Since $H$ has degree at most $j$, subtracting the lower chaos projections gives $\Pi_jH=H-\sum_{l<j}\Pi_lH$. Thus the sum of the norms of all projections of $H$ is at most the norm of $H$ plus $2(Cj)^C/n$ times the maximum of the corresponding sums for lower-weight tensors. This holds pointwise or for expected norms. Iteration costs at most a factor two, using the same upper envelope at weight $j$ and sufficiently small $a_2$. Finally sum the contractions using Lemma~\ref{auxa:coeff}. There are at most $(j+1)^{k+1}\exp(C\sqrt j\log(2j))$ types, since a partition has at most $\sqrt{2j}$ distinct parts. For $k=0$ the harmless polynomial factor is absorbed in the exponential term. This proves both bounds. In the global estimate the majorant has degree at most $2j$, its null squared norm uses trace weight at most $4j$, and $8j\le D$ leaves room for all transferred moments. The recursion only decreases weight and does not add endpoints, so every recursive term obeys the same degree and path budget.
\end{proof}

\subsection{Proof of Theorem~\ref{auxa:smooth}}
Choose $\rho<s<1$, and a small fixed $\varepsilon_{\rm tr}>0$ to be set below. Let $\eta$ be a sufficiently small positive spectral margin. The good event is
\[
 \opnorm Y\le2+\eta,\qquad
 \sum_{i\le n^{a_1}}s^{2i} z_i(Y)^2\le\varepsilon_{\rm tr} d ,
\]
The norm inequality defines the spectral part of the good event. The index bound retains every trace coordinate used by the polynomial expansion. The last inequality defines the trace-energy part of the same event.

Here $\eta$ is chosen sufficiently small within the bound required in Lemma~\ref{auxa:eval}. We first verify $P(\G^c)\le e^{-b_0d}$ (by the norm and trace-moment tests established next) for a fixed $b_0>0$. The norm event follows from $\tr(C_d(Y)^2)$ and Markov's inequality, since its $Q$ second norm is $O(n)$ and one eigenvalue outside the interval gives at least $\exp(c_\eta d)$. Take $d\ge C_\eta\log n$ (this absorbs the dimension factor in the Chebyshev norm test). On the norm event, $s^{2i}|z_i|^2\le Cn^2 s^i$ (by Chebyshev growth on the slightly enlarged spectral interval) after decreasing $\eta$. Thus the sum past $i_0=\lceil C_s\log n\rceil$ is $o(1)$. Below $i_0$ require $|z_i|^2\le c_s\varepsilon_{\rm tr} d\,s^{-i}$ (this coordinatewise requirement makes the weighted sum at most its prescribed allowance) with $c_s$ small enough. Let $\zeta_{\rm mom}$ be a small positive moment fraction. For $m=\lfloor\zeta_{\rm mom} d/i\rfloor$, using $\zeta_{\rm mom}>0$ sufficiently small and $d\ge C_{\zeta_{\rm mom},s}\log n$ (this ensures that the chosen moment order is large enough uniformly below the cutoff),
\[
 P\{|z_i|^2>c_s\varepsilon_{\rm tr} d\,s^{-i}\}
 \le 3\left(\frac{4m s^i}{c_s\varepsilon_{\rm tr} d}\right)^m
 \le 3\exp(-c_{\zeta_{\rm mom},s}d).
\]
The event inequality specifies failure of the coordinatewise trace condition. The first probability bound is Markov's inequality with the transferred even moment. The second probability bound uses the geometric decay of the weight and the fact that the product of the trace index and the chosen moment order is a fixed positive fraction of the capped degree.

Here $\E_P z_i^{2m}\le 2(\E_Q z_i^{4m})^{1/2}$ by the definition of the low-degree advantage and Cauchy--Schwarz under the null law and \eqref{auxa:absmon} applies. Choose $a_1<a_2$ so all auxiliary weights are in range, and take the union bound.

Scale $\norm F_{L^2(Q)}=1$ (this normalization is permissible by homogeneity), and put $f_j=\Pi_j F$. Choose a fixed $\theta_0>0$ sufficiently small in terms of $b_0$. In the conditional mean $\sum_j\rho^j f_j(Y)$ split at $\theta_0 d$ and $d$.
\begin{itemize}
\item For $j\le\theta_0d$ removing the good-event indicator costs at most
$e^{-b_0d/2}\sqrt{2}\,3^{\theta_0d/2}$ for the \emph{sum}, by Cauchy--Schwarz, the moment assumption on the square of the sum, and Gaussian hypercontractivity, applied to any scalar polynomial $p$, in the form $\|p\|_4\le3^{\deg(p)/2}\|p\|_2$ (by Gaussian hypercontractivity) \cite{od}. The unrestricted expectation differs from $\E_Q F$ by at most $\chi_D$.
\item For $\theta_0 d<j\le d$, use \eqref{auxa:evalglobal} on absolute values. The sum is at most $e^{-b_1d}$ for $b_1>0$, since $\rho^j$ dominates the subexponential factor and $n^{C(k+1)}$ for $k\le cd/\log n$ (this budget makes the angular dimension factor absorbable in the smoothing decay) and sufficiently large $d/\log n$.
\item For $j>d$, use \eqref{auxa:evalgood} on $\G$. Here $(\rho/s)^j$ dominates $e^{C\varepsilon_{\rm tr} d}$, the partition count and $n^{Ck}$. Choose $\varepsilon_{\rm tr}$ first in terms of $\rho,s$, then $b_0,\theta_0$, and finally $c$ small and $C$ large. The geometric tail is at most $e^{-b_2d}$.
\end{itemize}
This proves \eqref{auxa:smoothineq} with a smaller $b$. In particular a nonnegative test of small $L^2(Q)$ norm is small with high probability after smoothing. Nothing in the proof bounds the expectation of a high-degree polynomial on the exceptional set.

\section{From polynomial tests to the entire spectrum}\label{auxa:sec:angular}
Let $\mathcal{A}_k$ be the closure in $L^2(Q)$ of polynomials with at most $k$ matrix-power factors, with no restriction on their total degree. In particular $\mathcal{A}_0$ contains every square-integrable function of the ordered eigenvalues. Indeed ordinary polynomials are dense in Gaussian $L^2$, and averaging over conjugations gives symmetric polynomials in the eigenvalues, generated by power sums. The conditional Gaussian averaging operator with correlation $\varrho$ is denoted by $T_\varrho$.

We prove Theorem~\ref{angular}, with the single statement and label given in the main text. Its degree cap is unchanged. Write $\Lambda$ for the ordered eigenvalue vector, $\operatorname{Law}$ for distribution, and $d_{\rm TV}$ for total variation, the supremum of probability differences over measurable events. A consequence is
\[
 d_{\rm TV}(\operatorname{Law}(\Lambda(A)),\operatorname{Law}(\Lambda(W)))
 \le\chi_D+2e^{-bd_*}.
\]
The inequality follows by testing spectral indicators and restoring the exceptional probability. If the input law is conjugation invariant, averaging over the common conditional Haar orbit gives the same estimate for the full matrix laws.

The event in \eqref{angularineq} can use intermediate randomness. For the last two statements test indicators of spectral events and then average over Haar rotations, since both invariant laws have the same conditional orbit measure at a given spectrum. When the low-degree advantage decays faster than every inverse polynomial and $D$ is of order $\log^2 n$, the displayed comparison implies superpolynomial decay of the spectral total-variation distance. Even without any invariance, \eqref{angularineq} covers arbitrary square-integrable spectral weights times products of $k$ entries of eigenprojectors. With simple spectrum each projector is a polynomial in the matrix with coefficients depending on the spectrum, by interpolation. Truncate the coefficients on increasing bounded sets. For each fixed matrix monomial the truncated coefficient can be approximated in $L^2$ of the spectral law weighted by a sufficiently large power of $1+\|W\|_{\F}$. Indeed the symmetrized weighted law has exponential moments, so polynomials are dense by uniqueness of the Fourier transform applied to a function orthogonal to all polynomials. Symmetrize the approximants. This proves the closure assertion. One may truncate the spectral weight as well. Repeated eigenvalues have probability zero under either final law.

\subsection{A rigidity estimate at an intermediate time}
Write $\varrho=\rho^{1/4}$, $v_{\rm step}=1-\varrho^2$, and $Y_0=Y$ (this initializes the increment sequence),
$Y_j=\varrho Y_{j-1}+\sqrt{v_{\rm step}}W_j$ for four fresh GOE matrices. Then $Y_4$ has the law of $A$. Apply Theorem~\ref{auxa:smooth} at correlation $\varrho$ with the original $D$ replaced by $d_*$. Use its event $\G$ and denote the subprobability expectation $\E\one_{\G}(Y)\,\cdot$ by $\E_*$. It follows that for $j=1,2,3,4$ (these are the four intermediate distributions) and all polynomials $P_1$ in the range of that theorem,
\begin{equation}\label{auxa:intermediate}
       |\E_*P_1(Y_j)-\E_Q P_1|
          \le(\chi_D+e^{-b_0d_*})\|P_1\|_{L^2(Q)} .
\end{equation}
The inequality follows by applying Theorem~\ref{auxa:smooth} to the conditional Gaussian average of the test after the first perturbation. That average preserves the path class and contracts its null second norm.

In fact $T_{\varrho^{j-1}}$ contracts the norm and preserves the path and degree bounds by the pairing argument. Let $\theta$ be a positive truncation exponent. In what follows choose
\[
         J=\lfloor n^\theta\rfloor,\qquad
         0<\theta<a_1/10,\qquad 0<a_4<\theta/100.
\]
The equality defines the chaos truncation. The first strict inequality selects a positive truncation exponent. The second keeps all auxiliary trace degrees inside the smoothing theorem. The third selects a positive capped-degree exponent. The last makes the capped degree smaller than the rigidity and truncation scales.

Take $\theta$ smaller as necessary in Lemma~\ref{auxa:tri}. Then every trace weight through $8J$ lies inside its cutoff and every polynomial degree through $2J$ lies inside the first smoothing theorem for sufficiently large $n$. Applying that theorem with input degree $d_*$ makes its internal degree a fixed fraction of $d_*$; this changes only constants in the exponential and path budget. The choices depend on the fixed correlation and precede selection of the input law and test. Let $q^{\rm sc}$ be the vector of semicircle quantiles at $(i-\tfrac12)/n$, sorted increasingly.

\begin{lem}\label{auxa:rig}
Except for subprobability at most $e^{-c_1d_*}$ under $\E_*$,
\[
        \|\Lambda(Y_2)-q^{\rm sc}\|_2\le R_n:=n^{-1/2+\theta/4}.
\]
The inequality is the rigidity conclusion proved below. The defining equality sets the allowed Euclidean radius; it leaves room between the median rigidity scale and the chaos-truncation scale.

The same bound holds with probability at least $1/2$ for $W$ under $Q$.
\end{lem}
\begin{proof}
Put $h=\theta/20$ and $m=\lceil n^{2a_4}\rceil$. Under $\E_*$ the following bounds on $Y_1$ fail with probability at most $e^{-c_2d_*}$:
\[
 \|Y_1\|_{\op}\le 2+1/\log n,\qquad
   \max_{i\le\lceil\log^2 n\rceil}|z_i(Y_1)|\le n^h .
\]
The first bound follows from the Chebyshev norm test described next. The index restriction is the finite trace range needed for analytic approximation. The second bound follows from the transferred even trace moments described next.

For the first bound use $\tr(C_m^2)$ in \eqref{auxa:intermediate}, whose value on failure grows at least as $\exp(c m/\sqrt{\log n})$. For the second use $z_i^{2m}$ and \eqref{auxa:absmon}, which give failure at most $3(4m/n^{2h})^m$ per coordinate. All degrees fit inside $n^{a_1}$.

Fix a realization with these properties. For any fixed family of functions analytic and uniformly bounded on a common complex neighborhood of $[-2,2]$, its empirical averages over the eigenvalues of $Y_1$ differ from the semicircle integrals by $O(n^{-1+2h})$ uniformly. Indeed expand in Chebyshev polynomials through degree $\lceil\log^2 n\rceil$. Let $w$ be a nonzero complex Laurent variable. Coefficients decay geometrically by the Laurent expansion under $x=w+w^{-1}$ (this substitution writes the Chebyshev expansion in its usual Laurent variable). The slightly enlarged real interval still has a geometric tail, and the retained terms are controlled by the definition of $z_i$.

We use deformed Wigner rigidity in the form of Lee, Schnelli, Stetler and Yau \cite[Corollary 3.4]{lssy}. Conditional on $Y_1$, divide $Y_2$ by $\sqrt{v_{\rm step}}$ and diagonalize its deformation. The limiting deformation is a centered semicircle scaled by $\varrho/\sqrt{v_{\rm step}}$. The preceding analytic estimate gives their deterministic Stieltjes-transform assumption on every compact set away from the support. Their inverse-square integral assumption on the convex hull holds uniformly, since for the limiting semicircle the integral is infinite at every point in its closed support, including the edges. Truncate the integrand by a fixed large constant. Compactness and monotone increase give a uniform lower bound larger than two, first on the limiting interval and then on a small enlargement. Uniform weak convergence for this equicontinuous truncated family gives the required strict bound on the empirical hull. The preceding norm bound ensures containment in that enlargement. The GOE satisfies their real variance and tail assumptions. Let $\widehat{q}$ denote the quantiles of the empirical deformation convolved freely with a semicircle of variance $v_{\rm step}$. The corollary therefore gives, in original units, with probability tending to one,
\begin{equation}\label{auxa:rr}
 |\Lambda_i(Y_2)-\widehat{q}_i|
       \le n^{-2/3+h}\min(i,n+1-i)^{-1/3}
                    \quad\text{for all }i .
\end{equation}
This is the cited deformed-Wigner rigidity inequality after returning to the normalized matrix units. Its hypotheses and the replacement of its comparison quantiles are verified in the surrounding argument.

The assertion is uniform over the fixed inputs above: any violating sequence would itself satisfy those deterministic assumptions with the same convergence bounds. For ordinary GOE rigidity~\cite{eyy}, apply the variance-normalized statement to $\sqrt{n/(n+1)}\,W$. Each row of its variance matrix sums to one. Undoing the scaling costs $O(n^{-1})$ on a bounded spectral interval, which fits in \eqref{auxa:rr} with $q^{\rm sc}$ in place of $\widehat q$. The deformed theorem uses the original GOE variances $1/n$ and $2/n$ directly~\cite[Definition~2.1]{lssy}.

The deformed result already uses midpoint quantiles. For the ordinary GOE theorem, pass from quantiles at $i/n$ to those at $(i-1/2)/n$. Indeed, integrating the inverse-density bound $C\min(t,1-t)^{-1/3}$ over the half cell costs at most $C n^{-2/3}\min(i,n+1-i)^{-1/3}$, also for the two end cells. For the deformed density this bound is uniform by the comparison below. Use rigidity first with exponent $h/2$ so that both the change of convention and the constant in the original units fit inside the exponent $h$.

We include the precision check for replacing $\widehat{q}$ by $q^{\rm sc}$. Let $\nu_n$ be the empirical measure of $\varrho Y_1$, with limiting semicircle $\nu$ of variance $\varrho^2$. Let $u$ be the real parametrization variable and $y$ the integration variable. Write $s_n(u)$ for the squared height, $E_n(u)$ for the location on the real line, and $\widehat{p}$ for the resulting probability density. The parametrization of free convolution with the semicircle \cite{biane} is
\begin{align}
 \int\frac{\dd\nu_n(y)}{(u-y)^2+s_n(u)}&=1/v_{\rm step},\nonumber\\
 E_n(u)&=u+v_{\rm step}\int\frac{u-y}{(u-y)^2+s_n(u)}\,\dd\nu_n(y),\qquad
 \widehat{p}(E_n(u))=\frac{\sqrt{s_n(u)}}{\pi v_{\rm step}}.
 \label{auxa:biane}
\end{align}
The first equality characterizes the squared height in the free-convolution parametrization. The second defines its real location map. The third is the density formula for semicircle convolution~\cite{biane}.

The density formula is used where $s_n>0$ (this restricts the parametrization to the interior of the density support). Write $s$ and $E$ for the corresponding limiting height and location functions. In the limit put $a=1+\varrho^2$. The solution for $-a\le u\le a$ is
$s(u)=v_{\rm step}^2(1-u^2/a^2)$ by substitution of the semicircle Stieltjes transform into the height equation and $E(u)=2u/a$ (by the same substitution into the location equation), as follows by inserting the semicircle Stieltjes transform (or using the semicircle convolution identity). All denominators are bounded away from zero on this curve because $a-2\varrho=(1-\varrho)^2>0$ (the equality expands the square using the definition of the endpoint parameter; strict positivity follows because the increment correlation is below one) at its endpoints and $s>0$ (by the explicit height formula away from its endpoints) in its interior. The integrands and their first two derivatives are therefore analytic in $y$ on a common neighborhood for parameters close to the curve, allowing small negative $s$ near its endpoints. The derivative of the first integral in $s$ is strictly negative, uniformly bounded away from zero. The implicit function theorem and the analytic estimate give $C^1$ errors $O(n^{-1+2h})$ for $s_n,E_n$ on a slightly extended interval. The two simple roots move by this order. There are no additional components, by the inverse-square bound throughout the empirical hull and monotonicity outside it.

Align the perturbed roots with $\pm a$ by an affine parameter change. The ratio of the two squared-height functions is $1+O(n^{-1+2h})$ throughout the open interval, by integrating the derivative errors from the nearer root. The derivatives of the location maps have the same relative bound. The two probability densities in the common parameter therefore have ratio $1+O(n^{-1+2h})$. Their quantiles differ by $O(n^{-1+2h})$: the integrated error is bounded by this order times the smaller tail mass, and for the semicircle that mass is comparable to distance from the nearer endpoint to the power $3/2$. For a quantile level $t$ strictly between zero and one, its inverse cumulative-distribution derivative is $O(\min(t,1-t)^{-1/3})$. Mapping back gives $\max_i|\widehat{q}_i-q^{\rm sc}_i|=O(n^{-1+2h})$ by the uniform implicit-function estimate and the square-root density behavior at the two regular edges.

Squaring and summing \eqref{auxa:rr} now bounds the conditional median distance by $O(n^{-1/2+2h})$. The distance is $\sqrt{2v_{\rm step}/n}$-Lipschitz in the independent standard Gaussian coordinates by Hoffman--Wielandt. Gaussian concentration about a median gives probability at most $2\exp(-c n^{\theta/2})$ of exceeding $R_n$. Combining the exceptional sets proves the lemma.
\end{proof}

\subsection{Controlling the unbounded tail in degree}
Let $\mathcal{H}$ be the event in Lemma~\ref{auxa:rig} for $Y_2$, and set $\mathcal{E}=\{Y\in\G\}\cap\mathcal{H}$. First take $F$ to be a polynomial with at most $k$ matrix-power factors, of arbitrary total degree, and normalize $\|F\|_2=1$ under $Q$. Write $F_{\le J}=\sum_{j=0}^J f_j$ in Gaussian chaos and $F_{>J}=F-F_{\le J}$. Each $f_j$ is in the space with at most $k$ matrix-power factors by Lemma~\ref{auxa:coeff}, or just its pairing argument and finite dimensionality. For any $X$ satisfying $\|\Lambda(X)-q^{\rm sc}\|_2\le R_n$ we claim
\begin{equation}\label{auxa:tailspec}
             |T_{\varrho}^2 F_{>J}(X)|\le e^{-c_3 J}.
\end{equation}
The inequality follows from Gaussian contraction of the high-chaos component, comparison of Gaussian transition densities inside the rigidity ball, and the dimension bound for the allowed functions of an orthogonal frame.

Indeed set $h=T_\varrho F_{>J}$, so $\|h\|_2\le\varrho^J$ because the Gaussian semigroup multiplies chaos of each degree by the corresponding power of its correlation. Couple $X$ with $W'$ having the eigenvalues of a GOE matrix conditional on the same rigidity ball, and the eigenvectors of $X$ in corresponding order. For each common rotation $U$, Gaussian change of mean and Cauchy--Schwarz give
\[
 |T_\varrho h(UXU^\top)|^2
    \le \exp(C_\varrho n R_n^2)\,
               T_\varrho(h^2)(UW'U^\top).
\]
The inequality is Cauchy--Schwarz after the Gaussian change of mean; the second moment of the density ratio supplies the exponential factor.

This is the second moment of the Gaussian density ratio, since $\|X-W'\|_{\F}\le 2R_n$ by the triangle inequality for the two spectra in the common rigidity ball. Integrate over Haar $U$ and the auxiliary spectrum. The right side averages to at most $2\exp(C_\varrho n R_n^2)\varrho^{2J}$ by stationarity and Lemma~\ref{auxa:rig}.

For a polynomial with at most $k$ matrix-power factors the function of $U$ on the left before squaring lies in the space of degree at most $2k$ polynomials on the orthogonal group. Gaussian averaging and chaos projection preserve that finite-dimensional orbit space by their pairing formulas. It therefore also contains $T_\varrho^2F_{>J}$. The dimension of this space is at most $(2n^2+1)^{2k}$, and its reproducing kernel diagonal is constant by translation invariance, hence equal to its dimension. The sup norm is bounded by the square root of that dimension times the Haar second norm. As $nR_n^2=n^{\theta/2}$ by substitution of the rigidity radius and $k\log n=O(d_*)=o(J)$ (the first equality in asymptotic notation is the angular degree budget; the second follows because the capped-degree exponent is strictly below the truncation exponent), this proves \eqref{auxa:tailspec}. The extension to the closure is justified separately below.

\smalltitle{Removing the exceptional intermediate spectra.}
By \eqref{auxa:intermediate}, $\E_* F_{\le J}(Y_4)$ differs from $\E_QF$ by at most $\chi_D+e^{-b_0d_*}$. It remains to remove $\mathcal{H}^c$ in this expression. For $j\le j_0=\lfloor c_4d_*\rfloor$ (the inequality selects the low-chaos leakage range; the equality defines its cutoff as a small fraction of the capped degree), the second moment of $f_j(Y_2)$ under $\E_*$ is at most $3\cdot 3^j$ by \eqref{auxa:intermediate} on its square and hypercontractivity. Reduce $c$ in the allowed path count so $2k$ is admissible. Cauchy--Schwarz and Lemma~\ref{auxa:rig} give a total leakage at most $e^{-c_5d_*}$ for small $c_4$. For $j_0<j\le J$ we use
\[
         \E_*|f_j(Y_2)|\le n^{C(k+1)}\exp(C\sqrt j\log(2j)).
\]
This is exactly the proof of \eqref{auxa:evalglobal}: its nonnegative polynomial majorants are products of traces, of degree at most $2j$, so \eqref{auxa:intermediate} bounds their expectations by three times their null $L^2$ norms. Multiplication by $\varrho^{2j}$ from the last two noise steps makes their sum at most $e^{-c_6d_*}$ after the same choice of a small path constant and a large lower bound on $d_*/\log n$ as before. This proves
\[
  \left|\E_*[\one_{\mathcal{H}^c}\,T_\varrho^2 F_{\le J}(Y_2)]\right|
                 \le e^{-c_7 d_*}.
\]
The inequality sums the low-chaos leakage, bounded by Cauchy--Schwarz and rigidity, and the remaining leakage, bounded by the polynomial majorants and geometric smoothing factors.

Combine it with \eqref{auxa:tailspec} on $\mathcal{H}$ to obtain \eqref{angularineq} for the dense polynomial class. Every exceptional set was fixed by the input and intermediate spectrum before choosing the test or its total degree. No union over polynomial approximants or degrees is taken.

\subsection{Identifying the extension with the smoothed law}\label{auxa:actual-law}
The preceding estimate gives a bounded functional on the allowed polynomial subspace. To use spectral indicators and projectors, we must identify its extension with integration against the actual matrix law. The last two independent Gaussian increments provide this identification.

Fix the dimension for this argument. Let $q_n=n(n+1)/2$ be the dimension of the real symmetric matrix space. Use orthonormal coordinates for its Frobenius inner product and multiply each coordinate by $\sqrt{n/2}$; under $Q$ these are independent standard Gaussians. Put $s_{\rm last}=\varrho^2$, the correlation of the last two increments. For a fixed intermediate matrix $X$, let $x$ denote its coordinate vector in this normalization, and let $k_x$ be the density, relative to standard Gaussian measure, of the final conditional law. Its mean is $s_{\rm last}x$ and its covariance is $(1-s_{\rm last}^2)I$. Completing the square gives
\begin{equation}\label{auxa:kernelL2}
 \|k_x\|_{L^2(Q)}^2
 =(1-s_{\rm last}^4)^{-q_n/2}
   \exp\!\left(\frac{s_{\rm last}^2\|x\|^2}{1+s_{\rm last}^2}\right),
 \qquad \|x\|^2=(n/2)\|X\|_{\F}^2.
\end{equation}
The first equality integrates the squared conditional density divided by the null density: the resulting quadratic coefficient is $(1+s_{\rm last}^2)/(2(1-s_{\rm last}^2))$. The second equality is the chosen coordinate scaling. Both factors in the first expression are finite because the fixed correlation is strictly below one.

On $\mathcal H$, the matrix $Y_2$ lies in the bounded Frobenius ball specified by Lemma~\ref{auxa:rig}. Thus the right side of \eqref{auxa:kernelL2} has a finite bound depending on the dimension and the fixed correlation, uniformly over that event. The event $\mathcal{E}$ is measurable before the last two independent increments. Its final subprobability law is consequently the mixture of the kernels $k_x$ with mixing measure given by $\one_{\mathcal{E}}$ and $Y_2$. The triangle inequality for the integral in $L^2(Q)$ shows that this law has an $L^2(Q)$ density. Integration against it is continuous on $L^2(Q)$. This auxiliary bound need not be uniform in dimension: it identifies the measure and is not used to estimate the comparison error.

For $F\in\mathcal A_k$, choose allowed polynomials converging to $F$ in $L^2(Q)$. Their actual subprobability expectations converge by this continuity, and their null expectations converge by Cauchy--Schwarz. Passing to the limit in the uniform polynomial inequality gives \eqref{angularineq} with its original constants and event. Different representatives of the same $L^2(Q)$ class have the same actual expectation because the subprobability law is absolutely continuous with respect to $Q$. The full smoothed law is also absolutely continuous, being a mixture of nonsingular Gaussian laws. Repeated eigenvalues therefore have probability zero. The spectral indicators and projector products described at the start of this appendix are legitimate tests. This proves Theorem~\ref{angular}.

\section*{AI Use Statement}
The authors used OpenAI's GPT-6.3 Astra and Google's
Gemini 4 Neon to assist with the development and refinement
of mathematical arguments, exploration of proof strategies,
technical review, literature searches, and manuscript
preparation. The authors take full responsibility for
all results, proofs, and claims presented in this paper.

\begingroup\small
\bibliographystyle{alpha}
\bibliography{Random_SDP_Rank}
\endgroup
\end{document}